\documentclass{article}

\usepackage{neurips_preprint}
\usepackage[utf8]{inputenc}
\usepackage[T1]{fontenc}
\usepackage{url}
\usepackage{booktabs}
\usepackage{amsfonts}
\usepackage{amsmath}
\usepackage{amssymb}
\usepackage{nicefrac}
\usepackage{graphicx}
\usepackage{adjustbox}
\usepackage{subcaption}
\usepackage{multirow}
\usepackage{enumitem}
\usepackage{placeins}
\usepackage{xspace}
\usepackage{xcolor}
\usepackage{colortbl}

\newcommand{\sys}{\textsc{Structured Comp-UT}\xspace}
\newcommand{\comput}{\textsc{Comp-UT}\xspace}
\newcommand{\patchast}{\textsc{Patch-AST}\xspace}
\newcommand{\covreset}{\texttt{Cov-Reset}\xspace}
\newcommand{\lextie}{\textsc{LexTie}\xspace}
\newcommand{\origut}{\textsc{Orig-UT}\xspace}
\newcommand{\naiveut}{\textsc{Naive-LLM-UT}\xspace}
\newcommand{\promptthree}{\textsc{Prompt-3call}\xspace}
\newcommand{\swebpro}{\textsc{SWE-bench Pro}\xspace}

\newcommand{\passone}{\ensuremath{\text{Pass@1}}\xspace}
\newcommand{\avgqual}{\ensuremath{\text{AvgQual}}\xspace}
\newcommand{\regrate}{\ensuremath{\text{RegRate}}\xspace}
\newcommand{\pwpure}{\ensuremath{\text{PW(Pure)}}\xspace}
\newcommand{\auroc}{\ensuremath{\text{AUROC(Def)}}\xspace}
\newcommand{\rejat}{\ensuremath{\text{Rej@FNR}\!\le\!5\%}\xspace}
\newcommand{\regrej}{\ensuremath{\text{Reg Rej}}\xspace}
\newcommand{\buggyrej}{\ensuremath{\text{Buggy Rej}}\xspace}
\newcommand{\vfnr}{\ensuremath{\text{Valid FNR}}\xspace}

\newcommand{\para}[1]{\par\vskip 0.3em\noindent\textbf{#1.}\ }
\providecommand{\Description}[1]{}
\definecolor{oursblue}{HTML}{EAF2FB}
\definecolor{takeawaybg}{HTML}{F8FAFC}
\definecolor{takeawayborder}{HTML}{0F4D92}
\definecolor{besttext}{HTML}{0F4D92}

\newcommand{\oursrow}{\rowcolor{oursblue}}
\newcommand{\best}[1]{\textbf{\textcolor{besttext}{#1}}}

\usepackage[skins,breakable]{tcolorbox}
\newtcolorbox{takeawaybox}[1][]{
  enhanced,
  breakable,
  colback=takeawaybg,
  colframe=takeawayborder,
  boxrule=0pt,
  leftrule=2.5pt,
  arc=2pt,
  left=7pt,
  right=7pt,
  top=4pt,
  bottom=4pt,
  before skip=5pt,
  after skip=5pt,
  fontupper=\small,
  #1
}

\makeatletter
\@ifundefined{ifusewidefloats}{\newif\ifusewidefloats\usewidefloatsfalse}{}
\ifusewidefloats
  \newenvironment{widefigure}[1][t!]{\begin{figure*}[t!]}{\end{figure*}}
  \newenvironment{widetable}[1][t!]{\begin{table*}[t!]}{\end{table*}}
  \newenvironment{widealgorithm}[1][t!]{\begin{algorithm*}[t!]}{\end{algorithm*}}
\else
  \newenvironment{widefigure}[1][t!]{\begin{figure}[#1]}{\end{figure}}
  \newenvironment{widetable}[1][t!]{\begin{table}[#1]}{\end{table}}
  \newenvironment{widealgorithm}[1][t!]{\begin{algorithm}[#1]}{\end{algorithm}}
\fi
\makeatother

\usepackage{hyperref}
\usepackage{algorithm}
\usepackage{algorithmic}

\hypersetup{
  colorlinks=true,
  linkcolor=takeawayborder,
  citecolor=takeawayborder,
  urlcolor=takeawayborder,
  pdftitle={Structured Comp-UT: Regression-Aware Compositional Unit Tests and Execution-Gated Verification for Repository-Level Software Engineering},
  pdfauthor={Zizheng Peng}
}

\title{Structured Comp-UT: Regression-Aware Compositional Unit Tests and Execution-Gated Verification for Repository-Level Software Engineering}

\author{%
  Zizheng Peng \\
  \normalfont University College Dublin \\
  \normalfont\texttt{pengtzucheng@outlook.com}
}

\begin{document}
\emergencystretch=1.5em

\maketitle

\begin{abstract}
Offline execution-guided patch verification supports historical pull-request auditing, benchmark curation, and preference labeling for code post-training whenever a reference fix is available, because candidate patches must resolve reported issues without breaking untouched repository behavior. Flat multi-call LLM test generators inflate valid-patch false rejections while omitting regression invariants; classical test-suite minimization halts prematurely at branch-coverage saturation, syntax-level AST mutation fails to amortize in container replays, and standalone neural verifiers lack execution grounding. We introduce \sys, an offline verification framework that pairs \emph{Blind Three-Layer Atomic Synthesis} (\texttt{Single}, \texttt{Pair}, and \texttt{Reg} roles) with classical additional branch-coverage prioritization reset past saturation (\covreset) over modified-file branch exits and \emph{Execution-Gated Lexicographic Tie-Breaking} (\lextie(7B)) over full enclosing AST function bodies. Across 580 four-tier patches on 43 \swebpro tasks (39 matched), blind role separation halves valid-patch false-negative rates relative to flat three-call prompting even under symmetric retention of pre-fix-passing tests ($0.052$ vs.\ $0.098$ at $K=8$, $p_{\mathrm{perm}}=0.039$; $0.118$ vs.\ $0.284$ uncapped, $p_{\mathrm{perm}}=0.001$). On 23 mixed-label tasks, compressing 612 three-layer tests to 130 ($-78.8\%$) retains $97.2\%$--$98.6\%$ of clean defect detections and $100\%$ of regression detections. Because discrimination persists past branch saturation (appending even one random unused test from the saturated prefix recovers $+9.08$ pp strict pairwise accuracy, $p_{\mathrm{holm}}=0.010$; same-prefix random fill recovers $+11.96$ pp; \covreset reaches $+14.33$ pp, $p_{\mathrm{holm}}=0.014$), lightweight \covreset outperforms stratified random selection ($+4.6$ pp \pwpure, $p_{\mathrm{perm}}=0.006$; $+3.5$ pp \auroc, $p_{\mathrm{perm}}=0.0005$), captures the pool's discrimination ceiling with zero mutants ($0/846$ hindsight mutation-swap gains), and cuts aggregate Docker preparation and execution latency by $10.9\%$ versus flat full suites ($376.0$\,s vs.\ $422.2$\,s; $21.1\%$ faster than mutation compilation's $476.3$\,s) across 1,152 replayed evaluations on three tasks. Paired with zero-shot \lextie(7B), \sys achieves $0.705$ \passone, $0.064$ \regrate, and $0.959$ \auroc ($+0.243$ \auroc over an adapted SWE-Gym verifier, $p_{\mathrm{perm}}=0.0004$).
\end{abstract}

\section{Introduction}
\label{sec:intro}

Automated patch verification is a central bottleneck in repository-level software engineering, supporting historical pull-request auditing, benchmark curation~\citep{jimenez2024swebench,deng2025swebenchpro}, and offline reward or preference labeling for direct preference optimization (DPO) and reinforcement learning with verifiable rewards (RLVR)~\citep{rafailov2023dpo,shao2024deepseekmath,wei2025swerl}. When coding agents generate multiple candidate fixes for a multi-file issue~\citep{yang2024sweagent,wang2025openhands,xia2024agentless}, a patch can satisfy the bug report while silently breaking untouched repository behavior. Figure~\ref{fig:architecture}a illustrates this failure on a real \texttt{ansible} network-configuration task (\texttt{nxos\_vrf\_af}, commit \texttt{77658704}): candidate patch \texttt{weak\_4} adds the requested route-target options but breaks IPv6 address-family creation on existing VRF entries. Every single one of the 52 functional tests generated by three flat LLM prompts accepts \texttt{weak\_4} with a perfect score while rejecting a valid fix, and a zero-shot 7B outcome reward model (ORM) ranks \texttt{weak\_4} above the top valid patch ($P_{\mathrm{ORM}}=0.947$ vs.\ $0.932$). Distinguishing safe, complete repairs from subtle regressions at low container cost remains an open verification problem.

\begin{widefigure}[t!]
  \centering
  \includegraphics[width=0.96\textwidth]{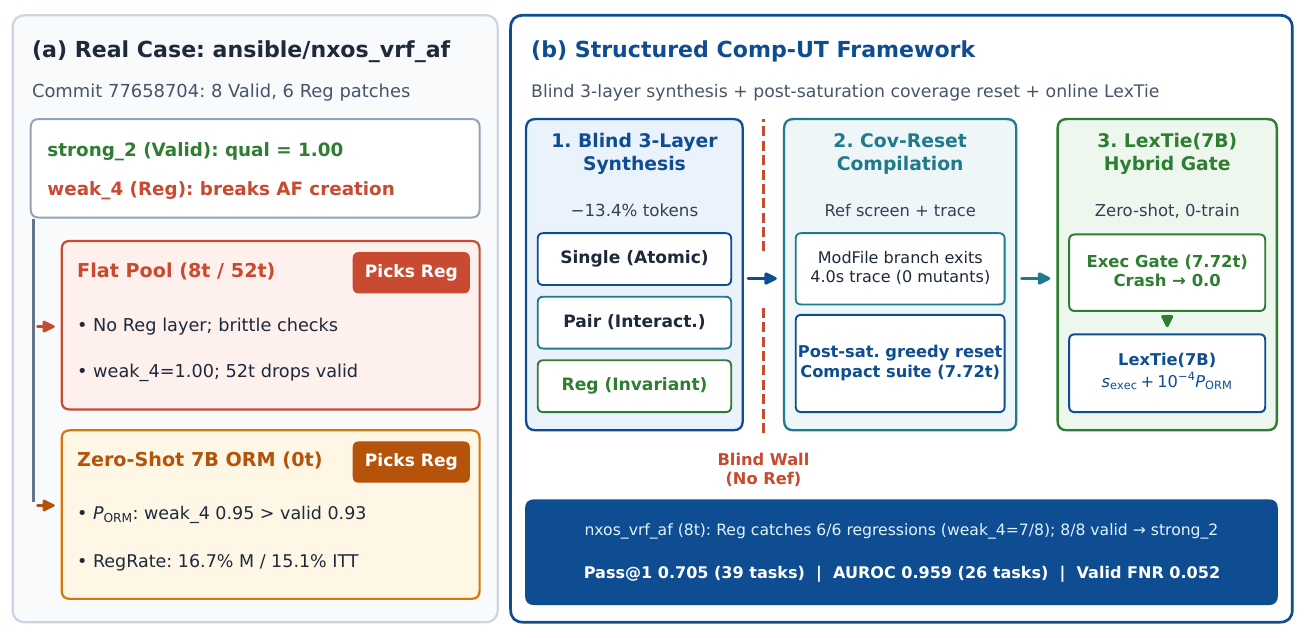}
  \caption{\textbf{Motivating regression case and the \sys framework.} \textbf{(a)} On \texttt{ansible/nxos\_vrf\_af} (\texttt{77658704}), both flat synthetic suites ($52$ tests) and a zero-shot 7B ORM pick the regressing patch \texttt{weak\_4}. \textbf{(b)} \sys decouples \emph{Blind Three-Layer Atomic Synthesis} from reference-gated \emph{Post-Saturation Coverage-Reset Compilation} (\covreset, $4.0$\,s branch tracing, $0$ mutants) and parameter-free \lextie(7B) tie-breaking. On \texttt{77658704}, the compiled 8-test suite passes all $8/8$ valid fixes and rejects all $6/6$ regressions, lifting matched verification to $0.705$ \passone, $0.959$ \auroc, and $0.052$ \vfnr.}
  \Description{Two-panel architectural diagram showing (a) failure of flat synthetic pools and a zero-shot 7B ORM on ansible commit 77658704 and (b) the three-stage Structured Comp-UT framework combining blind three-layer synthesis, post-saturation Cov-Reset compilation, and online LexTie(7B) hybrid verification.}
  \label{fig:architecture}
\end{widefigure}

Prior automated verification approaches leave three specific gaps in this offline setting. First, flat multi-call LLM test generators~\citep{chen2023codet,kang2023libro,alshahwan2024testgenllm,mundler2024swtbench,ahmed2025otter,yu2025utboost} bundle bug reproduction, edge interactions, and implicit implementation assumptions inside monolithic prompts, producing high valid-patch false-negative rates (\vfnr $0.252$--$0.284$ even under symmetric screening) while omitting explicit invariants for untouched code paths. Second, executing uncapped synthetic suites ($54.6$--$66.2$ tests per task) inflates repeated container latency, whereas classical test-suite minimization~\citep{harrold1993methodology,yoo2012regression,shi2014balancing} stops once branch coverage saturates (dropping $14.3$ percentage points (pp) of pairwise accuracy) and mutation-guided selection~\citep{jia2011mutation,harman2025ach} incurs heavy offline mutant preparation ($85.3$\,s across three tasks) that fails to amortize even after 128 evaluations. Third, learned neural verifiers~\citep{pan2025swegym,jain2025r2egym,shum2025swerm} score diffs without execution feedback and frequently assign high confidence to regressing edits ($16.7\%$ \regrate for a zero-shot 7B ORM), whereas compact execution suites alone leave ties among distinct patches with identical pass counts.

We address offline reference-gated patch verification, where a reference fix is available after test generation to screen and compile a compact verifier executed repeatedly across many candidate patches. This setting imposes three constraints: synthetic tests must be generated strictly blindly from the issue and pre-patch codebase to avoid reference leakage, online execution must stay within a tight per-patch budget ($K \le 8$ tests) while lowering real container execution time, and valid alternative fixes must not be falsely rejected. Our key idea is to separate \emph{what tests are synthesized} from \emph{how they are compiled}: role-disentangled blind atomic test synthesis drives false-rejection reduction and regression coverage, while classical additional branch-coverage prioritization reset past saturation~\citep{rothermel2001prioritizing} (\covreset) already captures the pool's discrimination headroom without mutation overhead, and execution-gated neural tie-breaking resolves residual execution ties.

Realizing this idea surfaces three technical challenges that block naive combinations of test generation, coverage minimization, and neural reranking:
\begin{itemize}[leftmargin=1.2em,itemsep=1.5pt,topsep=2pt]
  \item \textbf{Challenge 1 (Blind behavioral separation without brittleness).} Generating tests solely from the issue specification and pre-patch code must surface both missing edge-case interactions and silent regressions on untouched sibling paths without embedding brittle implementation assumptions that falsely reject valid alternative repairs.
  \item \textbf{Challenge 2 (Post-saturation compression under real container budgets).} Compressing redundant suites down to $K \le 8$ tests cannot halt when modified-file branch exits saturate, because over a hundred valid-versus-defective patch pairs remain tied at saturation; at the same time, offline selection cannot rely on heavyweight mutation execution whose setup latency outweighs online runtime savings.
  \item \textbf{Challenge 3 (Execution-respecting tie resolution).} When several distinct candidate patches achieve identical execution scores on a compact suite, a neural ranker must break ties using full enclosing function context without ever overriding an execution difference to promote a regressing patch.
\end{itemize}

To solve these challenges one-to-one, we propose \sys (abbreviated \comput in tables), a three-stage offline verification framework (Figure~\ref{fig:architecture}b). First, \emph{Blind Three-Layer Atomic Synthesis} (Section~\ref{sec:method_blind}) addresses Challenge~1 by splitting blind test generation into three disjoint atomic calls: \texttt{Single} (atomic issue contracts), \texttt{Pair} (compositional interactions), and \texttt{Reg} (regression invariants on untouched code), using $13.4\%$ fewer prompt tokens than flat three-call prompting before offline container screening. Second, \emph{Post-Saturation Coverage-Reset Compilation} (\covreset, Section~\ref{sec:method_compile}) addresses Challenge~2 by tracing per-test branch exits on modified production files in a single lightweight pass ($4.03$\,s across three tasks, zero mutants) and applying classical additional branch prioritization with reset past saturation~\citep{rothermel2001prioritizing} rather than halting at saturation (with dual-channel \patchast v3 AST mutation evaluated as a heavier offline channel in ablation). Third, \emph{Execution-Gated Lexicographic Tie-Breaking} (\lextie(7B), Section~\ref{sec:method_hybrid}) addresses Challenge~3 by pairing the compact execution score with a parameter-free lexicographic term ($10^{-4} P_{\mathrm{ORM}}$) from a frozen zero-shot 7B coder model over full AST enclosing bodies. Returning to our motivating \texttt{ansible} case (\texttt{77658704}), \sys compiles an 8-test suite that passes all $8/8$ valid patches, rejects all $6/6$ regressions (\texttt{weak\_4} scores $7/8$), and lets \lextie(7B) select the valid patch \texttt{strong\_2}.

We evaluate \sys across 580 four-tier patches on 43 multi-file \swebpro tasks (39 matched) and 13 external SWE-bench Verified tasks, making four empirical and systems contributions:
\begin{enumerate}[leftmargin=1.4em,itemsep=1.5pt,topsep=2pt]
  \item \textbf{Role-Disentangled Synthesis and False-Rejection Reduction (Sections~\ref{sec:method_blind}, \ref{sec:results_synergy}, and~\ref{sec:results_behavior}).} Blind three-layer atomic synthesis halves valid-patch false-negative rates relative to flat three-call prompting even under symmetric retention of pre-fix-passing checks ($0.052$ vs.\ $0.098$ at $K=8$, $p_{\mathrm{perm}}=0.039$; $0.118$ vs.\ $0.284$ uncapped, $p_{\mathrm{perm}}=0.001$). Across 23 mixed-label tasks, compressing 612 three-layer tests to 130 ($-78.8\%$) retains $97.2\%$--$98.6\%$ ($70$--$71/72$) of clean defect detections and $100\%$ ($36/36$) of clean regression detections, grounded in concrete assertion-level flips on \texttt{77658704}.
  \item \textbf{Empirical Dissection of Post-Saturation Compilation (Section~\ref{sec:results_main}).} We show that behavioral discrimination persists past modified-file branch saturation ($116/172$ valid-versus-defective patch pairs tied at $100\%$ pass rate on the saturated prefix are separated by remaining zero-new-branch tests; appending even one random unused test from the identical prefix lifts \pwpure by $+9.08$ pp, $p_{\mathrm{holm}}=0.010$; same-prefix random fill lifts $+11.96$ pp; \covreset reaches $+14.33$ pp, $p_{\mathrm{holm}}=0.014$). Across all 39 matched tasks, zero-mutant \covreset beats stratified random selection on every ranking metric ($+4.6$ pp \pwpure, $p_{\mathrm{perm}}=0.006$; $+3.5$ pp \auroc, $12/0/13$, $p_{\mathrm{perm}}=0.0005$; $+2.1$ pp \passone, $11/0/28$, $p_{\mathrm{perm}}=0.001$), holds consistently across leave-one-repository-out folds, and matches heavyweight AST mutation with half its \vfnr ($0.052$ vs.\ $0.101$; $0/846$ hindsight mutation-swap gains).
  \item \textbf{Direct End-to-End Docker Latency Audit (Section~\ref{sec:results_cost}).} Across 1,152 live Docker candidate replays on three tasks (excluding retrieval, LLM synthesis, and 7B scoring), \covreset reduces aggregate container preparation and execution time by $10.9\%$ versus flat full suites ($376.0$\,s vs.\ $422.2$\,s, ahead from $N=1$ in aggregate) and by $21.1\%$ versus adaptive AST mutation ($476.3$\,s), which fails to break even over 128 runs due to $85.3$\,s of mutant preparation.
  \item \textbf{Execution-Gated Hybrid Verification and Deployment Boundaries (Sections~\ref{sec:hybrid} and~\ref{sec:discussion}).} Pairing \sys (\covreset) with zero-shot \lextie(7B) reaches $0.705$ \passone, $0.887$ \avgqual, $0.064$ \regrate, and $0.959$ \auroc ($+0.243$ \auroc over an adapted SWE-Gym verifier, $p_{\mathrm{perm}}=0.0004$), lifts sparse developer suites ($m \in \{1,2\}$) to $0.930$--$0.942$ \auroc ($p_{\mathrm{perm}}=0.002$) at $0.035$ \vfnr, reaches $0.0\%$ \vfnr under complete blind retrieval, and delineates reference-free and SWE-bench Verified transfer boundaries.
\end{enumerate}

\section{Structured Comp-UT}
\label{sec:method}

This section formalizes budgeted offline patch verification and presents the three modules of \sys (Figure~\ref{fig:architecture}b): \emph{Blind Three-Layer Atomic Synthesis} (Section~\ref{sec:method_blind}), \emph{Post-Saturation Coverage-Reset Compilation} (Section~\ref{sec:method_compile}), and \emph{Execution-Gated Lexicographic Tie-Breaking} (Section~\ref{sec:method_hybrid}). We walk through each stage on our motivating \texttt{ansible/nxos\_vrf\_af} task (\texttt{77658704}).

\subsection{Problem Formulation}
\label{sec:method_formulation}

We formalize repository-level patch verification under a strict online test budget and define the ground-truth patch quality hierarchy. Let a task be $x = (d, C_0)$, consisting of a public issue specification $d$ and the pre-patch repository $C_0$. Given $M$ candidate patches $\{p_1, \dots, p_M\}$, an official oracle test suite $T_{\mathrm{orig}} = T_{\mathrm{F2P}} \cup T_{\mathrm{P2P}}$ of fail-to-pass (F2P) and pass-to-pass (P2P) tests partitions each patch $p$ into three categories: \textbf{valid} (\texttt{pass}: passes all $T_{\mathrm{F2P}} \cup T_{\mathrm{P2P}}$), \textbf{partial} (passes all $T_{\mathrm{P2P}}$ but fails at least one test in $T_{\mathrm{F2P}}$), or \textbf{regression} (fails at least one test in $T_{\mathrm{P2P}}$). Writing $f(p)$ and $r(p)$ for pass fractions on $T_{\mathrm{F2P}}$ and $T_{\mathrm{P2P}}$, Equation~\eqref{eq:quality} defines monotonic ground-truth quality:
\begin{equation}
  q(p) =
  \begin{cases}
    1.0, & \text{if } p \text{ is valid}, \\
    0.5 + 0.5\,f(p), & \text{if } p \text{ is partial}, \\
    0.5\,r(p)\,f(p) < 0.5, & \text{if } p \text{ is a regression}.
  \end{cases}
  \label{eq:quality}
\end{equation}
Offline, after candidate tests are synthesized blindly from $(d, C_0)$, a reference fix $p^*$ is available to screen tests and extract execution signals without touching any candidate patch $p_i$. Under an online budget cap $K \in \{6, 8, 12\}$, the goal is to compile a compact suite $S$ ($|S| \le K$) and an optional parameter-free tie-breaker that maximize \passone, \avgqual, \pwpure, \auroc, and \rejat while minimizing \regrate, \vfnr, and end-to-end container wall-clock time. On \texttt{77658704}, $M=14$ candidates comprise $8$ valid patches ($q=1.0$) and $6$ regressions ($q<0.5$, including \texttt{weak\_4}), so any verifier that fails to penalize \texttt{weak\_4} suffers an immediate top-1 regression.

\subsection{Blind Three-Layer Atomic Synthesis}
\label{sec:method_blind}

To address Challenge~1 (isolating requirements from regression invariants without brittle assumptions or reference leakage), \sys separates blind test generation into three disjoint atomic prompts. Generation operates under \textbf{strict physical blind isolation}: the LLM sees only $(d, C_{\mathrm{blind}})$ retrieved from the issue description and pre-patch repository $C_0$, with zero access to $p^*$ or $T_{\mathrm{orig}}$. Three dedicated calls target non-overlapping behavioral roles:
\begin{enumerate}[leftmargin=1.4em,itemsep=1.5pt,topsep=2pt]
  \item \textbf{\texttt{Single} (Atomic contracts):} short unit checks asserting one requirement or boundary condition from $d$ per test, reducing incidental implementation assumptions that falsely reject valid alternative fixes.
  \item \textbf{\texttt{Pair} (Compositional interactions):} tests combining two interacting parameters, states, or branches from $d$ to catch \texttt{partial} repairs that handle individual clauses in isolation.
  \item \textbf{\texttt{Reg} (Regression invariants):} assertions on untouched sibling functions and adjacent code paths in $C_{\mathrm{blind}}$ whose behavior must remain invariant across the edit.
\end{enumerate}

Offline container screening then executes the raw synthesized pool on the unpatched base (\texttt{nop}) and the isolated reference-patched repository (\texttt{golden}). Every retained test must pass on \texttt{golden}. Tests from the \texttt{Reg} call that pass on both \texttt{nop} and \texttt{golden} form the regression-invariant pool $T_{\mathrm{reg}}$; tests that fail on \texttt{nop} and pass on \texttt{golden} (including any bug-reproducing checks emitted during \texttt{Reg}) form the functional pool $T_{\mathrm{func}}$ with layer labels preserved. Because each prompt specifies a narrow atomic scope rather than broad monolithic generation, three-layer synthesis consumes $33{,}199$ mean tokens per task versus $38{,}357$ for flat three-call prompting (\promptthree; $-13.4\%$, Appendix Table~\ref{tab:tokens}). On \texttt{77658704}, this stage produces $20$ screened layered tests, including the three-line VRF address-family invariant in $T_{\mathrm{reg}}$ that all $52$ flat tests omit.

\subsection{Post-Saturation Coverage-Reset Compilation}
\label{sec:method_compile}

To address Challenge~2 (compressing redundant suites to $K \le 8$ without losing post-saturation discrimination or paying heavy mutation overhead), \sys compiles the screened pool $T = T_{\mathrm{func}} \cup T_{\mathrm{reg}}$ using lightweight modified-file branch tracing and post-saturation greedy reset (\covreset, Algorithm~\ref{alg:cov_reset}).

\para{Lightweight Modified-File Branch Tracing}
In a single offline pass on the isolated reference-patched container (\texttt{golden}), we trace Python bytecode branch exits for each screened test $t \in T$ over all production \texttt{.py} files modified by $p^*$ (\texttt{ModFile} scope), recording the set of observed branch arcs $B(t)$ without generating or executing any mutants. Across our timed benchmark tasks, tracing completes in $4.03$\,s total ($4.86$\,s mean across all 39 tasks), compared with $85.34$\,s for generating and running AST mutants.

\para{Greedy Marginal Selection with Post-Saturation Reset}
Standard coverage-based test-suite minimization stops as soon as no remaining test covers an unseen branch exit~\citep{harrold1993methodology,yoo2012regression}. On real patches, however, two tests that traverse identical control-flow exits on $p^*$ frequently assert different state transitions or edge values on defective candidates (we observe 116 valid-versus-defective patch pairs still tied at $100\%$ pass rate on the saturated prefix; Section~\ref{sec:results_main}). Rather than proposing a new selection heuristic, Algorithm~\ref{alg:cov_reset} directly instantiates classical additional branch-coverage prioritization with reset~\citep{rothermel2001prioritizing}: at each step, it chooses the unselected test maximizing newly covered branch exits $|B(t) \setminus C|$, breaking ties by total branch coverage $|B(t)|$ and pool order. Whenever marginal branch gain reaches zero ($\max_t |B(t) \setminus C| = 0$) while budget remains ($|S| < K$), instead of halting, the compiler resets the covered set $C \leftarrow \emptyset$ and begins a new coverage round over the remaining unused tests until $|S| = K$. Online, a candidate patch $p$ receives execution score $s_{\mathrm{exec}}(p) = \frac{1}{|S|} \sum_{t \in S} \mathbb{I}[t(p)=\text{pass}]$, with collection crashes assigned $0.0$.

\begin{widealgorithm}[t!]
\caption{Post-Saturation Coverage-Reset Compilation (\covreset, \sys default)}
\label{alg:cov_reset}
\footnotesize
\raggedright
\begin{algorithmic}[1]
\REQUIRE Screened three-layer pool $T = T_{\mathrm{func}} \cup T_{\mathrm{reg}}$ in deterministic pool order; per-test modified-file branch-exit sets $\{B(t)\}_{t \in T}$ traced on \texttt{golden}; online budget cap $K$.
\ENSURE Compiled compact suite $S$ ($|S| \le K$).
\STATE Initialize $S \leftarrow \emptyset$, remaining pool $R \leftarrow T$, covered branch set $C \leftarrow \emptyset$.
\WHILE{$R \neq \emptyset$ \AND $|S| < K$}
  \STATE Compute marginal branch gain $g(t) \leftarrow |B(t) \setminus C|$ for all $t \in R$.
  \IF{$\max_{t \in R} g(t) = 0$}
    \IF{$\exists\, t \in R$ with $B(t) \neq \emptyset$}
      \STATE Reset $C \leftarrow \emptyset$ and recompute $g(t) \leftarrow |B(t)|$ for all $t \in R$. \COMMENT{Post-saturation reset}
    \ELSE
      \STATE Pop earliest $t^\star \in R$, append $t^\star$ to $S$, and \textbf{continue}.
    \ENDIF
  \ENDIF
  \STATE Select $t^\star \leftarrow \arg\max_{t \in R}\bigl(g(t),\, |B(t)|,\, -\mathrm{idx}(t)\bigr)$.
  \STATE Move $t^\star$ from $R$ to $S$ and update $C \leftarrow C \cup B(t^\star)$.
\ENDWHILE
\RETURN $S$.
\end{algorithmic}
\end{widealgorithm}

\para{Alternative Mutation-Channel Compiler (\patchast v3)}
To isolate whether syntax-level fault injection adds value over lightweight branch tracing, we also implement a dual-channel mutation compiler (\patchast v3, detailed in Appendix Algorithm~\ref{alg:selection}) that synthesizes up to $20$ functional AST mutants (\texttt{Func-AST}) on modified lines and $8$ regression AST mutants (\texttt{Reg-AST}) on adjacent untouched lines, deduplicates kill signatures, reserves an explicit regression quota $\rho_{\mathrm{reg}}=0.20$ (or integer $k_{\mathrm{reg}}$), and runs greedy submodular coverage~\citep{nemhauser1978submodular} in either \texttt{Fixed-K} or early-stopping \texttt{Adaptive-K} mode. Section~\ref{sec:results_main} and Section~\ref{sec:results_cost} compare both channels under identical pools and containers.

Walking through \texttt{77658704}, Algorithm~\ref{alg:cov_reset} compiles the 20 screened tests into $8$ checks ($3$ regression invariants and $5$ functional tests), retaining the decisive VRF address-family invariant. All $8/8$ valid patches pass $8/8$ tests, while all $6/6$ regressions fail at least one check (\texttt{weak\_4} scores $7/8$, and two other regressions score $4/8$ and $3/8$).

\subsection{Execution-Gated Lexicographic Tie-Breaking}
\label{sec:method_hybrid}

To address Challenge~3 (breaking ties among execution-equivalent patches without allowing neural errors to promote regressions), \sys pairs compact execution gating with a frozen zero-shot AST-context verifier (\lextie(7B)).

Truncated $\pm 8$-line diff hunks omit untouched sibling branches inside edited functions. For each modified Python file, we parse the pre-patch source with Python's \texttt{ast} module and extract the full enclosing \texttt{FunctionDef}, \texttt{AsyncFunctionDef}, or \texttt{ClassDef} bodies alongside the candidate diff ($4{,}096$-token cap; $\text{max\_user\_chars}=14{,}000$). Querying frozen zero-shot \texttt{Qwen/\allowbreak{}Qwen2.5-\allowbreak{}Coder-\allowbreak{}7B-\allowbreak{}Instruct}~\citep{hui2024qwen25coder} (denoted \texttt{Base-7B ORM} standalone or \texttt{AST-7B} as tie-breaker), we compute single-token \texttt{YES}/\texttt{NO} logits (\texttt{YES} $= 14004$, \texttt{NO} $= 8996$) to obtain $P_{\mathrm{ORM}}(p) = \sigma(\ell_{\mathrm{YES}}(x,p) - \ell_{\mathrm{NO}}(x,p))$, and fuse it lexicographically with $s_{\mathrm{exec}}(p)$:
\begin{equation}
  S_{\mathrm{hybrid}}(p) =
  \begin{cases}
    s_{\mathrm{exec}}(p) + \varepsilon\, P_{\mathrm{ORM}}(p), & \text{if } s_{\mathrm{exec}}(p) \text{ is available}\ (\varepsilon = 10^{-4}), \\
    P_{\mathrm{ORM}}(p), & \text{otherwise (fallback)}.
  \end{cases}
  \label{eq:hybrid_score}
\end{equation}
Because the smallest nonzero execution difference on any suite of size $|S| \le K$ is $1/|S| \gg \varepsilon$, the parameter-free neural term in Equation~\eqref{eq:hybrid_score} can only order ties and can never override a failing test. Completing our walkthrough on \texttt{77658704}, execution gating eliminates all six regressions (\texttt{weak\_4} at $7/8 < 8/8$), and \lextie(7B) cleanly orders the eight tied $8/8$ valid patches to choose \texttt{strong\_2}, even though the standalone ORM assigned higher probability to \texttt{weak\_4} ($0.947$ vs.\ $0.932$).

\section{Experimental Setup}
\label{sec:setup}

This section specifies the four-tier benchmark pool, blind isolation protocol, evaluation populations, metrics, and statistical testing procedures used throughout Sections~\ref{sec:results} and~\ref{sec:hybrid}.

\para{Benchmark and Four-Tier Candidate Patch Pool}
We study 43 completed multi-file Python tasks from \swebpro v2.0.0~\citep{deng2025swebenchpro}, comprising 14 \texttt{ansible}, 14 \texttt{openlibrary} and 15 \texttt{qutebrowser} tasks. Three gateway tiers produced 172 (\texttt{gpt-6-astra}), 162 (\texttt{k3.1-pro}) and 172 (\texttt{qwen3.8-max}) graded patches. Three blind attempts per task with the public \texttt{Qwen/\allowbreak{}Qwen2.5-Coder-7B-Instruct} checkpoint~\citep{hui2024qwen25coder} added 74 applicable patches across 34 tasks. This last tier (\texttt{open\_weak}) contributes 3 valid, 37 partial and 34 regressing patches. The full pool has 580 graded records (539 distinct task--patch hashes), comprising 327 valid, 177 partial and 76 regressing patches. The pooled valid fraction is $56.4\%$. Uniform selection within tasks gives mean \passone $0.548$ and \regrate $0.136$ when each task has equal weight.

\para{Blind Isolation and Baselines}
All synthetic pools use the same generator (\texttt{qwen3.8-flash}). We compare one-call prompts, three flat calls (\promptthree), three role-specific calls, and their combinations. The reference fix enters only after generation. We compare selected suites with the uncapped \texttt{Full-Pool}, the human oracle \origut, random patch selection and a zero-shot ORM. At each cap $K\in\{6,8,12\}$ we limit selection to the smallest eligible pool size on the task. The flat selector assigns tests to the two channels by their \texttt{nop} outcomes. Ordinary \texttt{Random-K} samples uniformly without replacement. \texttt{StratRandom-K} reserves the same regression share ($\rho_{\mathrm{reg}}=0.20$) as the fixed selector. We average randomized controls over 20 seeds within each task unless explicitly marked as a single draw.

\para{Analysis Populations}
The intention-to-treat (ITT) set contains 43 tasks. On four tasks lacking a common nonempty pool, synthetic arms use the corresponding fallback (uniform choice or ORM score). The matched set (M) contains 39 tasks with 527 graded records, representing 489 distinct task--patch hashes. Two records lack complete execution scores. The primary matched analysis uses 525 records. Hybrid and flip analyses retain 527 with fallback scoring (Section~\ref{sec:hybrid_main}).

\para{Metrics and Statistical Protocol}
We average task-level scores, giving tied top patches equal weight. \passone and \regrate are the probabilities of selecting a valid and a regressing patch, respectively. We also report mean selected quality (\avgqual). Strict pairwise accuracy (\pwpure) counts correctly ordered pairs of distinct patch hashes with unequal quality, giving score ties zero credit. Defect area under the receiver operating characteristic curve (\auroc) and defect rejection at a valid-patch false-negative rate of at most $5\%$ (\rejat) require both valid and defective patches. The primary analysis has 31 eligible tasks for \pwpure, 25 for \auroc and \rejat, and 29 for the valid-patch false-negative rate (\vfnr). With fallback these first two counts rise to 32 and 26. Regression and buggy-patch rejection (\regrej, \buggyrej), preference-pair accuracy (\texttt{DPO Acc}) and pooled regression AUROC (\text{Pooled RegAUC}) are diagnostics.

The inference unit is a task. Paired percentile bootstrap confidence intervals (CIs) resample tasks, treating them as independent within this benchmark. We use two-sided sign flips on nonzero differences. The original analyses use exact enumeration through 14 nonzero tasks and at least 5,000 random flips above that threshold. We recompute the six primary $K=8$ contrasts and three exploratory interactions by exact enumeration with 50,000 bootstrap draws for their CIs. Within each cap the primary Holm family~\citep{holm1979simple} comprises three metrics against each of two controls. We adjust interactions and ablations as separate exploratory families. Other intervals and tests are unadjusted. Three repositories provide limited information about variation across projects.

\para{External Comparisons}
We use the SWE-Gym MoatlessTools-7B-Verifier checkpoint~\citep{pan2025swegym} as a standalone scorer on the same candidates, with local code spans in place of trajectory retrieval. Separately, we evaluate 13 tasks from four other repositories on SWE-bench Verified~\citep{jimenez2024swebench}. Their labels record official resolution only. We keep these exploratory results separate from the Pro estimates.

\section{Execution Results and Ablations}
\label{sec:results}

This section evaluates the execution-only components of \sys across the 39 matched \swebpro tasks (525 completely scored patches; 580 total across 43 ITT tasks). We first establish overall capped verification accuracy and dissect why post-saturation coverage reset outperforms both early-stopping and heavyweight mutation selection (Section~\ref{sec:results_main}). We then isolate the independent gain of blind three-layer synthesis under symmetric screening (Section~\ref{sec:results_synergy}), inspect what verification behavior survives compression at the assertion level (Section~\ref{sec:results_behavior}), analyze regression quotas and sparse developer-test augmentation (Section~\ref{sec:results_sparse}), and measure real 128-evaluation end-to-end Docker wall-clock latency (Section~\ref{sec:results_cost}).

\subsection{Overall Execution Verification and Compilation Signal Ablations}
\label{sec:results_main}

We compare \sys against single-call prompts, flat three-call pools (\promptthree), stratified random selection, early-stop coverage, and dual-channel AST mutation selectors at the primary cap $K=8$ (mean effective budget $7.72$ tests). Table~\ref{tab:main_k8} reports the end-to-end execution-only benchmark, and Table~\ref{tab:selector_baselines} isolates compilation signals on the identical screened three-layer pool.

\begin{widetable}[t!]
\centering
\caption{\textbf{Execution-only verification at cap $K=8$.} Matched estimates use 39 tasks and 525 completely scored patches after excluding \texttt{fad4a40a/weak\_1} and \texttt{e57b6e0e/open\_weak\_2}; ITT includes four additional tasks with fallback. \pwpure uses 31 tasks, \auroc and \rejat use 25, and \vfnr uses 29. Bold blue entries mark the best capped synthetic values. Tables~\ref{tab:selector_baselines} and~\ref{tab:app_full_k8} provide full same-pool ablations and additional metrics.}
\label{tab:main_k8}
\begin{adjustbox}{max width=\textwidth}
\scriptsize
\setlength{\tabcolsep}{2.9pt}
\begin{tabular}{l r c c c c c c c c}
\toprule
\textbf{Pool \& Compiler} & \textbf{Tests} & \shortstack{\textbf{Pass@1}\\\textbf{(M / ITT)}} & \shortstack{\textbf{RegRate}\\\textbf{(M / ITT)}} & \textbf{PW(Pure)} & \textbf{Reg Rej} & \textbf{Buggy Rej} & \textbf{FNR $\downarrow$} & \textbf{AUROC} & \textbf{Rej@5\%} \\
\midrule
\origut (Human Oracle) & 48.59 & 0.744 / 0.721 & 0.047 / 0.043 & 0.990 & 1.000 & 1.000 & 0.000 & 1.000 & 1.000 \\
\promptthree + Full-Pool & 54.56 & 0.710 / 0.684 & 0.075 / 0.070 & 0.876 & 0.920 & 0.779 & 0.252 & 0.942 & 0.842 \\
\midrule
\naiveut (1-call) & 7.72 & 0.663 / 0.642 & 0.091 / 0.085 & 0.739 & 0.768 & 0.566 & 0.075 & 0.866 & 0.721 \\
\naiveut + \patchast & 7.72 & 0.678 / 0.655 & 0.078 / 0.073 & 0.796 & 0.800 & 0.646 & 0.085 & 0.908 & 0.792 \\
Prompt-Comp-UT (1-call) & 7.56 & 0.664 / 0.642 & 0.093 / 0.086 & 0.715 & 0.742 & 0.551 & \best{0.037} & 0.874 & 0.747 \\
\promptthree + Random-K & 7.72 & 0.678 / 0.655 & 0.083 / 0.077 & 0.778 & 0.819 & 0.645 & 0.102 & 0.898 & 0.768 \\
\promptthree + \patchast (Fix) & 7.72 & 0.671 / 0.649 & 0.085 / 0.079 & 0.785 & 0.845 & \best{0.697} & 0.151 & 0.903 & 0.778 \\
\midrule
3-Layer + Random-K & 7.72 & 0.669 / 0.647 & 0.077 / 0.072 & 0.792 & 0.821 & 0.609 & 0.059 & 0.902 & 0.790 \\
3-Layer + StratRandom-K & 7.72 & 0.670 / 0.647 & 0.075 / 0.070 & 0.794 & 0.833 & 0.614 & 0.052 & 0.903 & 0.799 \\
3-Layer + \patchast v3 (Fix) & 7.72 & 0.682 / 0.658 & 0.066 / 0.062 & 0.839 & \best{0.872} & 0.651 & 0.101 & 0.934 & 0.860 \\
3-Layer + \patchast v3 (Adp) & \best{5.41} & 0.689 / 0.665 & 0.066 / 0.062 & 0.807 & 0.851 & 0.632 & 0.058 & 0.927 & 0.840 \\
\oursrow \textbf{\sys (\covreset, Ours)} & 7.72 & \best{0.691 / 0.667} & \best{0.065 / 0.061} & \best{0.840} & 0.870 & 0.617 & 0.052 & \best{0.938} & \best{0.876} \\
\bottomrule
\end{tabular}
\end{adjustbox}
\end{widetable}

On the matched three-layer pool at $K=8$, \sys (\covreset) achieved the strongest overall capped performance across ranking, selection, and false-rejection metrics: \passone $0.691$, \regrate $0.065$, \pwpure $0.840$, \auroc $0.938$, \rejat $0.876$, and \vfnr $0.052$ (Table~\ref{tab:main_k8}). Compared against \texttt{StratRandom-K} (20 seeds) on the identical pool, \sys improved \pwpure by $+4.63$ pp (95\% CI $[+1.59, +8.16]$ pp, $15/2/14$ wins/losses/ties, $p_{\mathrm{perm}}=0.0064$), \auroc by $+3.47$ pp ($12/0/13$, $p_{\mathrm{perm}}=0.0005$), \rejat by $+7.78$ pp ($12/0/13$, $p_{\mathrm{perm}}=0.0005$), and \passone by $+2.12$ pp ($11/0/28$, $p_{\mathrm{perm}}=0.0010$), while cutting \regrate by $-1.00$ pp ($0/6/33$, $p_{\mathrm{perm}}=0.0312$) with no increase in \vfnr ($0.0523$ vs.\ $0.0517$, $p_{\mathrm{perm}}=1.0$). Relative to the uncapped 54.56-test flat pool, \sys used $7.1\times$ fewer tests while reducing \vfnr nearly fivefold ($0.052$ vs.\ $0.252$), lowering \regrate ($0.065$ vs.\ $0.075$), and improving \rejat ($0.876$ vs.\ $0.842$). At $K=12$ ($10.77$ tests), \sys reached \pwpure $0.851$, \auroc $0.938$, and \vfnr $0.055$ (Appendix Table~\ref{tab:app_selector_sens}).

\begin{widetable}[t!]
\centering
\caption{\textbf{Same-pool compiler comparison at cap $K=8$ on the screened three-layer pool.} Tests and regression checks (RegT) are task means across 39 matched tasks. Standalone columns use 525 matched records; the final three columns add \lextie(7B) on 527 matched records. \texttt{Cov-EarlyStop} halts at modified-file branch saturation and \texttt{Cov-Reset+1} stops one test past saturation.}
\label{tab:selector_baselines}
\begin{adjustbox}{max width=\textwidth}
\scriptsize
\setlength{\tabcolsep}{2.9pt}
\begin{tabular}{l r r c c c c c c c}
\toprule
\textbf{Same-Pool Compiler ($K=8$)} & \textbf{Tests} & \textbf{RegT} & \textbf{PW(Pure)} & \textbf{AUROC} & \textbf{Rej@5\%} & \textbf{FNR $\downarrow$} & \shortstack{\textbf{+7B}\\\textbf{Pass@1}} & \shortstack{\textbf{+7B}\\\textbf{RegRate}} & \shortstack{\textbf{+7B}\\\textbf{AUROC}} \\
\midrule
StratRandom-K (20 seeds) & 7.72 & 1.41 & 0.7939 & 0.9035 & 0.7987 & 0.0517 & 0.670 & 0.090 & 0.917 \\
\texttt{Cov-EarlyStop} (ModFile) & 4.18 & 1.72 & 0.6969 & 0.8746 & 0.7525 & \best{0.0351} & 0.679 & 0.090 & 0.918 \\
PlainGreedy-Mutant (Reset) & 7.72 & 1.05 & 0.7843 & 0.9034 & 0.8085 & 0.0523 & 0.705 & 0.064 & 0.910 \\
\patchast v3 (Fix, Mut.\ Alt.) & 7.72 & 1.41 & 0.8395 & 0.9341 & 0.8605 & 0.1011 & 0.692 & 0.064 & 0.955 \\
\patchast v3 (Adp, Mut.\ Alt.) & 5.41 & 1.36 & 0.8070 & 0.9274 & 0.8405 & 0.0580 & 0.705 & 0.064 & 0.956 \\
\sys (\texttt{Cov-Reset+1}, compact) & \best{5.05} & 1.79 & 0.8030 & 0.9120 & 0.8111 & \best{0.0351} & \best{0.705} & \best{0.064} & 0.946 \\
\oursrow \textbf{\sys (\covreset, Ours)} & 7.72 & 2.03 & \best{0.8402} & \best{0.9382} & \best{0.8765} & 0.0523 & \best{0.705} & \best{0.064} & \best{0.959} \\
\bottomrule
\end{tabular}
\end{adjustbox}
\end{widetable}

\para{Why post-saturation continuation matters}
Stopping greedy branch coverage as soon as modified-file exits saturate (\texttt{Cov-EarlyStop}, mean $4.18$ tests) left \pwpure at $0.6969$ (Table~\ref{tab:selector_baselines}). Continuing past saturation with \sys (\covreset) lifted \pwpure by $+14.33$ pp to $0.8402$ (95\% CI $[+5.21, +25.64]$ pp, $10/0/21$ wins/losses/ties, Holm-adjusted $p_{\mathrm{holm}}=0.0137$ across nine post-saturation continuation rules; Figure~\ref{fig:frontier_amortization}b and Appendix Table~\ref{tab:app_saturation}). Same-prefix continuation controls isolate what drives this gain: keeping the identical saturated branch prefix and repeating an already-selected test changed \pwpure by only $+0.18$ pp ($0.6988$, $p_{\mathrm{perm}}=0.188$), ruling out score reweighting, whereas appending a single unused test uniformly at random from the identical prefix ($5.05$ tests) raised \pwpure by $+9.08$ pp to $0.7878$ ($p_{\mathrm{holm}}=0.0099$), and filling all remaining slots to $K=8$ uniformly at random from that same prefix (\texttt{Same-Prefix RandomFill}, $7.72$ tests) recovered $+11.96$ pp to $0.8165$ ($p_{\mathrm{perm}}=0.0010$). Relative to \texttt{Same-Prefix RandomFill}, deterministic \covreset added a consistent further lift across every metric ($+2.36$ pp \pwpure, $8/3/20$, $p_{\mathrm{perm}}=0.183$; $+1.96$ pp \auroc, $4/0/21$; $+1.28$ pp \passone, $4/0/35$; $+2.57$ pp hybrid \auroc, $4/0/22$; $-0.52$ pp \vfnr), confirming that continuing past coverage saturation provides the primary discrimination gain while resetting adds modest, zero-loss refinement rather than a statistically separated advantage over same-prefix random fill on \pwpure alone. Direct pair inspection confirmed the underlying mechanism: among $321$ unequal-quality patch pairs tied on the saturated branch prefix, $207$ were separated by remaining tests with zero new branch exits, including $116/172$ valid-versus-defective pairs that passed $100\%$ of the saturated prefix across four tasks (\texttt{106909db}, \texttt{a7d2a4e0}, \texttt{5de7de19}, \texttt{35168ade}). A compact stopping variant (\texttt{Cov-Reset+1}, $5.05$ tests) already matched the full hybrid \passone ($0.705$) and \regrate ($0.064$) across all 39 tasks with $0.035$ \vfnr.

\para{Why lightweight \covreset outperforms heavyweight AST mutation}
Table~\ref{tab:selector_baselines} also evaluates replacing lightweight branch tracing with syntax-level AST mutation (\patchast v3). Although dual-channel \patchast v3 (\texttt{Fix}) beat \texttt{StratRandom-K} ($+4.56$ pp \pwpure, $p_{\mathrm{holm}}\le 0.0181$, Table~\ref{tab:holm}) and outperformed plain merged-mutant coverage ($+5.51$ pp), \sys (\covreset) achieved higher \pwpure ($0.8402$ vs.\ $0.8395$), higher \auroc ($0.9382$ vs.\ $0.9341$), higher \rejat ($0.8765$ vs.\ $0.8605$), and nearly half the \vfnr ($0.0523$ vs.\ $0.1011$) while requiring zero mutants. To verify whether hybridizing both signals could extract additional value, we tested an on-demand mutation protocol that probes static mutant sites only on branch-tied test pairs sharing identical branch sets and pre-fix outcomes (triggered on 36/39 tasks). Capping probes at two or four per task cut mutant executions by $93.2\%$ ($72$ vs.\ $1{,}061$) and $86.7\%$ ($141$ vs.\ $1{,}061$) in live Docker runs across all 39 tasks, but left \pwpure ($0.8402$), \auroc ($0.9382$), and hybrid \passone ($0.7051$) identical. An exhaustive hindsight oracle over all $846$ allowed single-test branch-tied swaps improved \pwpure in $0/846$ cases ($800$ unchanged, $46$ worse; Appendix Table~\ref{tab:app_ondemand}). Lightweight coverage reset thus captures the full discrimination headroom of the three-layer pool without mutation overhead.

\begin{widetable}[t!]
\centering
\caption{\textbf{Component ablations of the mutation-channel alternative (\patchast v3 \texttt{Fix}) at $K=8$.} Each row removes one rule from Algorithm~\ref{alg:selection}. Changed counts tasks (out of 39) whose suite differs from the full rule; the last column adds \lextie(7B).}
\label{tab:component_ablation}
\begin{adjustbox}{max width=\textwidth}
\scriptsize
\setlength{\tabcolsep}{3.2pt}
\begin{tabular}{l r r c c c c c c}
\toprule
\textbf{Mutation-Channel Ablation ($K=8$)} & \textbf{Tests} & \textbf{Changed} & \textbf{PW(Pure)} & \textbf{AUROC} & \textbf{Rej@5\%} & \textbf{FNR} & \textbf{Pass@1} & \shortstack{\textbf{+7B}\\\textbf{Pass@1}} \\
\midrule
Full \patchast v3 (Fix) & 7.72 & 0 & 0.8395 & 0.9341 & 0.8605 & 0.1011 & 0.682 & 0.692 \\
No regression channel & 7.64 & 32 & 0.8057 & 0.9056 & 0.8178 & 0.0977 & 0.665 & 0.641 \\
No column deduplication & 7.72 & 2 & 0.8395 & 0.9374 & 0.8605 & 0.0724 & 0.691 & 0.705 \\
No distinct-signature rule & 7.72 & 7 & 0.8386 & 0.9341 & 0.8605 & 0.1011 & 0.682 & 0.692 \\
No signature frequency penalty & 7.72 & 5 & 0.8395 & 0.9341 & 0.8605 & 0.1011 & 0.682 & 0.692 \\
No layer balance & 7.72 & 28 & 0.8287 & 0.9241 & 0.8405 & 0.1011 & 0.675 & 0.692 \\
No lexical novelty & 7.72 & 35 & 0.7915 & 0.9008 & 0.7938 & 0.1011 & 0.665 & 0.667 \\
No mutant signals & 7.72 & 31 & 0.8203 & 0.9199 & 0.8138 & 0.0724 & 0.673 & 0.667 \\
\bottomrule
\end{tabular}
\end{adjustbox}
\end{widetable}

\para{Rule-level ablations and cross-repository stability}
Inside the mutation-channel alternative (Table~\ref{tab:component_ablation}), removing the regression channel caused the sharpest drop in hybrid \passone ($0.692 \to 0.641$) and removing lexical diversity caused the largest drop in \pwpure ($-4.80$ pp), while removing all mutant signals lowered \pwpure by only $1.91$ pp and lowered \vfnr ($0.101 \to 0.072$). For our default \covreset compiler, leave-one-repository-out (LORO) checks confirmed positive selection gains across every repository (\texttt{ansible} $+7.35$ pp, \texttt{openlibrary} $+2.70$ pp, \texttt{qutebrowser} $+3.20$ pp) with statistically significant \auroc and \rejat gains in every dropped-repository fold ($p_{\mathrm{perm}} \le 0.0156$; Table~\ref{tab:loro} and Appendix Table~\ref{tab:app_loro}). Figure~\ref{fig:frontier_amortization}a tracks hybrid \auroc across caps $K \in \{2,4,6,8,10,12\}$: \covreset leads at $K \in \{2,4\}$ and peaks at $K=8$--$12$ ($0.959$, beating 55-test flat hybrids at $0.954$), whereas around $4.4$--$6.0$ tests ($K=6$) the mutation variants attain slightly higher hybrid \auroc ($0.941$--$0.943$ vs.\ $0.927$) at double the \vfnr ($0.055$--$0.069$ vs.\ $0.035$) and $6\times$ higher offline preparation time.

\begin{widetable}[t!]
\centering
\caption{\textbf{Leave-one-repository-out (LORO) stability for default \sys (\covreset) at $K=8$.} Same-pool \covreset minus \texttt{StratRandom-K} (20 seeds) on the primary matched set (525 patches). Parentheses report nonzero task counts (nz) or unadjusted sign-flip $p_{\mathrm{perm}}$; Appendix Table~\ref{tab:app_loro} adds $K=12$ and mutation-channel sensitivity.}
\label{tab:loro}
\begin{adjustbox}{max width=\textwidth}
\scriptsize
\setlength{\tabcolsep}{3.2pt}
\begin{tabular}{l c c c c c}
\toprule
\textbf{Evaluated Repositories} & \shortstack{\textbf{PW(Pure)}\\$n$ (nz)} & \shortstack{\textbf{PW(Pure)}\\Mean $\Delta$ [95\% CI] ($p$)} & \shortstack{\textbf{AUROC(Def)}\\$n$: $\Delta$ ($p$)} & \shortstack{\textbf{Rej@FNR$\le$5\%}\\$n$: $\Delta$ ($p$)} & \shortstack{\textbf{Dropped Repo}\\\textbf{PW(Pure) ($n$)}} \\
\midrule
All 3 repositories & 31 (17) & $+0.0463$ $[+0.0152, +0.0824]$ ($0.0056$) & 25: $+0.0347$ ($0.0005$) & 25: $+0.0778$ ($0.0005$) & -- \\
\midrule
Drop \texttt{ansible} (\texttt{ol}+\texttt{qb}) & 19 (9) & $+0.0291$ $[+0.0018, +0.0616]$ ($0.0781$) & 15: $+0.0209$ ($0.0156$) & 15: $+0.0638$ ($0.0156$) & $+0.0735$ (12) \\
Drop \texttt{openlibrary} (\texttt{ans}+\texttt{qb}) & 20 (10) & $+0.0569$ $[+0.0143, +0.1091]$ ($0.0273$) & 17: $+0.0402$ ($0.0156$) & 17: $+0.0733$ ($0.0156$) & $+0.0270$ (11) \\
Drop \texttt{qutebrowser} (\texttt{ans}+\texttt{ol}) & 23 (15) & $+0.0512$ $[+0.0144, +0.0964]$ ($0.0172$) & 18: $+0.0411$ ($0.0020$) & 18: $+0.0937$ ($0.0020$) & $+0.0320$ (8) \\
\bottomrule
\end{tabular}
\end{adjustbox}
\end{widetable}

\begin{widefigure}[t!]
  \centering
  \includegraphics[width=0.96\textwidth]{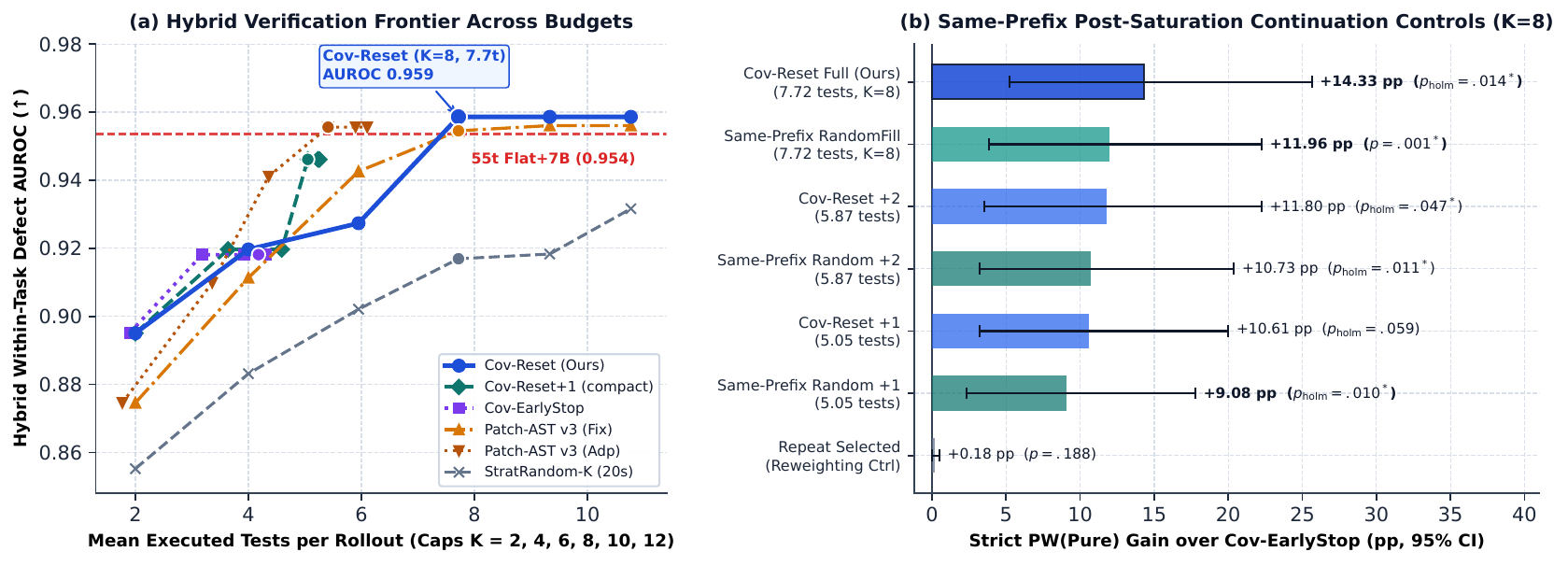}
  \caption{\textbf{Hybrid budget frontier and same-prefix post-saturation continuation controls.} \textbf{(a)} Hybrid within-task defect \auroc on 26 mixed tasks across caps $K \in \{2,4,6,8,10,12\}$ (larger markers at $K=8$): \covreset leads at $K \in \{2,4\}$ and peaks at $K=8$--$12$ ($0.959$, exceeding 55-test flat hybrids at $0.954$), while adaptive mutation reaches slightly higher \auroc around five to six tests at higher \vfnr and $6\times$ offline preparation time. \textbf{(b)} Strict \pwpure gains (pp, 95\% paired task CIs) over \texttt{Cov-EarlyStop} at $K=8$ from the identical saturated branch prefix: repeating a selected test adds $+0.18$ pp, whereas appending unused tests recovers $+9.08$ to $+11.96$ pp randomly and $+14.33$ pp with \covreset.}
  \Description{Two-panel plot showing (a) hybrid within-task defect AUROC across budgets K=2 to 12 for Cov-Reset, Cov-Reset+1, Cov-EarlyStop, Patch-AST variants, and StratRandom-K, and (b) horizontal bar plot with 95 percent CIs comparing same-prefix post-saturation continuation rules against Cov-EarlyStop at K=8.}
  \label{fig:frontier_amortization}
\end{widefigure}

\subsection{Independent Synthesis Gain Under Symmetric Screening}
\label{sec:results_synergy}

We next isolate the independent contribution of \emph{Blind Three-Layer Atomic Synthesis} from test screening and selection. Under standard bug-reproduction screening, flat prompts retain only \texttt{nop}-failing checks ($54.56$ tests/task). Auditing the raw \promptthree outputs across all 39 matched tasks showed that flat prompts also emitted a mean of $11.62$ \texttt{nop}-passing, \texttt{golden}-passing tests per task (present on 28/39 tasks). Table~\ref{tab:symmetric_screening} therefore evaluates a symmetric control, \promptthree (\texttt{+P2P}), applying the exact same eligibility filter to both pools.

\begin{widetable}[t!]
\centering
\caption{\textbf{Symmetric screening audit retaining \texttt{nop}-passing (\texttt{P2P}) tests for \promptthree ($K=8$, 39 matched tasks, Primary-525 / Hybrid-527).} Stars mark unadjusted paired sign-flip $p_{\mathrm{perm}} < 0.05$ for three-layer minus symmetric flat \promptthree (\texttt{+P2P}) under the identical selector. Branch tracing was collected on the three-layer pool ($1{,}020$ tests); \sys (\covreset) is listed at the bottom for reference without extrapolating an untraced flat-pool branch arm.}
\label{tab:symmetric_screening}
\begin{adjustbox}{max width=\textwidth}
\scriptsize
\setlength{\tabcolsep}{3.0pt}
\begin{tabular}{l r c c c c c c c}
\toprule
\textbf{Pool \& Selector} & \textbf{Tests} & \textbf{Pass@1} & \textbf{RegRate} & \textbf{PW(Pure)} & \textbf{AUROC} & \textbf{Rej@5\%} & \textbf{FNR $\downarrow$} & \shortstack{\textbf{+7B}\\\textbf{Pass@1 / RegR}} \\
\midrule
\promptthree (F2P only) Full & 54.56 & 0.710 & 0.075 & 0.876 & 0.942 & 0.842 & 0.252 & 0.705 / 0.090 \\
\promptthree (\texttt{+P2P} sym.) Full & 66.18 & \best{0.722} & \best{0.063} & \best{0.897} & \best{0.957} & 0.850 & 0.284 & \best{0.718} / 0.077 \\
3-Layer (F2P+Reg) Full & 26.15 & 0.682 & 0.065 & 0.857 & 0.935 & \best{0.876} & \best{0.118}$^*$ & 0.692 / \best{0.064} \\
\midrule
\promptthree (\texttt{+P2P}) Random-K & 7.72 & 0.674 & 0.082 & 0.770 & 0.895 & 0.760 & 0.102 & 0.658 / 0.112 \\
3-Layer Random-K & 7.72 & 0.669 & 0.077 & 0.792 & 0.902 & 0.790 & \best{0.059}$^*$ & 0.658 / 0.104 \\
\promptthree (\texttt{+P2P}) StratRand-K & 7.72 & 0.674 & 0.080 & 0.775 & 0.895 & 0.756 & 0.098 & 0.663 / 0.105 \\
3-Layer StratRand-K & 7.72 & 0.670 & 0.075 & 0.794 & 0.903 & 0.799 & \best{0.052}$^*$ & 0.670 / 0.090 \\
\midrule
\promptthree (\texttt{+P2P}) \patchast Fix & 7.72 & 0.678 & 0.078 & 0.791 & 0.911 & 0.790 & 0.128 & 0.679 / 0.090 \\
3-Layer \patchast Fix & 7.72 & 0.682 & 0.066 & 0.840 & 0.934 & 0.861 & 0.101 & 0.692 / \best{0.064} \\
\oursrow \textbf{\sys (3-Layer + \covreset)} & 7.72 & \best{0.691} & \best{0.065} & \best{0.840} & \best{0.938} & \best{0.876} & \best{0.052} & \best{0.705} / \best{0.064} \\
\bottomrule
\end{tabular}
\end{adjustbox}
\end{widetable}

Even when flat prompts retain their pre-fix-passing tests under identical screening, \textbf{blind three-layer atomic synthesis consistently cut valid-patch false rejection roughly in half across every selector evaluated on both pools}: \vfnr dropped by $-16.5$ pp uncapped ($0.118$ vs.\ $0.284$, $0/11/18$ wins/losses/ties, $p_{\mathrm{perm}}=0.0010$), $-4.3$ pp under uniform \texttt{Random-K} ($0.059$ vs.\ $0.102$, $p_{\mathrm{perm}}=0.0146$), and $-4.6$ pp under \texttt{StratRandom-K} ($0.052$ vs.\ $0.098$, $p_{\mathrm{perm}}=0.0392$). Retaining flat \texttt{+P2P} checks pushed uncapped flat \vfnr up to $0.284$ because monolithic prompts bundle brittle implementation assumptions alongside genuine contracts, whereas atomic role separation isolates narrow contracts per test. Because branch tracing was collected strictly on the three-layer pool ($1{,}020$ tests), Table~\ref{tab:symmetric_screening} isolates prompt separation under all four selectors shared across both pools (\texttt{Full-Pool}, \texttt{Random-K}, \texttt{StratRandom-K}, and \patchast) and shows \covreset as the default three-layer reference ($0.052$ \vfnr, $0.840$ \pwpure, $0.938$ \auroc). Across equal-budget random controls, cross-pool selection interaction effects were positive ($+4.07$ pp \pwpure, $+2.69$ pp \auroc, $+5.99$ pp \rejat; $p_{\mathrm{holm}}=0.489$, Table~\ref{tab:holm}), establishing false-rejection reduction as the primary selector-independent advantage of three-layer synthesis.

\subsection{Behavioral Retention and Assertion-Level Evidence}
\label{sec:results_behavior}

To explain why compact suites preserve nearly all fault-detection power of larger pools, we audited every individual test across the 39 matched tasks on the 482 deduplicated patches with complete two-pool outcomes (276 valid, 136 partial, 70 regression; 23 mixed-label tasks contain both valid and defective patches). Among all 1,020 three-layer tests, 529 rejected both defective candidates and AST mutants, 175 killed only mutants, 70 detected neither, 205 belonged to tasks without defective candidates, and 41 rejected real defective candidates without killing any observed mutant (35 under complete mutant matrices, 24 with zero valid-patch false rejections). This finding directly explains why static mutation killing misses discriminative tests that branch-coverage reset retains.

\begin{widetable}[t!]
\centering
\caption{\textbf{Clean defect-detection retention under $78.8\%$ compression on the 23 mixed-label \swebpro tasks (90 defective, 211 valid patches).} Clean detection requires at least one retained test rejecting the defective patch while accepting every observed valid patch on that task. Size-matched subsets use 130 total tests across the 23 tasks.}
\label{tab:behavior_retention}
\begin{adjustbox}{max width=\textwidth}
\scriptsize
\setlength{\tabcolsep}{4.0pt}
\begin{tabular}{l r c c c}
\toprule
\textbf{Three-Layer Subset (23 Mixed Tasks)} & \textbf{Total Tests} & \textbf{Clean Defect Det.\ (/ 72)} & \textbf{Clean Reg.\ Det.\ (/ 36)} & \textbf{Valid Patches Rejected $\ge 1$ (/ 211)} \\
\midrule
Full 3-Layer Pool & 612 & 72 (100.0\%) & 36 (100.0\%) & 24 \\
Size-Matched Uniform Random (expectation) & 130 & 58.59 (81.4\%) & -- & 11.27 \\
\oursrow \textbf{Size-Matched \sys (\covreset)} & \textbf{130} & \textbf{70 (97.2\%)} & \best{36 (100.0\%)} & 17 \\
Mutation Variant (\patchast \texttt{Adaptive-K}) & 130 & \best{71 (98.6\%)} & \best{36 (100.0\%)} & 17 \\
\bottomrule
\end{tabular}
\end{adjustbox}
\end{widetable}

Table~\ref{tab:behavior_retention} demonstrates massive behavioral redundancy inside synthetic pools. Compressing 612 three-layer tests down to 130 ($-78.8\%$) retained $70/72$ ($97.2\%$) clean defect detections under \sys (\covreset) and $71/72$ ($98.6\%$) under the mutation variant, compared with only $58.59/72$ ($81.4\%$) for uniform random selection at identical length, while preserving \textbf{all $36/36$ ($100\%$)} clean regression detections and lowering the count of valid patches hitting any false rejection from 24 to 17. Under equal-budget uniform sampling ($K \le 8$, mean $7.70$) on these 23 tasks, three-layer synthesis cut per-patch valid false-rejection probability by $-8.38$ pp relative to flat pools ($5.94\%$ vs.\ $14.31\%$, 95\% CI $[-16.21, -1.90]$ pp) while maintaining clean defect-detection probability ($76.78\%$ vs.\ $74.09\%$).

\para{Concrete assertion walkthrough on \texttt{77658704} and mutant decoupling}
Leave-one-test-out ablations across all 211 selected compact tests flipped hybrid Top-1 selection on only three tasks (\texttt{106909db}, \texttt{77658704}, \texttt{f3b26c2c}), each shifting from valid to regression. On our running example \texttt{77658704}, the decisive invariant \texttt{test\_\allowbreak{}existing\_\allowbreak{}state\_\allowbreak{}present\_\allowbreak{}creates\_\allowbreak{}address\_\allowbreak{}family\_\allowbreak{}when\_\allowbreak{}missing} passes both before and after the reference fix, mocks an existing VRF lacking an IPv6 address family, and asserts:
\begin{quote}\ttfamily\scriptsize\vspace{-3pt}
mock\_load.assert\_called\_once()\\
assert 'address-family ipv6 unicast' in commands\\
assert mock\_module.exit\_json.call\_args[1]['changed'] is True
\vspace{-3pt}\end{quote}
Retained by \sys (\covreset), this single test passes all eight valid fixes, catches four of six regressions (\sys catches the remaining two with other checks for $6/6$ total rejection), cannot be substituted by any of the other 19 three-layer tests or 52 flat tests, and prevents \lextie(7B) from selecting \texttt{weak\_4}. On \texttt{d72025be}, \texttt{test\_\allowbreak{}del\_\allowbreak{}attribs\_\allowbreak{}skips\_\allowbreak{}single\_\allowbreak{}key\_\allowbreak{}dict} kills $0/28$ AST mutants while uniquely catching three partial repairs and accepting the sole valid fix, illustrating concretely why branch-coverage compilation succeeds where static mutation scores are blind.

\subsection{Regression Allocation and Sparse Developer-Test Augmentation}
\label{sec:results_kreg}
\label{sec:results_sparse}

We further examine how regression allocation trades off against pure-functional granularity and how \sys (\covreset) augments sparse human test suites. Figure~\ref{fig:kreg_sparse}a (Appendix Table~\ref{tab:kreg}) sweeps an explicit regression quota $k_{\mathrm{reg}} \in \{0..3\}$ under \covreset at $K=8$ (selecting $\min(|T_{\mathrm{reg}}|, k_{\mathrm{reg}})$ tests from $T_{\mathrm{reg}}$ first via \covreset before filling remaining slots from $T_{\mathrm{func}}$) alongside unconstrained default \covreset across a pure-functional \textbf{Hunk-Withdrawal Ladder} (35 tasks with $\ge 2$ hunks) and real four-tier patches. Forcing $k_{\mathrm{reg}}=0$ maximized pure-functional ladder Spearman ($0.823$) but degraded real-patch \pwpure ($0.799$), \auroc ($0.912$), \regrej ($0.821$), and \regrate ($0.077$). Allocating $k_{\mathrm{reg}}=2$ slots ($1.46$ mean \texttt{Reg} tests) recovered $0.841$ \pwpure, $0.938$ \auroc, and $0.691$ \passone, and unconstrained default \covreset ($2.03$ mean \texttt{Reg} tests) naturally landed on the same Pareto optimum ($0.691$ \passone, $0.065$ \regrate, $0.840$ \pwpure, $0.870$ \regrej, $0.938$ \auroc, $0.052$ \vfnr) without requiring a hand-tuned quota parameter.

\begin{widefigure}[t!]
  \centering
  \includegraphics[width=0.96\textwidth]{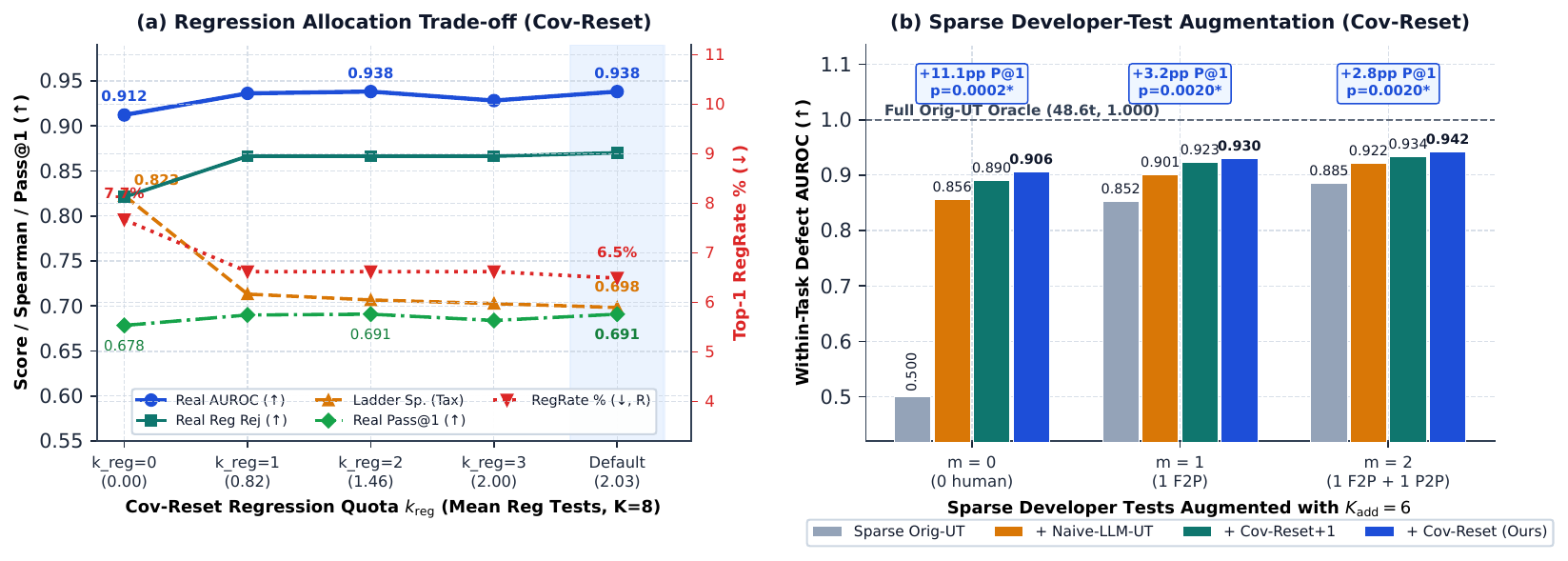}
  \caption{\textbf{Regression allocation improves real-patch safety, and \sys (\covreset) strengthens sparse human suites.} \textbf{(a)} Sweeping explicit regression quota $k_{\mathrm{reg}} \in \{0..3\}$ under \covreset ($K=8$) against unconstrained default \covreset ($2.03$ mean \texttt{Reg} tests): excluding regression checks ($k_{\mathrm{reg}}=0$) raises ladder Spearman ($0.823$) at the cost of real \auroc ($0.912$) and \regrate ($7.7\%$), whereas unconstrained \covreset naturally hits the Pareto optimum ($0.938$ \auroc, $0.691$ \passone, $6.5\%$ \regrate). \textbf{(b)} Augmenting $m \in \{0,1,2\}$ developer tests (Regime~B mixed, $K_{\mathrm{add}}=6$, 20 seeds) with zero-mutant \covreset boosts \passone ($p_{\mathrm{perm}} \le 0.0020$) and lifts \auroc to $0.930$ ($m=1$) and $0.942$ ($m=2$) at $0.035$ \vfnr.}
  \Description{Two-panel plot showing (a) Cov-Reset regression quota sweep from kreg 0 to 3 plus unconstrained default trading hunk-ladder Spearman for real-patch AUROC, regression rejection, Pass@1, and RegRate, and (b) bar chart of within-task AUROC when augmenting m equal to 0, 1, or 2 sparse human tests with Cov-Reset and Cov-Reset+1.}
  \label{fig:kreg_sparse}
\end{widefigure}

Figure~\ref{fig:kreg_sparse}b (Appendix Table~\ref{tab:sparse}) augments $m \in \{0, 1, 2\}$ sparse developer tests (Regime~B mixed, 20 seeds) with $K_{\mathrm{add}}=6$ synthetic tests compiled by default \covreset (and compact \texttt{Cov-Reset+1}). At $m=0$, adding \covreset ($5.79$ tests) lifted \passone by $+11.1$ pp ($0.562 \to 0.673$, $p_{\mathrm{perm}}=0.0002$) and \auroc to $0.906$ at $0.035$ \vfnr. At $m=1$ and $m=2$, adding \covreset lifted \passone by $+3.2$ pp and $+2.8$ pp ($p_{\mathrm{perm}}=0.0020$), \pwpure by $+21.2$ pp and $+12.4$ pp ($p_{\mathrm{perm}}=0.0002$), \auroc to $0.930$ and $0.942$ ($p_{\mathrm{perm}}=0.0020$), and \rejat by $+15.5$ pp and $+11.4$ pp ($p_{\mathrm{perm}}=0.0020$), while keeping \vfnr at $0.035$ (half the $0.069$ \vfnr of the mutation-channel alternative, which reaches $0.953$ \auroc at $m=2$; Appendix Table~\ref{tab:sparse}). At $7.77$ total tests ($m=2$ + \covreset), \sys reached $0.711$ \passone and $0.066$ \regrate, closing $82\%$ of the no-verifier-to-oracle \passone gap (and compact \texttt{Cov-Reset+1} reached $0.706$ \passone and $0.934$ \auroc at $6.46$ total tests).

\subsection{End-to-End Docker Latency and Retrieval Stratification}
\label{sec:results_cost}
\label{sec:results_blind}

Because test count alone omits container lifecycle, screening, and compilation overhead, we measured direct Docker wall-clock latency across $N=128$ patch evaluations per task on the lexicographically first task in each repository (\texttt{106909db}, \texttt{0dc5b20f}, \texttt{1943fa07}). Cycling the 38 distinct patches across nine freshly created, network-isolated containers produced $1{,}152$ candidate runs and $20{,}992$ test outcomes matching archived grades $100\%$, capturing container setup, staging, teardown, reference screening, branch tracing or mutant execution, patch application, and pytest execution while rotating arm order on every candidate and excluding retrieval, LLM test synthesis, and 7B scoring (Figure~\ref{fig:cost_replay} and Appendix Table~\ref{tab:cost}).

\begin{widefigure}[t!]
  \centering
  \includegraphics[width=0.96\textwidth]{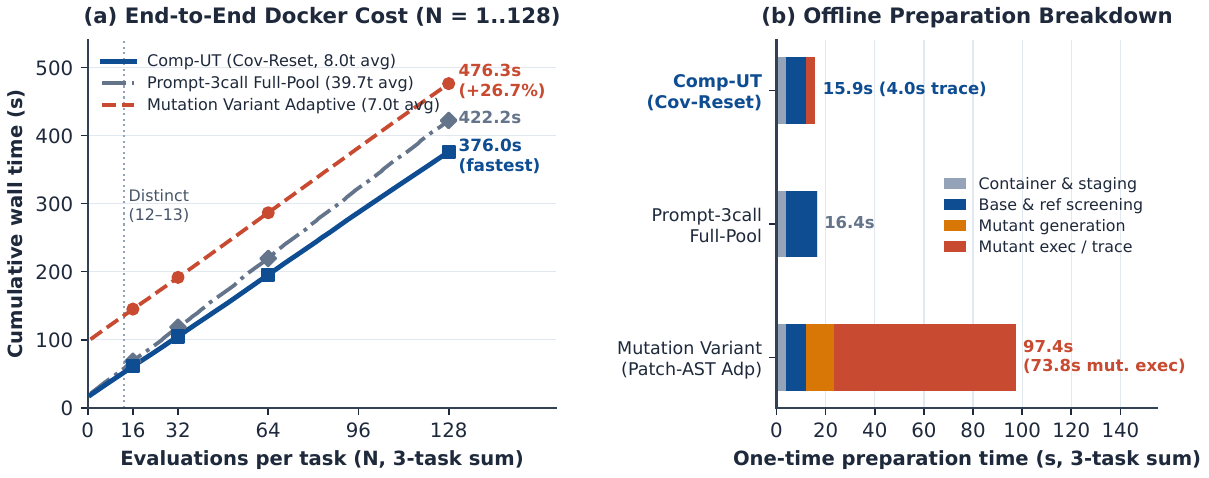}
  \caption{\textbf{\sys (\covreset) delivers the lowest Docker preparation and execution wall-clock latency from $N=1$ through $N=128$ (3-task sum, 1,152 runs).} \textbf{(a)} Cumulative Docker wall-clock time including container lifecycle and offline preparation (excluding retrieval, LLM synthesis, and 7B scoring): \sys (\covreset) finishes in $376.0$\,s versus $422.2$\,s ($-10.9\%$) for flat \texttt{Full-Pool} and $476.3$\,s ($-21.1\%$) for the heavier mutation-channel adaptive variant. \textbf{(b)} Offline preparation breakdown showing why lightweight branch tracing ($4.0$\,s) avoids the $85.3$\,s mutant generation and execution bottleneck.}
  \Description{Two-panel measured cost figure showing cumulative wall-clock time from 1 to 128 evaluations where Structured Comp-UT Cov-Reset is fastest from N=1, alongside a horizontal stacked bar chart breaking down offline preparation time.}
  \label{fig:cost_replay}
\end{widefigure}

Across the three tasks combined, \sys (\covreset) finished $N=128$ evaluations in $376.0$\,s, cutting aggregate Docker preparation and execution time by $10.9\%$ versus flat \texttt{Full-Pool} ($422.2$\,s, $-46.2$\,s) and by $21.1\%$ versus the mutation-channel adaptive variant ($476.3$\,s, $-100.3$\,s). In aggregate and on two of three repositories, \sys (\covreset) beat flat \texttt{Full-Pool} from the \textbf{first candidate evaluation} ($N=1$; $-21.0$\,s on \texttt{ansible} and $-29.6$\,s on \texttt{openlibrary} at $N=128$, with $+4.4$\,s on \texttt{qutebrowser}), because its one-time container preparation ($15.86$\,s, including $4.03$\,s branch tracing) was even lower than screening the larger flat pool ($16.43$\,s). In contrast, the mutation-channel variant paid $97.36$\,s in one-time preparation ($11.52$\,s mutant generation and $73.82$\,s mutant execution) and broke even against \texttt{Full-Pool} only at $N=102$ on \texttt{ansible} and $N=58$ on \texttt{openlibrary}, never recovering on \texttt{qutebrowser} ($263.3$\,s vs.\ $189.2$\,s). Even waiving all $11.52$\,s of mutant generation left the mutation variant at $464.8$\,s. These measurements confirm that pairing atomic three-layer synthesis with lightweight \covreset compilation lowers Docker execution latency immediately on these three tasks without relying on asymptotic amortization (analytical projections across all 39 tasks appear in Appendix Table~\ref{tab:cost}).

\para{Blind-context retrieval stratification}
Stratifying all 43 tasks by whether blind retrieval recovered every modified Python file separates 10 complete-retrieval tasks from 33 missing-file tasks (11 of the 12 tasks lacking a valid candidate fall in the latter group). Complete-retrieval tasks averaged $15.90$ eligible regression checks versus $8.55$ with missing files. Under default \covreset ($K=8$), complete retrieval achieved \textbf{$0.0\%$ \vfnr} ($0.797$ \passone, $0.145$ \regrate, $0.720$ \rejat), while missing-file tasks held \vfnr to $7.6\%$ ($5.1\%$ for compact \texttt{Cov-Reset+1}, versus $20.4\%$ for flat \promptthree+\patchast) while reaching $0.975$ \auroc and $0.950$ \rejat (Figure~\ref{fig:hybrid_stratification}b and Appendix Table~\ref{tab:blind_strat}).

\section{Hybrid Patch Selection and External Validation}
\label{sec:hybrid}

This section evaluates Module~3 of \sys (\lextie(7B)) on top of compact execution gating across the 580-record four-tier \swebpro pool, compares against a specialized learned verifier (SWE-Gym Moatless), and examines cross-repository transfer conditions on 13 external SWE-bench Verified tasks.

\begin{widefigure}[t!]
  \centering
  \includegraphics[width=0.95\textwidth]{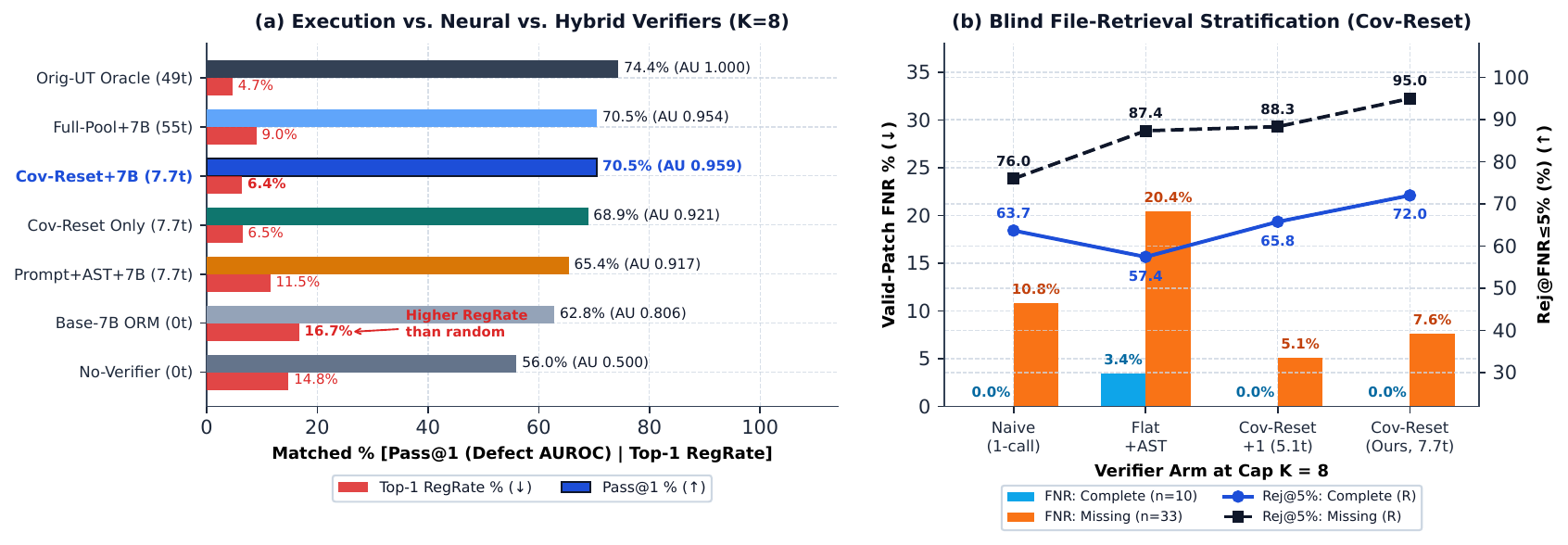}
  \caption{\textbf{\sys (\covreset) + \lextie(7B) achieves the strongest accuracy-safety trade-off across execution, neural, and hybrid verifiers at $K=8$.} \textbf{(a)} Matched \passone, \regrate (39 tasks, 527 records), and \auroc (26 tasks): \sys (\covreset) + \lextie(7B) reaches $70.5\%$ \passone, $0.959$ \auroc, and $6.4\%$ \regrate, outperforming standalone \texttt{Base-7B ORM} ($+7.7$ pp \passone, $-10.3$ pp \regrate) and 55-test flat hybrids ($-2.6$ pp \regrate, $+0.005$ \auroc). \textbf{(b)} Valid-patch \vfnr and \rejat stratified by blind file-retrieval completeness (10 complete vs.\ 33 missing-file tasks): \covreset reaches $0.0\%$ \vfnr under complete retrieval and $7.6\%$ \vfnr ($5.1\%$ for \texttt{Cov-Reset+1}) with $95.0\%$ \rejat under missing files.}
  \Description{Two-panel plot showing (a) horizontal bar comparison of matched Pass@1, Top-1 RegRate, and AUROC across execution, neural, and hybrid verifiers at K equal to 8, and (b) valid-patch FNR and Rej at 5 percent FNR stratified by complete versus missing blind file recall.}
  \label{fig:hybrid_stratification}
\end{widefigure}

\subsection{Neural, Execution, and Hybrid Comparisons}
\label{sec:hybrid_orm}
\label{sec:hybrid_main}

We first compare standalone neural scoring, standalone execution gating, and lexicographic hybrid fusion on the 527 matched four-tier records (580 ITT across 43 tasks; retaining the two partially scored records with fallback $1.0$ execution-only and $P_{\mathrm{ORM}}(p)$ hybrid). Table~\ref{tab:hybrid_k8} and Figure~\ref{fig:hybrid_stratification}a summarize the results at $K=8$.

\begin{widetable}[t!]
\centering
\caption{\textbf{Four-tier hybrid verification comparison at $K=8$.} Matched estimates cover 527 records on 39 tasks and ITT covers 580 records on 43 tasks. \pwpure uses 32 tasks and \auroc and \rejat use 26. Bold blue entries mark the best capped synthetic values; Appendix~\ref{app:hybrid} reports additional caps.}
\label{tab:hybrid_k8}
\begin{adjustbox}{max width=\textwidth}
\scriptsize
\setlength{\tabcolsep}{3.2pt}
\begin{tabular}{l r c c c c c c}
\toprule
\textbf{Method} & \textbf{Tests} & \shortstack{\textbf{Pass@1}\\\textbf{(M / ITT)}} & \textbf{AvgQual} & \shortstack{\textbf{RegRate}\\\textbf{(M / ITT)}} & \textbf{PW(Pure)} & \textbf{AUROC} & \textbf{Rej@5\%} \\
\midrule
No-Verifier (Random) & 0.00 & 0.560 / 0.548 & 0.794 & 0.148 / 0.136 & 0.000 & 0.500 & 0.000 \\
Base-7B ORM Only (0t, AST) & 0.00 & 0.628 / 0.616 & 0.823 & 0.167 / 0.151 & 0.768 & 0.806 & 0.640 \\
\patchast v3 (Fixed-K) Only & 7.72 & 0.680 / 0.657 & 0.880 & 0.066 / 0.062 & 0.813 & 0.917 & 0.827 \\
\patchast v3 (Adaptive-K) Only & 5.41 & 0.687 / 0.663 & 0.879 & 0.066 / 0.062 & 0.782 & 0.911 & 0.808 \\
\sys (\covreset) Only & 7.72 & 0.689 / 0.665 & 0.884 & 0.065 / 0.061 & 0.814 & 0.921 & 0.843 \\
\midrule
\naiveut + \lextie(7B) & 7.72 & 0.647 / 0.634 & 0.855 & 0.115 / 0.105 & 0.871 & 0.875 & 0.819 \\
Prompt-Comp-UT + \lextie(7B) & 7.56 & 0.628 / 0.616 & 0.837 & 0.141 / 0.128 & 0.847 & 0.861 & 0.803 \\
\promptthree+\patchast + \lextie(7B) & 7.72 & 0.654 / 0.639 & 0.856 & 0.115 / 0.105 & 0.881 & 0.917 & 0.853 \\
3-Layer+StratRand + \lextie(7B) & 7.72 & 0.641 / 0.628 & 0.851 & 0.115 / 0.105 & 0.867 & 0.873 & 0.816 \\
\patchast v3 (Fix) + \lextie(7B) & 7.72 & 0.692 / 0.674 & 0.880 & \best{0.064 / 0.058} & 0.918 & 0.955 & 0.908 \\
\patchast v3 (Adp) + \lextie(7B) & \best{5.41} & \best{0.705 / 0.686} & 0.878 & \best{0.064 / 0.058} & 0.905 & 0.956 & 0.889 \\
\oursrow \textbf{\sys (\covreset) + \lextie(7B)} & 7.72 & \best{0.705 / 0.686} & \best{0.887} & \best{0.064 / 0.058} & \best{0.922} & \best{0.959} & \best{0.924} \\
\midrule
\promptthree Full-Pool (55t) + \lextie(7B) & 54.56 & 0.705 / 0.686 & 0.886 & 0.090 / 0.081 & 0.929 & 0.954 & 0.885 \\
\origut (Human Oracle, 49t) & 48.59 & 0.744 / 0.721 & 0.911 & 0.047 / 0.043 & 0.991 & 1.000 & 1.000 \\
\bottomrule
\end{tabular}
\end{adjustbox}
\end{widetable}

Standalone \texttt{Base-7B ORM} achieved $0.628$ matched \passone ($0.616$ ITT) with a $0.167$ regression rate ($0.151$ ITT) and $0.806$ \auroc. Even fine-tuned cross-repository reward models trained on developer-test preferences over an earlier three-tier subset (458 matched records) reached only $0.628$ \passone and $0.115$ \regrate, whereas adding compact execution gating to the frozen zero-shot base model reached $0.718$ \passone and $0.038$ \regrate (Appendix~\ref{app:orm_audit}).

On the full four-tier pool (Table~\ref{tab:hybrid_k8}), \sys (\covreset) + \lextie(7B) achieved the top capped performance across every quality, safety, and ranking metric: matched \passone $0.705$ ($0.686$ ITT), \avgqual $0.887$, \regrate $0.064$ ($0.058$ ITT), \pwpure $0.922$, \auroc $0.959$, and \rejat $0.924$. Compared with \texttt{StratRandom-K} + \lextie(7B) on the same three-layer pool (20 seeds), \sys + \lextie(7B) lifted \auroc by $+4.17$ pp ($9/0/17$ wins/losses/ties, $p_{\mathrm{perm}}=0.0039$) and \passone by $+3.53$ pp ($4/0/35$). Compared with the uncapped $54.56$-test flat hybrid, \sys + \lextie(7B) matched \passone ($0.705 / 0.686$) with $7.1\times$ fewer tests while improving \avgqual ($0.887$ vs.\ $0.886$), cutting \regrate ($0.064$ vs.\ $0.090$), raising \auroc ($0.959$ vs.\ $0.954$), and lifting \rejat by $+3.9$ pp ($0.924$ vs.\ $0.885$). Relative to standalone \texttt{Base-7B ORM}, execution gating cut top-1 regressions by $10.3$ pp across four tasks (two each in \texttt{ansible} and \texttt{openlibrary}, $4/0/35$, exact sign-test $p_{\mathrm{perm}}=0.125$).

\subsection{Task-Level Choice Disagreements}
\label{sec:hybrid_flips}

Table~\ref{tab:task_flips} contrasts paired task-level wins, losses, and ties across verifiers. Comparing the compact hybrid against the 55-test flat hybrid across all 39 matched tasks, Top-1 \passone disagreed on only two \texttt{ansible} tasks:
\begin{itemize}[leftmargin=1.2em,itemsep=1pt,topsep=1.5pt]
  \item \textbf{Win on \texttt{77658704}.} All 52 flat tests accepted the regressing patch \texttt{weak\_4}, whereas \sys retained the VRF address-family invariant from $T_{\mathrm{reg}}$, rejecting all six regressions and letting \lextie(7B) choose valid \texttt{strong\_2} (Appendix~\ref{app:case_study}).
  \item \textbf{Loss on \texttt{d72025be}.} Among 11 candidates, only \texttt{strong\_3} passed the official suite. All 12 eligible three-layer tests accepted \texttt{strong\_3} and four partial fixes, so \lextie(7B) picked partial \texttt{strong\_2} ($0.924$ vs.\ $0.915$), whereas one flat test separated them ($14/17$ vs.\ $13/17$).
\end{itemize}
Across the remaining 37 tasks, 33 produced identical sets of top-scoring patch hashes and four selected different hashes with identical \passone. Because only one loss occurred in 39 tasks, formal non-inferiority testing at a 5 pp margin remains underpowered (exact one-sided 95\% upper bound on loss probability is $0.116$), so we report exact paired differences and intervals rather than claiming statistical equivalence.

\begin{widetable}[!tb]
\centering
\caption{\textbf{Paired task differences for default \sys (\covreset) at matched coverage} (39 tasks; 525 records standalone, 527 records hybrid). Entries give win/loss/tie counts and binary flips in parentheses; repository order is \texttt{ansible}, \texttt{openlibrary}, \texttt{qutebrowser}. CIs use 5,000 paired task resamples; $^*p_{\mathrm{perm}}\leq0.0313$ (unadjusted). Appendix~\ref{app:flips} reports ITT ($N=43$) and exact task IDs.}
\label{tab:task_flips}
\begin{adjustbox}{max width=\textwidth}
\scriptsize
\setlength{\tabcolsep}{2.5pt}
\begin{tabular}{l c c c c c c}
\toprule
\textbf{Paired Comparison (A vs.\ B)} & \multicolumn{3}{c}{\textbf{Top-1 Pass@1 ($\uparrow$)}} & \multicolumn{3}{c}{\textbf{Top-1 RegRate ($\downarrow$; Win = Reg.\ Cut)}} \\
\cmidrule(lr){2-4} \cmidrule(lr){5-7}
 & \textbf{Mean $\Delta$ [95\% CI]} & \textbf{W/L/T (Bin)} & \textbf{ans/ol/qb} & \textbf{Mean $\Delta$ [95\% CI]} & \textbf{W/L/T (Bin)} & \textbf{ans/ol/qb} \\
\midrule
\comput(\covreset) vs.\ StratRand ($K\!=\!8$) & $+.021^*$ $[+.007, +.040]$ & 11/0/28 & 5-0/4-0/2-0 & $-.010^*$ $[-.022, -.002]$ & 6/0/33 & 2-0/4-0/0-0 \\
\comput(\covreset) vs.\ StratRand ($K\!=\!12$) & $+.017^*$ $[+.003, +.040]$ & 10/0/29 & 5-0/4-0/1-0 & $-.008$ $[-.018, -.001]$ & 5/0/34 & 2-0/3-0/0-0 \\
\midrule
\comput(\covreset)+7B vs.\ Base-7B ORM & $+.077$ $[.000, +.179]$ & 3/0/36 (3/0) & 2-0/1-0/0-0 & $-.103$ $[-.205, -.026]$ & 4/0/35 (4/0) & 2-0/2-0/0-0 \\
\comput(\covreset)+7B vs.\ P3+AST+7B & $+.051$ $[.000, +.128]$ & 2/0/37 (2/0) & 1-0/1-0/0-0 & $-.051$ $[-.128, .000]$ & 2/0/37 (2/0) & 1-0/1-0/0-0 \\
\comput(\covreset)+7B vs.\ StratRand(20s)+7B & $+.035$ $[+.004, +.075]$ & 4/0/35 & 3-0/1-0/0-0 & $-.026$ $[-.060, .000]$ & 3/0/36 & 2-0/1-0/0-0 \\
\oursrow \textbf{\comput(\covreset)+7B vs.\ Full-Pool(55t)+7B} & $+.000$ $[-.077, +.077]$ & 1/1/37 (1/1) & 1-1/0-0/0-0 & $-.026$ $[-.077, .000]$ & 1/0/38 (1/0) & 1-0/0-0/0-0 \\
\comput(\covreset)+7B vs.\ \comput(\covreset) Only & $+.016$ $[-.008, +.044]$ & 6/2/31 & 2-1/1-1/3-0 & $-.001$ $[-.024, +.021]$ & 2/2/35 & 0-0/1-2/1-0 \\
\comput(\covreset)+7B vs.\ SWE-Gym Moatless & $+.064$ $[-.013, +.154]$ & 3/1/35 (3/0) & 2-0/0-1/1-0 & $-.064$ $[-.154, +.013]$ & 3/1/35 (3/0) & 1-0/1-1/1-0 \\
\bottomrule
\end{tabular}
\end{adjustbox}
\end{widetable}

\subsection{Comparison with a Specialized Learned Verifier}
\label{sec:external_orm}

To compare against a dedicated open-weight patch verifier, we evaluated the adapted SWE-Gym MoatlessTools-7B-Verifier checkpoint~\citep{pan2025swegym} on the same 39 matched \swebpro tasks (scoring diffs with local code spans and without a reference fix). Moatless reached $0.641$ \passone, $0.128$ \regrate, and $0.715$ \auroc across the 26 mixed tasks. In contrast, \sys (\covreset) + \lextie(7B) reached $0.705$ \passone, $0.064$ \regrate, and $0.959$ \auroc: paired \auroc gain over Moatless was $+0.243$ (95\% CI $[+0.144, +0.355]$, $15/1/10$ wins/losses/ties, $p_{\mathrm{perm}}=0.0004$), while paired \passone and \regrate CIs were $[-0.013, +0.154]$ and $[-0.154, +0.013]$ ($3/1/35$ wins/losses/ties; Table~\ref{tab:task_flips}). Because only our offline pipeline uses a reference fix during preparation, this comparison reflects the end-to-end gain of reference-gated execution compilation over standalone neural verification.

\subsection{Cross-Repository Transfer on SWE-bench Verified}
\label{sec:external_verified}

We evaluated transfer behavior on 111 public candidate patches across 13 tasks from four unseen repositories (Django, Pylint, scikit-learn, SymPy) in SWE-bench Verified~\citep{jimenez2024swebench}, keeping these binary-resolution tasks separate from \swebpro (Table~\ref{tab:external_summary} and Appendix Tables~\ref{tab:external_tasks}--\ref{tab:external_followup}).

\begin{widetable}[!tb]
\centering
\caption{\textbf{External transfer summary on 13 SWE-bench Verified tasks (four unseen repositories, 105 common public patches, execution-only without neural tie-breaking).} Two-round local Qwen2.5-Coder-7B-Instruct (Q4) synthesis with explicit per-task call wrappers yields nonempty three-layer pools on all 13/13 tasks (binary resolution labels only; full per-task audit in Appendix~\ref{app:external_validation}).}
\label{tab:external_summary}
\begin{adjustbox}{max width=\textwidth}
\scriptsize
\setlength{\tabcolsep}{4.0pt}
\begin{tabular}{l r c c c c}
\toprule
\textbf{Comparison Arm (SWE-bench Verified)} & \textbf{Shared Tasks} & \textbf{Top-Choice ($\uparrow$)} & \textbf{\covreset W/L/T} & \textbf{Mixed Tasks} & \textbf{AUROC ($\uparrow$)} \\
\midrule
\oursrow \textbf{\sys (\covreset, $K=8$)} & \textbf{13} & \textbf{0.433} & -- & \textbf{7} & \textbf{0.888} \\
\patchast v3 (Fix, $K=8$) & 13 & 0.433 & 0 / 0 / 13 & 7 & 0.888 \\
StratRandom-K (20 seeds, $K=8$) & 13 & 0.446 & 0 / 2 / 11 & 7 & 0.900 \\
3-Layer Full Pool (uncapped) & 13 & 0.485 & 0 / 1 / 12 & 7 & 0.925 \\
Adapted SWE-Gym Moatless (0t) & 13 & 0.308 & 3 / 2 / 8 & 7 & 0.561$^*$ \\
\midrule
Archived OpenHands GPT-5-mini~\citep{mundler2024swtbench} & 8 & 0.506 (vs.\ \covreset \textbf{0.517}) & 1 / 0 / 7 & 4 & 0.900 (vs.\ \covreset \textbf{0.925}) \\
\bottomrule
\end{tabular}
\end{adjustbox}
\par\vskip 1pt
{\raggedright\scriptsize $^*$On the 7 mixed-label tasks, \covreset outperforms adapted Moatless on \auroc ($0.888$ vs.\ $0.561$, $6/0/1$ wins/losses/ties, unadjusted sign-test $p_{\mathrm{perm}}=0.0313$). OpenHands produced usable tests on 8/13 tasks ($0.357$ top-choice across all 13 tasks with uniform fallback).\par}
\end{widetable}

\para{Executable yield and transfer performance}
Synthesizing tests locally with a small 3B model (Qwen/Qwen2.5-Coder-3B-Instruct) from raw code excerpts retained usable tests on only 4/13 tasks (22 tests total; Appendix Table~\ref{tab:external_tasks}). Upgrading the local generator to Qwen/Qwen2.5-Coder-7B-Instruct (Q4) with explicit per-task call wrappers raised usable pools to 12/13 tasks (one round, 7 calls) and 13/13 tasks (two rounds, 14 calls; 10/13 three-way matched, or 11/13 after isolating 11 syntax-invalid functions; Appendix Table~\ref{tab:external_followup}). Across all 13 tasks (105 common candidates, Table~\ref{tab:external_summary}), \sys (\covreset) tied the heavier \patchast mutation compiler on every task ($0.433$ top-choice success, $0.888$ \auroc, $0/0/13$ differences), matched archived GPT-5-mini OpenHands tests~\citep{wang2025openhands,mundler2024swtbench} on the eight shared tasks ($0.517$ vs.\ $0.506$ success; $0.925$ vs.\ $0.900$ \auroc on four mixed tasks), and significantly outperformed adapted SWE-Gym Moatless ($0.433$ vs.\ $0.308$ success; $0.888$ vs.\ $0.561$ \auroc across seven mixed tasks, $6/0/1$ wins, unadjusted sign-test $p_{\mathrm{perm}}=0.0313$).

\para{Behavioral diversity governs selector headroom}
Inspecting per-test pass/fail outcome vectors across complete candidates on both benchmarks clarifies when subset choice matters: among the 332 two-round three-layer tests on Verified, 12 of 13 tasks exhibited only 1--3 distinct pass/fail patterns across candidate patches (matching size-matched subsampling of 8 tests and 6 candidates: $2.01$ patterns on Verified vs.\ $1.82$ on \swebpro). Consequently, once executable yield is sufficient, lightweight \covreset compilation matches heavier mutation selectors across both benchmarks while keeping preparation overhead minimal.

\section{Deployment Boundaries and Threats to Validity}
\label{sec:discussion}

This section delineates the deployment boundaries of \sys when no reference fix is available, summarizes internal, construct, and external threats to validity, and outlines direct implications for code RLVR.

\subsection{Reference-Free Boundary and Online Consensus}
\label{sec:ref_free}

\sys uses a reference fix (\texttt{golden.patch}) strictly after blind generation to screen valid tests and trace modified-file branch exits. To quantify the value of reference gating, we audited all 6,383 cached raw tests under \texttt{nop}-only and candidate-consensus filters without touching the reference fix (Table~\ref{tab:ref_free_main} and Appendix~\ref{app:ref_free}). Of 5,320 raw tests failing on the unpatched base, 1,701 ($32.0\%$) also failed on the reference fix; among 197 regression invariants passing on the base, 38 ($19.3\%$) failed on the reference fix. Reference gating cuts \vfnr by $48.3$ pp and \regrate by $2.73$ pp relative to stratified sampling with \texttt{nop}-only filtering.

When a full batch of candidate patches is available at inference time without a reference fix, a $50\%$ candidate-consensus filter paired with \lextie(7B) also reaches $0.705$ matched \passone and $0.064$ \regrate. However, computing consensus first requires running all $26.31$ \texttt{nop}-filtered tests per unique candidate (preventing offline amortization), and performance drops to $0.603$ \passone and $0.128$ \regrate when candidate pools consist only of weaker solver tiers (versus $0.628$ and $0.103$ with reference gating; Appendix Table~\ref{tab:app_ref_free_weak}). Reference-gated \sys is therefore designed specifically for offline verification settings (historical PR auditing, benchmark curation, and post-training preference or reward labeling) where a reference fix exists once before repeated candidate evaluation.

\begin{widetable}[!tb]
\centering
\caption{\textbf{Reference-free versus reference-gated verification at $K=8$.} Matched metrics use 527 records on 39 tasks. The $50\%$ consensus arm requires executing the full raw \texttt{nop}-filtered pool across the candidate batch before retaining 2.51 tests (Appendix Table~\ref{tab:app_ref_free_weak} reports weaker-tier sensitivity).}
\label{tab:ref_free_main}
\begin{adjustbox}{max width=\textwidth}
\scriptsize
\setlength{\tabcolsep}{3.2pt}
\begin{tabular}{l r c c c c c c}
\toprule
\textbf{Gating Regime \& Method} & \textbf{Tests} & \textbf{Pass@1} & \textbf{RegRate} & \textbf{FNR $\downarrow$} & \textbf{PW(Pure)} & \textbf{AUROC} & \textbf{Rej@5\%} \\
\midrule
RefFree [\texttt{nop}-only] \promptthree Full & 74.67 & 0.661 & 0.092 & 0.891 & 0.867 & 0.929 & 0.861 \\
RefFree [\texttt{nop}-only] 3-Layer Full & 26.31 & 0.645 & 0.094 & 0.691 & 0.850 & 0.894 & 0.851 \\
RefFree [\texttt{nop}-only] 3-Layer $K\!=\!8$ (20s) & 8.00 & 0.650 & 0.093 & 0.582 & 0.793 & 0.885 & 0.785 \\
RefFree [Cons $\ge 25\%$] 3-Layer Adp + \lextie(7B) & 2.51 & 0.658 & 0.103 & 0.214 & 0.887 & 0.910 & 0.830 \\
RefFree [Cons $\ge 50\%$] 3-Layer Adp + \lextie(7B)$^\dagger$ & 2.51 & 0.705 & 0.064 & \best{0.043} & 0.920 & 0.954 & 0.870 \\
\midrule
RefGated \patchast (Adp) + \lextie(7B) & 5.41 & 0.705 & 0.064 & 0.058 & 0.905 & 0.956 & 0.889 \\
\oursrow \textbf{RefGated \sys (\covreset) + \lextie(7B)} & 7.72 & \best{0.705} & \best{0.064} & 0.053 & \best{0.922} & \best{0.959} & \best{0.924} \\
\bottomrule
\end{tabular}
\end{adjustbox}
\par\vskip 1pt
{\raggedright\scriptsize $^\dagger$Mean $2.51$ is the retained suite size after online consensus filtering; computing consensus requires running all $26.31$ \texttt{nop}-filtered tests across the unique candidate batch, and degrades to $0.603$ \passone / $0.128$ \regrate on \texttt{weak+open\_weak} patches.\par}
\end{widetable}

\subsection{Threats to Validity}
\label{sec:threats}

\para{Internal validity}
The test generator and three gateway solver tiers rely on hosted endpoints whose underlying snapshots can evolve over time; all paired comparisons fix the archived pools, execution outcomes, and neural scores so comparisons remain deterministic. We distinguish 525 completely scored matched records from 527 with fallback. Seven tasks contain partial missingness in the archived mutation-channel kill matrices ($308/27{,}621$ cells and 34 error cells); Appendix~\ref{app:missingness} confirms our conclusions after excluding those tasks, and our default \covreset compiler has zero missing branch-trace cells across all 1,020 tests. Finally, because primary screening retained \texttt{nop}-passing invariants only for the explicit \texttt{Reg} call, Table~\ref{tab:symmetric_screening} reports the symmetric \promptthree (\texttt{+P2P}) control isolating generation structure from screening symmetry.

\para{Construct validity}
Official developer suites test specified behavior but can omit corner defects or reject valid alternative implementations; similarly, screening against a single reference implementation $p^*$ can penalize semantically valid alternatives, and resolution-only SWE-bench Verified labels cannot separate partial fixes from regressions. Test counts omit container lifecycle, fixture overhead, and failure-path timing, which motivated our direct 128-evaluation Docker replay (Figure~\ref{fig:cost_replay}). Because our Docker replay spans one task per repository (38 distinct patches cycled to 128 evaluations) and excludes retrieval, LLM test synthesis, and 7B scoring latency, exact wall-clock seconds characterize container preparation and execution on those three tasks rather than full-cohort end-to-end pipeline speedup. Preference-pair accuracy ($94.4\%$ for \covreset; $94.9\%$ for \patchast \texttt{Adaptive-K}) measures offline label quality rather than closed-loop policy updates.

\para{External validity}
Our primary benchmark covers 43 multi-file Python tasks across three repositories (\texttt{ansible}, \texttt{openlibrary}, \texttt{qutebrowser}), with 25--26 mixed-label tasks supporting defect \auroc and 23 mixed tasks supporting behavioral retention. The 13 SWE-bench Verified tasks add four unseen repositories with binary resolution labels and smaller local 3B/7B generators, confirming transfer once executable yield is sufficient while keeping cross-benchmark estimates separate.

\subsection{Implications for Code RLVR}
\label{sec:design_principles}

Our synthesis, compression, and timing results point directly toward stronger verifier design for RLVR and GRPO~\citep{shao2024deepseekmath,wei2025swerl}. First, equal-weight test pass rates are skewed by heavy redundancy inside generated suites ($78.8\%$ compressible on mixed tasks), whereas \sys compresses each task to $7.72$ checks that cut aggregate Docker preparation and execution time by $10.9\%$ versus flat suites on timed tasks. Second, high valid-patch false-negative rates in flat pools ($14.3\%$--$28.4\%$) invert valid policy rollouts into negative RL advantages; blind atomic three-layer synthesis halves \vfnr ($0.052$) without requiring reference visibility during generation. Third, linear pass-rate averaging allows regressing rollouts to outscore safe partial progress, whereas separating \texttt{Reg} invariants from \texttt{Single}/\texttt{Pair} functional checks enables regression-gated compositional rewards. Evaluating redundancy-normalized, regression-gated \sys rewards inside closed-loop RLVR training on open-weight coding models is our immediate next step.

\section{Related Work}
\label{sec:related_work}

This section situates \sys alongside prior work on LLM-based test synthesis, test-suite reduction and mutation analysis, and learned patch verifiers for coding agents, highlighting the specific gaps addressed by each module.

\para{LLM-Based Test Synthesis}
Prior LLM test generators targeted function-level filtering such as CodeT~\citep{chen2023codet}, bug reproduction with LIBRO~\citep{kang2023libro}, and repository-level test augmentation including TestGen-LLM~\citep{alshahwan2024testgenllm}, Agentless~\citep{xia2024agentless}, SWT-Bench~\citep{mundler2024swtbench}, Otter~\citep{ahmed2025otter}, UTBoost~\citep{yu2025utboost}, CodeRM~\citep{ma2025coderm}, and HardTests~\citep{he2025hardtestgen}. Probe to Generate~\citep{li2026probe} used reference-patch variants surviving existing tests to guide iterative test augmentation. Unlike monolithic prompting pipelines that mix issue contracts with implicit implementation assumptions, \sys separates blind generation into three atomic roles (\texttt{Single}, \texttt{Pair}, and \texttt{Reg}) before reference screening, halving valid-patch false rejections even under symmetric retention of pre-fix-passing checks.

\para{Test-Suite Reduction, Coverage Prioritization, and Mutation Analysis}
Classical regression test selection~\citep{rothermel1997safe}, additional coverage prioritization~\citep{rothermel2001prioritizing}, and suite minimization~\citep{harrold1993methodology,yoo2012regression} allocate testing effort via structural coverage, though aggressive minimization can sacrifice fault detection~\citep{shi2014balancing}. Mutation testing~\citep{jia2011mutation} and LLM-assisted mutation analysis~\citep{harman2025ach} construct fault-seeded proxies at higher execution cost. \sys directly applies classical additional branch-coverage prioritization with post-saturation reset over modified files, showing empirically that continuing past coverage saturation recovers the $14.3$ pp discrimination drop of early-stop minimization while eliminating the offline mutant-execution bottleneck measured in real Docker replays.

\para{Software Engineering Agents and Learned Patch Verifiers}
Autonomous coding agents~\citep{yang2024sweagent,wang2025openhands,wei2025swerl} generate multiple candidate repairs per issue, motivating learned execution-free and hybrid verifiers such as SWE-Gym~\citep{pan2025swegym}, R2E-Gym~\citep{jain2025r2egym}, and SWE-RM~\citep{shum2025swerm}. Pure neural verifiers struggle to reject subtle regressions without execution feedback. \sys keeps a frozen zero-shot 7B coder backbone over full AST function bodies and combines it lexicographically with compact execution gating, improving \auroc by $+0.243$ over an adapted SWE-Gym verifier ($p_{\mathrm{perm}}=0.0004$) without training a specialized reward model.

\section{Conclusion}
\label{sec:conclusion}

We have presented \sys, a modular offline verification framework for repository-level patches that combines \emph{Blind Three-Layer Atomic Synthesis}, \emph{Post-Saturation Coverage-Reset Compilation} (\covreset), and \emph{Execution-Gated Lexicographic Tie-Breaking} (\lextie(7B)). Across 580 four-tier patches on 43 \swebpro tasks (39 matched) and 13 external SWE-bench Verified tasks, we have shown that separating atomic requirements, pairwise interactions, and regression invariants halves valid-patch false-negative rates relative to flat prompting even under symmetric screening ($0.052$ vs.\ $0.098$ at $K=8$, $p_{\mathrm{perm}}=0.039$), while compressing suites by $78.8\%$ preserves $97.2\%$--$98.6\%$ of clean defect detections and $100\%$ of clean regression detections.

We have further established that classical additional branch-coverage prioritization reset past saturation (\covreset) recovers $+14.3$ pp of pairwise accuracy over early-stop coverage ($p_{\mathrm{holm}}=0.014$; with same-prefix random continuation accounting for $+9.1$ to $+12.0$ pp), outperforms stratified random selection across every ranking metric ($p_{\mathrm{perm}} \le 0.0064$) and leave-one-repository-out fold, matches heavyweight AST mutation with half its false-rejection rate and zero mutants ($0/846$ hindsight mutation-swap gains), and cuts aggregate Docker preparation and execution time by $10.9\%$ versus flat full-pool execution ($376.0$\,s vs.\ $422.2$\,s; $21.1\%$ faster than mutation compilation's $476.3$\,s) across 1,152 replayed evaluations on three tasks. Paired with zero-shot \lextie(7B), \sys achieves $0.705$ \passone, $0.887$ \avgqual, $0.064$ \regrate, and $0.959$ \auroc ($+0.243$ \auroc over an adapted SWE-Gym verifier), solving real silent regressions such as \texttt{ansible/nxos\_vrf\_af} (\texttt{77658704}) at minimal container cost. Extending these redundancy-normalized, regression-gated execution signals into closed-loop RLVR and GRPO training for open-weight software engineering models is our primary direction for future work.

\paragraph{Disclosure of Generative AI Use.}
Large language models generated tests and candidate patches and supplied tie-breaking scores. AI assistance also contributed to writing, analysis code, statistical checks, execution replays, figures and \LaTeX{} preparation.

\bibliographystyle{plainnat}
\bibliography{refs}

\clearpage
\appendix
\section{Additional Experimental Results and Reproducibility Audit}
\label{app:all}

\subsection{Complete Budget Sensitivity and Holm--Bonferroni Tables (\texorpdfstring{$K=8$, $K=6$, and $K=12$}{K=8, K=6, and K=12})}
\label{app:budget}

Table~\ref{tab:app_full_k8} adds \avgqual and preference accuracy to Table~\ref{tab:main_k8}. We construct up to 16 ordered pairs per task at score gap 0.15 with a two-test minimum gap for suites of at least five tests. We report agreement with official patch quality, the percentage of quality ties, and inversions. Random rows use the first draw for this diagnostic. Table~\ref{tab:holm} covers the six primary comparisons per cap, and Table~\ref{tab:app_k6_k12} gives budget sensitivity.

\begin{widetable}[!ht]
\centering
\caption{\textbf{Full results at $K=8$ with $\rho_{\mathrm{reg}}=0.20$.} The 39 matched tasks contribute 525 completely scored records. The ITT columns add the four tasks without common pools. The preference column gives accuracy, pair count, tie percentage and inversion percentage.}
\label{tab:app_full_k8}
\begin{adjustbox}{max width=\textwidth}
\scriptsize
\setlength{\tabcolsep}{2.2pt}
\begin{tabular}{l r c c c c c c c c c c}
\toprule
\textbf{Pool \& Selector} & \textbf{Tests} & \shortstack{\textbf{Pass@1}\\\textbf{(M/ITT)}} & \textbf{AvgQual} & \shortstack{\textbf{RegRate}\\\textbf{(M/ITT)}} & \textbf{PW(Pure)} & \textbf{Reg Rej} & \textbf{Buggy Rej} & \textbf{FNR} & \textbf{AUROC} & \textbf{Rej@5\%} & \shortstack{\textbf{DPO Acc}\\\textbf{(P/T\%/I\%)}} \\
\midrule
\origut (Human Oracle) & 48.59 & 0.744 / 0.721 & 0.911 & 0.047 / 0.043 & 0.990 & 1.000 & 1.000 & 0.000 & 1.000 & 1.000 & 100.0\% (423/0.0/0.0) \\
\promptthree + Full-Pool & 54.56 & 0.710 / 0.684 & 0.892 & 0.075 / 0.070 & 0.876 & 0.920 & 0.779 & 0.252 & 0.942 & 0.842 & 95.9\% (438/3.4/0.7) \\
\midrule
\naiveut (1-call) & 7.72 & 0.663 / 0.642 & 0.868 & 0.091 / 0.085 & 0.739 & 0.768 & 0.566 & 0.075 & 0.866 & 0.721 & 93.2\% (454/4.6/2.2) \\
\naiveut + \patchast & 7.72 & 0.678 / 0.655 & 0.874 & 0.078 / 0.073 & 0.796 & 0.800 & 0.646 & 0.085 & 0.908 & 0.792 & 91.5\% (457/6.1/2.4) \\
Prompt-Comp-UT (1-call) & 7.56 & 0.664 / 0.642 & 0.864 & 0.093 / 0.086 & 0.715 & 0.742 & 0.551 & \best{0.037} & 0.874 & 0.747 & 94.2\% (446/3.6/2.2) \\
\promptthree + Random-K & 7.72 & 0.678 / 0.655 & 0.878 & 0.083 / 0.077 & 0.778 & 0.819 & 0.645 & 0.102 & 0.898 & 0.768 & \best{95.4\%} (431/3.9/0.7) \\
\promptthree + \patchast (Fix) & 7.72 & 0.671 / 0.649 & 0.874 & 0.085 / 0.079 & 0.785 & 0.845 & \best{0.697} & 0.151 & 0.903 & 0.778 & 93.3\% (461/4.6/2.2) \\
\midrule
3-Layer + Random-K & 7.72 & 0.669 / 0.647 & 0.875 & 0.077 / 0.072 & 0.792 & 0.821 & 0.609 & 0.059 & 0.902 & 0.790 & 93.3\% (448/4.5/2.2) \\
3-Layer + StratRandom-K & 7.72 & 0.670 / 0.647 & 0.877 & 0.075 / 0.070 & 0.794 & 0.833 & 0.614 & 0.052 & 0.903 & 0.799 & 94.1\% (458/3.7/2.2) \\
3-Layer + \patchast v3 (Fix) & 7.72 & 0.682 / 0.658 & 0.881 & 0.066 / 0.062 & 0.839 & 0.872 & 0.651 & 0.101 & 0.934 & 0.860 & 94.8\% (460/3.0/2.2) \\
3-Layer + \patchast v3 (Adp) & \best{5.41} & 0.689 / 0.665 & 0.880 & 0.066 / 0.062 & 0.807 & 0.851 & 0.632 & 0.058 & 0.927 & 0.840 & 94.9\% (449/2.9/2.2) \\
Combined + \patchast v3 (Adp) & 5.92 & \best{0.693 / 0.668} & 0.881 & 0.066 / 0.062 & 0.811 & \best{0.892} & 0.651 & 0.075 & 0.931 & 0.841 & 92.7\% (454/5.1/2.2) \\
\oursrow \textbf{\sys (\covreset, Ours)} & 7.72 & 0.691 / 0.667 & \best{0.885} & \best{0.065 / 0.061} & \best{0.840} & 0.870 & 0.617 & 0.052 & \best{0.938} & \best{0.876} & 94.4\% (448/3.3/2.2) \\
\bottomrule
\end{tabular}
\end{adjustbox}
\end{widetable}

\begin{widetable}[!ht]
\centering
\caption{\textbf{Two controls and three metrics per cap.} Each contrast subtracts the indicated control from \texttt{Fixed-K} on the three-layer pool. $K=8$ uses exact sign flips and 50,000 task bootstrap draws. $K=12$ retains the original sensitivity analysis with 2,000 draws and Monte Carlo flips for more than 14 nonzero differences. Holm correction is applied within each six-test family. Only same-pool comparisons pass.}
\label{tab:holm}
\begin{adjustbox}{max width=\textwidth}
\scriptsize
\setlength{\tabcolsep}{3.4pt}
\begin{tabular}{c l l r r c r r c}
\toprule
\textbf{Cap} & \textbf{Control Baseline} & \textbf{Metric} & \textbf{$n$ (nz)} & \textbf{Mean $\Delta$} & \textbf{95\% CI} & \textbf{$p_{\mathrm{perm}}$} & \textbf{$p_{\mathrm{holm}}$} & \textbf{Sig.} \\
\midrule
$K=8$ & 3-Layer + StratRandom-K & \pwpure & 31 (17) & $+0.0456$ & $[+0.0165,\ +0.0801]$ & 0.0036 & \best{0.0181} & \textbf{YES} \\
$K=8$ & 3-Layer + StratRandom-K & \auroc & 25 (12) & $+0.0306$ & $[+0.0115,\ +0.0528]$ & 0.0024 & \best{0.0146} & \textbf{YES} \\
$K=8$ & 3-Layer + StratRandom-K & \rejat & 25 (12) & $+0.0618$ & $[+0.0223,\ +0.1077]$ & 0.0044 & \best{0.0181} & \textbf{YES} \\
$K=8$ & \promptthree + \patchast & \pwpure & 31 (14) & $+0.0546$ & $[+0.0062,\ +0.1108]$ & 0.0542 & 0.1626 & no \\
$K=8$ & \promptthree + \patchast & \auroc & 25 (8) & $+0.0314$ & $[-0.0051,\ +0.0733]$ & 0.1719 & 0.1875 & no \\
$K=8$ & \promptthree + \patchast & \rejat & 25 (7) & $+0.0827$ & $[+0.0027,\ +0.1707]$ & 0.0938 & 0.1875 & no \\

\midrule
$K=12$ & 3-Layer + StratRandom-K & \pwpure & 31 (16) & $+0.0332$ & $[+0.0138,\ +0.0582]$ & 0.0008 & \best{0.0048} & \textbf{YES} \\
$K=12$ & 3-Layer + StratRandom-K & \auroc & 25 (10) & $+0.0176$ & $[+0.0056,\ +0.0336]$ & 0.0020 & \best{0.0100} & \textbf{YES} \\
$K=12$ & 3-Layer + StratRandom-K & \rejat & 25 (10) & $+0.0448$ & $[+0.0157,\ +0.0791]$ & 0.0020 & \best{0.0100} & \textbf{YES} \\
$K=12$ & \promptthree + \patchast & \pwpure & 31 (13) & $+0.0634$ & $[+0.0112,\ +0.1288]$ & 0.0422 & 0.0936 & unadj. \\
$K=12$ & \promptthree + \patchast & \auroc & 25 (7) & $+0.0329$ & $[-0.0044,\ +0.0740]$ & 0.1719 & 0.1719 & no \\
$K=12$ & \promptthree + \patchast & \rejat & 25 (6) & $+0.0987$ & $[+0.0280,\ +0.1760]$ & 0.0312 & 0.0936 & unadj. \\
\bottomrule
\end{tabular}
\end{adjustbox}
\end{widetable}

\begin{widetable}[!ht]
\centering
\caption{\textbf{Budget sensitivity at $K=6$ and $K=12$.} As in Table~\ref{tab:main_k8}, 39 matched tasks contribute 525 scored records, with 43 tasks in the ITT analysis.}
\label{tab:app_k6_k12}
\begin{adjustbox}{max width=\textwidth}
\scriptsize
\setlength{\tabcolsep}{2.8pt}
\begin{tabular}{c l r c c c c c c c}
\toprule
\textbf{Cap} & \textbf{Pool \& Selector} & \textbf{Tests} & \textbf{Pass@1 (M/ITT)} & \textbf{AvgQual} & \textbf{RegRate (M/ITT)} & \textbf{PW(Pure)} & \textbf{Reg Rej} & \textbf{FNR} & \textbf{AUROC / Rej@5\%} \\
\midrule
$K=6$ & \origut (Human Oracle) & 48.59 & 0.744 / 0.721 & 0.911 & 0.047 / 0.043 & 0.990 & 1.000 & 0.000 & 1.000 / 1.000 \\
$K=6$ & \naiveut & 5.95 & 0.660 / 0.639 & 0.865 & 0.095 / 0.087 & 0.695 & 0.728 & 0.069 & 0.856 / 0.675 \\
$K=6$ & \promptthree + \patchast (Fix) & 5.95 & 0.671 / 0.649 & 0.870 & 0.085 / 0.079 & 0.773 & 0.845 & 0.151 & 0.904 / 0.786 \\
$K=6$ & 3-Layer + StratRandom-K & 5.95 & 0.667 / 0.645 & 0.874 & 0.080 / 0.074 & 0.774 & 0.812 & \best{0.035} & 0.893 / 0.769 \\
$K=6$ & 3-Layer + \patchast v3 (Fix) & 5.95 & \best{0.684 / 0.661} & \best{0.880} & \best{0.073 / 0.068} & \best{0.827} & \best{0.849} & 0.069 & \best{0.928 / 0.857} \\
$K=6$ & 3-Layer + \patchast v3 (Adp) & \best{4.36} & 0.683 / 0.659 & 0.877 & \best{0.073 / 0.068} & 0.793 & 0.829 & 0.055 & 0.918 / 0.837 \\
\oursrow $K=6$ & \textbf{\sys (\covreset, Ours)} & 5.95 & 0.675 / 0.653 & 0.879 & \best{0.073 / 0.068} & 0.805 & 0.834 & \best{0.035} & 0.912 / 0.824 \\
\midrule
$K=12$ & \origut (Human Oracle) & 48.59 & 0.744 / 0.721 & 0.911 & 0.047 / 0.043 & 0.990 & 1.000 & 0.000 & 1.000 / 1.000 \\
$K=12$ & \naiveut & 10.77 & 0.668 / 0.646 & 0.873 & 0.085 / 0.079 & 0.791 & 0.813 & 0.078 & 0.894 / 0.772 \\
$K=12$ & \promptthree + \patchast (Fix) & 10.77 & 0.671 / 0.649 & 0.871 & 0.085 / 0.079 & 0.789 & 0.845 & 0.163 & 0.902 / 0.778 \\
$K=12$ & 3-Layer + StratRandom-K & 10.77 & 0.674 / 0.651 & 0.878 & 0.073 / 0.068 & 0.819 & 0.844 & 0.075 & 0.917 / 0.832 \\
$K=12$ & 3-Layer + \patchast v3 (Fix) & 10.77 & 0.682 / 0.658 & 0.881 & 0.066 / 0.062 & \best{0.852} & \best{0.872} & 0.118 & 0.935 / \best{0.876} \\
$K=12$ & 3-Layer + \patchast v3 (Adp) & \best{6.10} & 0.689 / 0.665 & 0.880 & 0.066 / 0.062 & 0.817 & 0.851 & 0.058 & 0.927 / 0.841 \\
\oursrow $K=12$ & \textbf{\sys (\covreset, Ours)} & 10.77 & \best{0.691 / 0.667} & \best{0.885} & \best{0.065 / 0.061} & 0.851 & 0.870 & \best{0.055} & \best{0.938} / \best{0.876} \\
\bottomrule
\end{tabular}
\end{adjustbox}
\end{widetable}

\FloatBarrier
\subsection{Supporting Tables for Figures 3a, 3b, 4b, and 5}
\label{app:kreg_cost_blind}

Tables~\ref{tab:kreg}, \ref{tab:sparse}, \ref{tab:cost}, and~\ref{tab:blind_strat} cover the regression-allocation sweep, sparse developer-test augmentation, execution costs, and blind retrieval strata for default \sys (\covreset) alongside mutation-channel alternatives.

\begin{widetable}[!ht]
\centering
\caption{\textbf{Regression allocation frontier ($k_{\mathrm{reg}} \in \{0, 1, 2, 3\}$ and unconstrained default, $K=8$, Matched $N=39$), matching Figure~\ref{fig:kreg_sparse}a.} Top panel evaluates default \sys (\covreset); bottom panel reports the \patchast v3 mutation-channel alternative for reference.}
\label{tab:kreg}
\begin{adjustbox}{max width=\textwidth}
\scriptsize
\setlength{\tabcolsep}{3.6pt}
\begin{tabular}{l c r c c c c c c c}
\toprule
\textbf{Compiler} & \textbf{$k_{\mathrm{reg}}$} & \textbf{Mean Reg} & \textbf{Ladder Sp.} & \textbf{Real Pass@1} & \textbf{Real RegRate} & \textbf{Real PW(Pure)} & \textbf{Real Reg Rej} & \textbf{FNR} & \textbf{Real AUROC} \\
\midrule
\covreset & 0 & 0.00 & 0.823 & 0.678 & 0.077 & 0.799 & 0.821 & \best{0.049} & 0.912 \\
\covreset & 1 & 0.82 & 0.713 & 0.690 & 0.066 & 0.837 & 0.866 & 0.052 & 0.936 \\
\covreset & 2 & 1.46 & 0.707 & \best{0.691} & 0.066 & \best{0.841} & 0.866 & 0.052 & \best{0.938} \\
\covreset & 3 & 2.00 & 0.703 & 0.684 & 0.066 & 0.828 & 0.866 & 0.052 & 0.928 \\
\oursrow \textbf{\covreset (Default)} & \textbf{unconst.} & \textbf{2.03} & 0.698 & \best{0.691} & \best{0.065} & 0.840 & \best{0.870} & 0.052 & \best{0.938} \\
\midrule
\patchast v3 & 0 & 0.00 & \best{0.833} & 0.665 & 0.081 & 0.806 & 0.818 & 0.098 & 0.906 \\
\patchast v3 & 1 & 0.87 & 0.753 & 0.675 & 0.073 & 0.830 & 0.849 & 0.098 & 0.925 \\
\patchast v3 & 2 & 1.49 & 0.740 & 0.682 & 0.066 & 0.840 & 0.872 & 0.101 & 0.934 \\
\patchast v3 & 3 & 2.00 & 0.718 & \best{0.691} & 0.066 & 0.838 & 0.872 & 0.072 & 0.937 \\
\bottomrule
\end{tabular}
\end{adjustbox}
\end{widetable}

\begin{widetable}[!ht]
\centering
\caption{\textbf{Sparse developer \origut augmentation ($m \in \{0,1,2\}$, Regime~B mixed, $K_{\mathrm{add}}=6$, 20 seeds, $N=39$), matching Figure~\ref{fig:kreg_sparse}b.} Highlights default zero-mutant \covreset and \texttt{Cov-Reset+1} alongside the heavier \patchast v3 mutation alternative.}
\label{tab:sparse}
\begin{adjustbox}{max width=\textwidth}
\scriptsize
\setlength{\tabcolsep}{3.4pt}
\begin{tabular}{c l r c c c c c c c}
\toprule
\textbf{$m$} & \textbf{Verifier Configuration} & \textbf{Tests} & \textbf{Pass@1} & \textbf{RegRate} & \textbf{PW(Pure)} & \textbf{Reg Rej} & \textbf{FNR $\downarrow$} & \textbf{AUROC} & \textbf{Rej@5\%} \\
\midrule
0 & Sparse \origut Only & 0.00 & 0.562 & 0.148 & 0.000 & 0.000 & \best{0.000} & 0.500 & 0.000 \\
0 & $+$ \naiveut & 5.79 & 0.660 & 0.095 & 0.695 & 0.728 & 0.035 & 0.856 & 0.675 \\
\oursrow 0 & \textbf{$+$ \sys (\covreset)} & 5.79 & 0.673 & \best{0.073} & 0.794 & 0.834 & \best{0.035} & 0.906 & 0.812 \\
0 & $+$ \sys (\texttt{Cov-Reset+1}) & 4.49 & 0.667 & 0.075 & 0.771 & 0.788 & \best{0.035} & 0.890 & 0.767 \\
0 & $+$ \patchast v3 (Fix, Mut.\ Alt.) & 5.79 & \best{0.682} & \best{0.073} & \best{0.816} & \best{0.849} & 0.069 & \best{0.922} & \best{0.845} \\
\midrule
1 & Sparse \origut Only (1 F2P) & 1.00 & 0.670 & 0.100 & 0.628 & 0.733 & \best{0.000} & 0.852 & 0.704 \\
1 & $+$ \naiveut & 6.79 & 0.695 & 0.089 & 0.777 & 0.783 & 0.035 & 0.901 & 0.801 \\
\oursrow 1 & \textbf{$+$ \sys (\covreset)} & 6.79 & 0.702 & \best{0.073} & 0.840 & 0.859 & \best{0.035} & 0.930 & 0.859 \\
1 & $+$ \sys (\texttt{Cov-Reset+1}) & 5.49 & 0.699 & \best{0.073} & 0.830 & 0.859 & \best{0.035} & 0.923 & 0.843 \\
1 & $+$ \patchast v3 (Fix, Mut.\ Alt.) & 6.79 & \best{0.711} & \best{0.073} & \best{0.857} & \best{0.867} & 0.069 & \best{0.944} & \best{0.887} \\
1 & $+$ \patchast v3 (Adp, Mut.\ Alt.) & \best{5.28} & 0.710 & \best{0.073} & 0.841 & 0.864 & 0.055 & 0.939 & 0.877 \\
\midrule
2 & Sparse \origut Only (1 F2P + 1 P2P) & 1.97 & 0.682 & 0.082 & 0.734 & 0.807 & \best{0.000} & 0.885 & 0.769 \\
2 & $+$ \naiveut & 7.77 & 0.704 & 0.079 & 0.818 & 0.829 & 0.035 & 0.922 & 0.844 \\
\oursrow 2 & \textbf{$+$ \sys (\covreset)} & 7.77 & 0.711 & 0.066 & 0.859 & 0.890 & \best{0.035} & 0.942 & 0.883 \\
2 & $+$ \sys (\texttt{Cov-Reset+1}) & 6.46 & 0.706 & 0.066 & 0.847 & 0.890 & \best{0.035} & 0.934 & 0.867 \\
2 & $+$ \patchast v3 (Fix, Mut.\ Alt.) & 7.77 & \best{0.717} & \best{0.065} & \best{0.875} & \best{0.899} & 0.069 & \best{0.953} & \best{0.906} \\
2 & $+$ \patchast v3 (Adp, Mut.\ Alt.) & \best{6.26} & \best{0.717} & \best{0.065} & 0.867 & 0.896 & 0.055 & 0.951 & 0.902 \\
\midrule
Full & Full \origut (Oracle) & 48.59 & 0.744 & 0.047 & 0.990 & 1.000 & 0.000 & 1.000 & 1.000 \\
\bottomrule
\end{tabular}
\end{adjustbox}
\end{widetable}

\begin{widetable}[!ht]
\centering
\caption{\textbf{Execution-time projections and 128-evaluation end-to-end Docker replays, in seconds.} Top panel shows modeled mean costs on 39 matched tasks. Ratios divide flat by selected total time, including offline costs. Bottom panel shows full end-to-end wall-clock measurements across $N=128$ evaluations per task (nine fresh containers, $1{,}152$ candidate runs, $20{,}992$ test results) including container lifecycle, staging, screening, mutant generation/execution or branch tracing, patch application, and pytest execution.}
\label{tab:cost}
\begin{adjustbox}{max width=\textwidth}
\scriptsize
\setlength{\tabcolsep}{3.5pt}
\begin{tabular}{c l r c r c c c}
\toprule
\textbf{Startup} & \textbf{Method} & \textbf{Offline} & \textbf{Online / flat} & \textbf{$N^*$} & \textbf{$N=64$} & \textbf{$N=256$} & \textbf{$N=1024$} \\
\midrule
0\% & \comput (Fix) & 28.59 & 0.282 / 1.922 & 13.5 & $2.78\times$ & $4.94\times$ & $6.21\times$ \\
0\% & \comput (Adp) & 28.59 & 0.226 / 1.922 & 13.0 & $3.01\times$ & $5.76\times$ & $7.59\times$ \\
25\% & \comput (Fix) & 41.88 & 0.816 / 2.253 & 24.3 & $1.61\times$ & $2.33\times$ & $2.64\times$ \\
25\% & \comput (Adp) & 41.88 & 0.765 / 2.253 & 23.5 & $1.66\times$ & $2.45\times$ & $2.80\times$ \\
50\% & \comput (Fix) & 60.96 & 1.578 / 2.736 & 46.1 & $1.13\times$ & $1.52\times$ & $1.68\times$ \\
50\% & \comput (Adp) & 60.96 & 1.536 / 2.736 & 44.5 & $1.15\times$ & $1.56\times$ & $1.72\times$ \\
\bottomrule
\end{tabular}
\end{adjustbox}
\smallskip

\begin{adjustbox}{max width=\textwidth}
\scriptsize
\setlength{\tabcolsep}{3.2pt}
\begin{tabular}{l l r r r r r r l}
\toprule
\textbf{Task (Repo)} & \textbf{Arm} & \textbf{Distinct} & \textbf{Tests} & \textbf{Offline} & \textbf{Online (128)} & \textbf{Total (64)} & \textbf{Total (128)} & \textbf{First $<$ Flat} \\
\midrule
\texttt{106909db} (\texttt{ans}) & Mutation Variant (Adp) & 13 & 8 & 20.50 & 73.51 & 57.62 & 94.01 & $N=102$ \\
\texttt{106909db} (\texttt{ans}) & \sys (\covreset) & 13 & 8 & 3.95 & 73.20 & \best{40.80} & \best{77.15} & $N=1$ \\
\texttt{106909db} (\texttt{ans}) & \promptthree Full & 13 & 37 & 4.16 & 94.03 & 51.54 & 98.19 & -- \\
\midrule
\texttt{0dc5b20f} (\texttt{ol}) & Mutation Variant (Adp) & 13 & 5 & 20.70 & 98.31 & 69.60 & 119.02 & $N=58$ \\
\texttt{0dc5b20f} (\texttt{ol}) & \sys (\covreset) & 13 & 8 & 4.41 & 100.87 & \best{54.75} & \best{105.28} & $N=1$ \\
\texttt{0dc5b20f} (\texttt{ol}) & \promptthree Full & 13 & 59 & 6.23 & 128.60 & 70.53 & 134.84 & -- \\
\midrule
\texttt{1943fa07} (\texttt{qb}) & Mutation Variant (Adp) & 12 & 8 & 56.16 & 207.15 & 159.32 & 263.31 & $>128$ \\
\texttt{1943fa07} (\texttt{qb}) & \sys (\covreset) & 12 & 8 & 7.51 & 186.06 & 99.99 & 193.57 & $>128$ \\
\texttt{1943fa07} (\texttt{qb}) & \promptthree Full & 12 & 23 & 6.04 & 183.16 & \best{97.29} & \best{189.20} & -- \\
\midrule
\textbf{3-Task Sum} & Mutation Variant (Adp) & 38 & 7.0 avg & 97.36 & 378.98 & 286.54 & 476.33 & $>128$ \\
\textbf{3-Task Sum} & \textbf{\sys (\covreset)} & 38 & 8.0 avg & \best{15.86} & \best{360.13} & \best{195.55} & \best{375.99} & $\mathbf{N=1}$ \\
\textbf{3-Task Sum} & \promptthree Full & 38 & 39.7 avg & 16.43 & 405.80 & 219.37 & 422.23 & -- \\
\bottomrule
\end{tabular}
\end{adjustbox}
\end{widetable}

\para{Timing model}
For each matched task, let $b$ be measured batch time per variant, $r$ the number of raw tests in that batch, and $m$ the eligible flat suite size. The means of $b$ and $r$ are 5.39 seconds and 150 tests. We divide elapsed time by the original variant count, excluding candidates added later. For a startup share $f_0$ at $m$ tests, let $u=m f_0/(1-f_0)$. We model a run of $s$ tests by $t(s)=b(s+u)/(r+u)$. Both pipelines pay for two raw-pool runs on the base and reference. The mutation pipeline also pays for each mutant on the eligible three-layer suite. The branch baseline pays for a separate measured coverage pass. With preparation cost $A$ and per-patch cost $B$, we compare mean $A+NB$ across tasks. $N^*$ is the intersection of the two mean cost lines. These projections assume equal incremental cost per test within a task.

\para{End-to-end replay protocol}
We chose the lexicographically smallest eight-character task code per repository (\texttt{106909db}, \texttt{0dc5b20f}, \texttt{1943fa07}) and ran each arm in its own freshly created, network-isolated Docker container on the pinned local image. Each arm screened its raw pool on base and reference, then either reconstructed and executed the archived mutant manifest (26, 28, and 28 mutants) or traced branch exits on the reference fix; all selected suites matched the paper archive exactly, and all $1{,}020$ screening, $2{,}182$ mutant, $118$ traced-coverage, and $20{,}992$ candidate outcomes matched cached records. For online scoring, distinct patches (13, 13, 12) were sorted by hash and cycled to $N=128$ evaluations per task, rotating all six execution orders of the three arms across candidates. Timings use the host monotonic clock over each arm's active intervals, including container creation, staging, teardown, patch restoration and application, pytest execution, parsing, and scoring, while excluding test/patch generation, image downloads, official grading, and neural tie-breaking. Smaller-$N$ checkpoints ($N \in \{\text{distinct}, 16, 32, 64\}$) are prefixes of the 128-run trace rather than independent replications.

\begin{widetable}[!ht]
\centering
\caption{\textbf{Verifier performance stratified by blind production-file completeness ($K=8$), matching Figure~\ref{fig:hybrid_stratification}b.} Highlights default \sys (\covreset and \texttt{Cov-Reset+1}) alongside \patchast v3 mutation alternatives.}
\label{tab:blind_strat}
\begin{adjustbox}{max width=\textwidth}
\scriptsize
\setlength{\tabcolsep}{2.8pt}
\begin{tabular}{l l c c c c c c c}
\toprule
\textbf{Stratum (Tasks)} & \textbf{Verifier Arm} & \textbf{Pass@1 (M/ITT)} & \textbf{RegRate} & \textbf{PW(Pure)} & \textbf{Reg Rej} & \textbf{FNR $\downarrow$} & \textbf{AUROC} & \textbf{Rej@5\%} \\
\midrule
\texttt{Blind-Complete} (10) & \origut & 0.900 / 0.900 & 0.083 & 0.984 & 1.000 & 0.000 & 1.000 & 1.000 \\
\texttt{Blind-Complete} (10) & \naiveut & 0.764 / 0.764 & 0.191 & 0.639 & 0.661 & \best{0.000} & 0.819 & 0.637 \\
\texttt{Blind-Complete} (10) & \promptthree + \patchast & 0.749 / 0.749 & 0.186 & 0.629 & 0.726 & 0.034 & 0.801 & 0.574 \\
\texttt{Blind-Complete} (10) & \patchast v3 (Fix / Adp) & \best{0.797 / 0.797} & 0.150 & 0.716 & 0.763 & 0.009 & \best{0.860} & \best{0.720} \\
\texttt{Blind-Complete} (10) & \sys (\texttt{Cov-Reset+1}) & 0.770 / 0.770 & \best{0.145} & 0.674 & \best{0.772} & \best{0.000} & 0.829 & 0.658 \\
\oursrow \texttt{Blind-Complete} (10) & \textbf{\sys (\covreset, Ours)} & \best{0.797 / 0.797} & \best{0.145} & \best{0.718} & \best{0.772} & \best{0.000} & \best{0.860} & \best{0.720} \\
\midrule
\texttt{Blind-Missing} (33) & \origut & 0.690 / 0.667 & 0.035 & 0.993 & 1.000 & 0.000 & 1.000 & 1.000 \\
\texttt{Blind-Missing} (33) & \naiveut & 0.629 / 0.605 & 0.057 & 0.780 & 0.842 & 0.108 & 0.889 & 0.760 \\
\texttt{Blind-Missing} (33) & \promptthree + \patchast & 0.645 / 0.619 & 0.050 & 0.849 & 0.927 & 0.204 & 0.951 & 0.874 \\
\texttt{Blind-Missing} (33) & \patchast v3 (Fix) & 0.642 / 0.616 & \best{0.037} & \best{0.890} & \best{0.947} & 0.142 & 0.969 & 0.926 \\
\texttt{Blind-Missing} (33) & \patchast v3 (Adp) & 0.652 / 0.625 & \best{0.037} & 0.844 & 0.912 & 0.080 & 0.959 & 0.897 \\
\texttt{Blind-Missing} (33) & \sys (\texttt{Cov-Reset+1}) & 0.645 / 0.619 & 0.040 & 0.856 & 0.861 & \best{0.051} & 0.951 & 0.883 \\
\oursrow \texttt{Blind-Missing} (33) & \textbf{\sys (\covreset, Ours)} & \best{0.654 / 0.627} & \best{0.037} & \best{0.890} & 0.938 & 0.076 & \best{0.975} & \best{0.950} \\
\bottomrule
\end{tabular}
\end{adjustbox}
\end{widetable}

\FloatBarrier
\subsection{Hybrid Execution-Gated Verification at \texorpdfstring{$K=6$ and $K=12$}{K=6 and K=12}}
\label{app:hybrid}

Table~\ref{tab:app_hybrid} extends Table~\ref{tab:hybrid_k8} to budget caps $K=6$ and $K=12$. At $K=12$, default \sys (\covreset) $+$ \lextie(7B) reaches $\passone=0.705 / 0.686$, $\avgqual=0.887$, $\regrate=0.064 / 0.058$, $\pwpure=0.930$, $\auroc=0.959$, and $\rejat=0.924$.

\begin{widetable}[!ht]
\centering
\caption{\textbf{Hybrid verification at $K=6$ and $K=12$.} The matched analysis has 39 tasks and 527 records, with 43 tasks and 580 records for ITT.}
\label{tab:app_hybrid}
\begin{adjustbox}{max width=\textwidth}
\scriptsize
\setlength{\tabcolsep}{3.4pt}
\begin{tabular}{c l r c c c c c c}
\toprule
\textbf{Cap} & \textbf{Method} & \textbf{Tests} & \textbf{Pass@1 (M/ITT)} & \textbf{AvgQual} & \textbf{RegRate (M/ITT)} & \textbf{PW(Pure)} & \textbf{AUROC} & \textbf{Rej@5\%} \\
\midrule
$K=6$ & \patchast v3 (Fixed-K) + \lextie(7B) & 5.95 & 0.679 / 0.663 & 0.870 & 0.090 / 0.081 & \best{0.907} & \best{0.943} & \best{0.905} \\
$K=6$ & \patchast v3 (Adaptive-K) + \lextie(7B) & \best{4.36} & 0.679 / 0.663 & 0.865 & 0.090 / 0.081 & 0.894 & 0.941 & 0.885 \\
\oursrow $K=6$ & \textbf{\sys (\covreset) + \lextie(7B)} & 5.95 & 0.679 / 0.663 & \best{0.872} & 0.090 / 0.081 & 0.900 & 0.927 & 0.880 \\
\midrule
$K=12$ & \patchast v3 (Fixed-K) + \lextie(7B) & 10.77 & 0.692 / 0.674 & 0.880 & \best{0.064 / 0.058} & 0.927 & 0.956 & \best{0.924} \\
$K=12$ & \patchast v3 (Adaptive-K) + \lextie(7B) & \best{6.10} & \best{0.705 / 0.686} & 0.878 & \best{0.064 / 0.058} & 0.912 & 0.956 & 0.889 \\
\oursrow $K=12$ & \textbf{\sys (\covreset) + \lextie(7B)} & 10.77 & \best{0.705 / 0.686} & \best{0.887} & \best{0.064 / 0.058} & \best{0.930} & \best{0.959} & \best{0.924} \\
Full & \promptthree Full-Pool + \lextie(7B) & 54.56 & 0.705 / 0.686 & 0.886 & 0.090 / 0.081 & 0.929 & 0.954 & 0.885 \\
\bottomrule
\end{tabular}
\end{adjustbox}
\end{widetable}

\FloatBarrier
\subsection{Synthesis Token Usage and Model Snapshot Provenance}
\label{app:tokens_snapshots}

Tables~\ref{tab:tokens} and~\ref{tab:snapshots} document exact mean synthesis token consumption per task and complete model identifier provenance across all 43 tasks and 580 candidate patches.

\begin{widetable}[!ht]
\centering
\caption{\textbf{Exact mean LLM verifier synthesis tokens per task ($N=43$ tasks, \texttt{qwen3.8-flash}).} Reasoning tokens are a subset of Completion tokens ($\text{Total} = \text{Prompt} + \text{Completion}$ up to rounding).}
\label{tab:tokens}
\scriptsize
\begin{tabular}{l r r r r r}
\toprule
\textbf{Synthesis Arm} & \textbf{Tasks} & \textbf{Prompt Tok.} & \textbf{Completion Tok.} & \textbf{Reasoning Tok.} & \textbf{Total Tokens} \\
\midrule
\naiveut (1 call) & 43 & 8,184 & 3,688 & 568 & 11,873 \\
Prompt-Comp-UT (1 call) & 43 & 8,193 & 4,542 & 557 & 12,735 \\
\promptthree (3 calls) & 43 & 24,580 & 13,777 & 1,656 & 38,357 \\
\oursrow \textbf{Structured 3-Layer (3 calls)} & 43 & 24,591 & 8,608 & 2,089 & \best{33,199} ($-13.4\%$) \\
\bottomrule
\end{tabular}
\end{widetable}

\begin{widetable}[!ht]
\centering
\caption{\textbf{Model identifier and reproducibility provenance across synthesis, rollouts, and neural verification.}}
\label{tab:snapshots}
\begin{adjustbox}{max width=\textwidth}
\scriptsize
\setlength{\tabcolsep}{4.0pt}
\begin{tabular}{l l r p{2.05in}}
\toprule
\textbf{Role} & \textbf{Model Identifier} & \textbf{Count} & \textbf{Reproducibility Provenance} \\
\midrule
Test Synthesizer & \texttt{qwen3.8-flash} & 43 tasks & Commercial API gateway alias (fixed across all arms). \\
Solver (\texttt{strong}) & \texttt{gpt-6-astra} & 172 & Gateway alias (paired with open-weight tier). \\
Solver (\texttt{medium}) & \texttt{k3.1-pro} & 162 & Gateway alias (paired with open-weight tier). \\
Solver (\texttt{weak}) & \texttt{qwen3.8-max} & 172 & Gateway alias (paired with open-weight tier). \\
Solver (\texttt{open\_weak}) & \texttt{Qwen/Qwen2.5-Coder-7B-Instruct} & 74 & Public HuggingFace checkpoint (100\% open). \\
Neural Verifier / ORM & \texttt{Qwen/Qwen2.5-Coder-7B-Instruct} & 580 & Public HuggingFace checkpoint (100\% open). \\
\bottomrule
\end{tabular}
\end{adjustbox}
\end{widetable}

\FloatBarrier
\subsection{Case Study Walkthrough: \texorpdfstring{\texttt{ansible/\allowbreak{}nxos\_\allowbreak{}vrf\_\allowbreak{}af} (Commit \texttt{77658704})}{ansible/nxos\_vrf\_af (Commit 77658704)}}
\label{app:case_study}

On \swebpro task \texttt{77658704} (\texttt{ansible/\allowbreak{}ansible}, \texttt{nxos\_\allowbreak{}vrf\_\allowbreak{}af}), the issue requests manual \texttt{route-target import} and \texttt{export} configuration while preserving existing EVPN \texttt{auto} route-target and address-family setup across 14 four-tier candidate patches (8 \texttt{pass}, 6 \texttt{regression}):
\begin{itemize}[leftmargin=1.4em,itemsep=1.5pt,topsep=2pt]
  \item \textbf{Pure Neural Verifier (\texttt{Base-7B ORM}, 0 tests):} Ranks regression patch \texttt{weak\_4} (official quality $0.46$) first at $P_{\mathrm{ORM}}=0.947$, ahead of all 8 valid fixes ($P_{\mathrm{ORM}} \in [0.893, 0.932]$).
  \item \textbf{Flat \promptthree + \patchast (8 tests) and \texttt{Full-Pool} (52 tests):} All four \texttt{weak} regressions pass $8/8=1.00$ on the 8-test flat suite, and three of four (including \texttt{weak\_4}) pass $52/52=1.00$ on the 52-test flat pool, while valid patch \texttt{medium\_1} is falsely penalized ($51/52=0.98$). Under \lextie(7B), both flat verifiers pick regression patch \texttt{weak\_4} at Top-1.
  \item \textbf{\sys (\covreset, 8 tests) + \lextie(7B):} From 20 screened layered tests, Algorithm~\ref{alg:cov_reset} selects 3 pure \texttt{nop}-passing \texttt{Reg} invariants and 5 \texttt{nop}-failing functional tests via modified-file branch coverage reset (zero mutants). The retained invariant \texttt{test\_\allowbreak{}existing\_\allowbreak{}state\_\allowbreak{}present\_\allowbreak{}creates\_\allowbreak{}address\_\allowbreak{}family\_\allowbreak{}when\_\allowbreak{}missing} intercepts all four \texttt{weak} regressions (\texttt{weak\_4} scores $7/8=0.875$), the remaining two \texttt{open\_weak} regressions drop to $4/8$ and $3/8$, and all 8 valid fixes pass $8/8=1.000$ ($0\%$ \vfnr). Zero-shot AST-7B then breaks the tie to pick valid fix \texttt{strong\_2} ($P_{\mathrm{ORM}}=0.932$, official quality $1.00$). (The 7-test mutation-channel adaptive variant retains the same invariant for $6/7$ on \texttt{weak\_4} and $7/7$ on all valid fixes.)
\end{itemize}

\FloatBarrier
\subsection{Complete Task-Level Paired Flip and Repository Concentration Audit}
\label{app:flips}

Tables~\ref{tab:app_flips_k8} and~\ref{tab:app_flips_disc} provide the complete task-level paired flip audit supporting Table~\ref{tab:task_flips}, including ITT ($N=43$) intervals, exact flipped task codes, and per-repository discrimination wins for the primary selector-isolation comparison at $K \in \{8, 12\}$. On the four zero-yield tasks excluded from Matched ($N=39$), all hybrid arms fall back identically to \texttt{Base-7B ORM} and all standalone execution arms fall back identically to uniform random, so every hybrid comparison adds exactly four ties under ITT ($N=43$).

\begin{widetable}[!ht]
\centering
\caption{\textbf{Complete task-level paired flip audit for default \sys (\covreset) at $K=8$ (Matched $N=39$ and ITT $N=43$) with exact flipped task codes.} Prefix \texttt{+} marks a task improved by A over B; \texttt{-} marks a task where B beats A.}
\label{tab:app_flips_k8}
\begin{adjustbox}{max width=\textwidth}
\scriptsize
\setlength{\tabcolsep}{2.0pt}
\begin{tabular}{l l c c c >{\raggedright\arraybackslash}p{2.12in}}
\toprule
\textbf{Comparison (A vs.\ B)} & \textbf{Metric} & \textbf{M $\Delta$ [95\% CI]} & \textbf{ITT $\Delta$ [95\% CI]} & \textbf{W/L/T (Bin)} & \textbf{Flipped Task Codes (Matched $N=39$)} \\
\midrule
\comput(\covreset) vs.\ StratRand & \passone & $+.021^*$ $[+.007,+.040]$ & $+.018^*$ $[+.003,+.036]$ & 11/0/28 & \texttt{+106909db}, \texttt{+77658704}, \texttt{+b2a289dc}, \texttt{+d72025be}, \texttt{+de5858f4}, \texttt{+5de7de19}, \texttt{+6fdbbeee}, \texttt{+b112069e}, \texttt{+f3b26c2c}, \texttt{+35168ade}, \texttt{+e5340c44} \\
\comput(\covreset) vs.\ StratRand & \regrate & $-.010^*$ $[-.022,-.002]$ & $-.009^*$ $[-.020,-.001]$ & 6/0/33 & \texttt{+106909db}, \texttt{+77658704}, \texttt{+0dc5b20f}, \texttt{+6fdbbeee}, \texttt{+b112069e}, \texttt{+f3b26c2c} \\
\comput(\covreset)+7B vs.\ Base-7B ORM & \passone & $+.077$ $[.000,+.179]$ & $+.070$ $[.000,+.163]$ & 3/0/36 (3/0) & \texttt{+106909db}, \texttt{+77658704}, \texttt{+f3b26c2c} \\
\comput(\covreset)+7B vs.\ Base-7B ORM & \regrate & $-.103$ $[-.205,-.026]$ & $-.093$ $[-.186,-.023]$ & 4/0/35 (4/0) & \texttt{+106909db}, \texttt{+77658704}, \texttt{+53d376b1}, \texttt{+f3b26c2c} \\
\comput(\covreset)+7B vs.\ P3+AST+7B & \passone & $+.051$ $[.000,+.128]$ & $+.047$ $[.000,+.116]$ & 2/0/37 (2/0) & \texttt{+77658704}, \texttt{+f3b26c2c} \\
\comput(\covreset)+7B vs.\ P3+AST+7B & \regrate & $-.051$ $[-.128,.000]$ & $-.047$ $[-.116,.000]$ & 2/0/37 (2/0) & \texttt{+77658704}, \texttt{+f3b26c2c} \\
\comput(\covreset)+7B vs.\ StratRand(20s)+7B & \passone & $+.035$ $[+.004,+.075]$ & $+.032$ $[+.004,+.069]$ & 4/0/35 & \texttt{+106909db}, \texttt{+77658704}, \texttt{+de5858f4}, \texttt{+f3b26c2c} \\
\comput(\covreset)+7B vs.\ StratRand(20s)+7B & \regrate & $-.026$ $[-.060,.000]$ & $-.023$ $[-.055,.000]$ & 3/0/36 & \texttt{+106909db}, \texttt{+77658704}, \texttt{+f3b26c2c} \\
\oursrow \comput(\covreset)+7B vs.\ Full-Pool(55t)+7B & \passone & $+.000$ $[-.077,+.077]$ & $+.000$ $[-.070,+.070]$ & 1/1/37 (1/1) & \texttt{+77658704} ($0\!\to\!1$), \texttt{-d72025be} ($1\!\to\!0$; 1 valid / 10 partial) \\
\oursrow \comput(\covreset)+7B vs.\ Full-Pool(55t)+7B & \regrate & $-.026$ $[-.077,.000]$ & $-.023$ $[-.070,.000]$ & 1/0/38 (1/0) & \texttt{+77658704} ($1\!\to\!0$) \\
\comput(\covreset)+7B vs.\ \comput(\covreset) & \passone & $+.016$ $[-.008,+.044]$ & $+.021$ $[-.002,+.049]$ & 6/2/31 & \texttt{+d2f80991}, \texttt{+de5858f4}, \texttt{+1894cb48}, \texttt{+5cef49ff}, \texttt{+c09e1439}, \texttt{+e57b6e0e}, \texttt{-d72025be}, \texttt{-f343c08f} \\
\comput(\covreset)+7B vs.\ SWE-Gym Moatless & \passone & $+.064$ $[-.013,+.154]$ & -- & 3/1/35 (3/0) & \texttt{+106909db}, \texttt{+b2a289dc}, \texttt{+2dd8966f}, \texttt{-f343c08f} \\
\bottomrule
\end{tabular}
\end{adjustbox}
\end{widetable}

\begin{widetable}[!ht]
\centering
\caption{\textbf{Matched discrimination flips with fallback scoring.} The two additional records give 527 matched records. Including \texttt{e57b6e0e/open\_weak\_2} adds one eligible task. At $K=8$, the same-pool difference changes from $+4.56$ to $+4.10$ pp on \pwpure (31 to 32 tasks), from $+3.06$ to $+2.75$ pp on \auroc and from $+6.18$ to $+5.56$ pp on \rejat (25 to 26 tasks).}
\label{tab:app_flips_disc}
\begin{adjustbox}{max width=\textwidth}
\scriptsize
\setlength{\tabcolsep}{3.5pt}
\begin{tabular}{c l r c c r c c}
\toprule
\textbf{Cap} & \textbf{Metric} & \textbf{$n$ (nz)} & \textbf{A vs.\ B} & \textbf{Mean $\Delta$ [95\% CI]} & \textbf{$p_{\mathrm{perm}}$} & \textbf{Win / Loss / Tie} & \textbf{Per-Repo (\texttt{ans}/\texttt{ol}/\texttt{qb})} \\
\midrule
$K=8$ & \pwpure & 32 (18) & 0.813 vs.\ 0.772 & $+0.0410$ $[+0.0105, +0.0764]$ & 0.0132 & \textbf{15 / 3 / 14} & 7-1 / 6-1 / 2-1 \\
$K=8$ & \auroc & 26 (13) & 0.917 vs.\ 0.890 & $+0.0275$ $[+0.0085, +0.0502]$ & 0.0149 & \textbf{11 / 2 / 13} & 4-1 / 5-0 / 2-1 \\
$K=8$ & \rejat & 26 (13) & 0.827 vs.\ 0.772 & $+0.0556$ $[+0.0162, +0.1015]$ & 0.0183 & \textbf{11 / 2 / 13} & 5-0 / 4-1 / 2-1 \\
\midrule
$K=12$ & \pwpure & 32 (16) & 0.826 vs.\ 0.793 & $+0.0322$ $[+0.0133, +0.0553]$ & 0.0008 & \textbf{15 / 1 / 16} & 7-1 / 6-0 / 2-0 \\
$K=12$ & \auroc & 26 (10) & 0.918 vs.\ 0.901 & $+0.0170$ $[+0.0054, +0.0318]$ & 0.0020 & \textbf{10 / 0 / 16} & 4-0 / 5-0 / 1-0 \\
$K=12$ & \rejat & 26 (10) & 0.843 vs.\ 0.800 & $+0.0431$ $[+0.0168, +0.0763]$ & 0.0020 & \textbf{10 / 0 / 16} & 4-0 / 5-0 / 1-0 \\
\bottomrule
\end{tabular}
\end{adjustbox}
\end{widetable}

\FloatBarrier
\subsection{Complete Zero-Reference-Patch (\texttt{No golden.patch}) Ablation and Weak-Policy Subpool Audit}
\label{app:ref_free}

Tables~\ref{tab:app_ref_free} and~\ref{tab:app_ref_free_weak} report the complete zero-reference ablation across all $6{,}383$ raw unfiltered tests. Without \texttt{golden.patch}, $1{,}701 / 5{,}320$ ($32.0\%$) raw \texttt{nop}-failing tests and $38 / 197$ ($19.3\%$) raw \texttt{Reg} \texttt{nop}-passing tests fail on the reference fix. Comparing the reference-gated \texttt{Fixed-K} pipeline against the \texttt{nop}-only stratified random pipeline lowers \vfnr by $48.3\text{pp}$ ($p_{\mathrm{perm}}=0.0004$) and \regrate by $2.73\text{pp}$ ($p_{\mathrm{perm}}=0.0234$), reflecting both reference gating and mutation-guided selection. Even in the fully reference-free regimes, three-layer atomic decomposition significantly lowers \vfnr relative to flat \promptthree (\texttt{nop}-only: $-20.0\text{pp}$, $p_{\mathrm{perm}}=0.0176$; consensus $\ge 50\%$: $-8.2\text{pp}$, $p_{\mathrm{perm}}=0.0078$). On the full mixed pool, $50\%$ candidate consensus recovers the same matched Top-1 point estimates ($\passone=0.705$, $\regrate=0.064$), but its reported $2.51$ tests/task is the retained suite size after executing the full raw \texttt{nop}-filtered pool (mean $26.31$ tests per patch) across the candidate batch, and on the weaker \texttt{weak+open\_weak} subpool (225 patches, $41.8\%$ valid), offline reference-gated \sys achieves higher \passone\ ($0.628$ vs.\ $0.603$) and lower \regrate\ ($0.103$ vs.\ $0.128$) than the 50\% consensus hybrid.

\begin{widetable}[!t]
\centering
\caption{\textbf{Complete zero-reference ablation across all $6{,}383$ raw cached tests (527 matched records on 39 tasks and 580 ITT records on 43 tasks).} \texttt{Disagree-Sel} runs dual-channel submodular coverage over candidate-patch disagreement with zero reference AST mutants; consensus rows report retained test counts after executing the raw \texttt{nop}-filtered pool across unique candidates in the batch. The $0.056$ vs.\ $0.058$ \vfnr difference between RefGated \texttt{Adaptive-K} and \texttt{Adaptive-K + \lextie(7B)} arises solely from fallback scoring on the single partially scored valid patch (\texttt{fad4a40a} \texttt{weak\_1}: $1.0$ vs.\ $P_{\mathrm{ORM}}<1.0$).}
\label{tab:app_ref_free}
\begin{adjustbox}{max width=\textwidth}
\scriptsize
\setlength{\tabcolsep}{2.2pt}
\begin{tabular}{l r r c c c c c c c}
\toprule
\textbf{Gating Regime \& Method} & \shortstack{\textbf{Non-}\\\textbf{Empty}} & \textbf{Tests} & \shortstack{\textbf{Pass@1}\\\textbf{(M/ITT)}} & \shortstack{\textbf{RegRate}\\\textbf{(M/ITT)}} & \textbf{PW(Pure)} & \textbf{Reg Rej} & \textbf{FNR} & \textbf{AUROC} & \textbf{Rej@5\%} \\
\midrule
RefFree [\texttt{nop}-only] \promptthree Full & 43/43 & 74.67 & 0.661 / 0.646 & 0.092 / 0.083 & 0.867 & 1.000 & 0.891 & 0.929 & 0.861 \\
RefFree [\texttt{nop}-only] 3-Layer Full & 43/43 & 26.31 & 0.645 / 0.632 & 0.094 / 0.085 & 0.850 & 1.000 & 0.691 & 0.894 & 0.851 \\
RefFree [\texttt{nop}-only] 3-Layer $K\!=\!8$ (20s) & 43/43 & 8.00 & 0.650 / 0.633 & 0.093 / 0.086 & 0.793 & 0.963 & 0.582 & 0.885 & 0.785 \\
\midrule
RefFree [Cons $\ge 1$] \promptthree Full & 43/43 & 61.62 & 0.661 / 0.646 & 0.092 / 0.083 & 0.867 & 0.976 & 0.525 & 0.929 & 0.861 \\
RefFree [Cons $\ge 1$] 3-Layer Full & 43/43 & 21.21 & 0.645 / 0.632 & 0.095 / 0.086 & 0.848 & 0.926 & 0.328 & 0.894 & 0.851 \\
RefFree [Cons $\ge 25\%$] \promptthree Full & 43/43 & 59.72 & 0.674 / 0.658 & 0.092 / 0.083 & 0.867 & 0.919 & 0.306 & 0.927 & 0.834 \\
RefFree [Cons $\ge 25\%$] 3-Layer Full & 43/43 & 20.79 & 0.667 / 0.652 & 0.077 / 0.070 & 0.860 & 0.872 & 0.214 & 0.912 & 0.870 \\
RefFree [Cons $\ge 25\%$] 3-Layer $K\!=\!8$ (Disagree) & 43/43 & 7.90 & 0.667 / 0.652 & 0.077 / 0.070 & 0.853 & 0.872 & 0.214 & 0.917 & 0.862 \\
RefFree [Cons $\ge 25\%$] 3-Layer Adp + 7B & 43/43 & 2.51 & 0.658 / 0.643 & 0.103 / 0.093 & 0.887 & 0.872 & 0.214 & 0.910 & 0.830 \\
RefFree [Cons $\ge 50\%$] \promptthree Full & 43/43 & 57.38 & 0.688 / 0.670 & 0.085 / 0.077 & 0.854 & 0.828 & 0.124 & 0.934 & 0.849 \\
RefFree [Cons $\ge 50\%$] 3-Layer Full & 43/43 & 20.13 & 0.691 / 0.666 & 0.066 / 0.060 & 0.863 & 0.866 & \best{0.043} & 0.941 & 0.881 \\
RefFree [Cons $\ge 50\%$] 3-Layer $K\!=\!8$ (Disagree) & 43/43 & 7.90 & 0.691 / 0.666 & 0.066 / 0.060 & 0.859 & 0.866 & \best{0.043} & 0.940 & 0.866 \\
RefFree [Cons $\ge 50\%$] 3-Layer Adp + 7B & 43/43 & 2.51 & \best{0.705 / 0.686} & \best{0.064 / 0.058} & \best{0.920} & 0.866 & \best{0.043} & 0.954 & 0.870 \\
\midrule
RefGated \promptthree Full-Pool (55t) & 39/43 & 54.56 & 0.708 / 0.682 & 0.075 / 0.070 & 0.849 & 0.920 & 0.251 & 0.925 & 0.809 \\
RefGated \comput (Fix, $K=8$) & 39/43 & 7.72 & 0.680 / 0.657 & 0.066 / 0.062 & 0.813 & 0.872 & 0.099 & 0.917 & 0.827 \\
RefGated \comput (Adp) & 39/43 & 5.41 & 0.687 / 0.663 & 0.066 / 0.062 & 0.782 & 0.851 & 0.056 & 0.911 & 0.808 \\
RefGated \patchast v3 (Adp) + \lextie(7B) & 39/43 & 5.41 & \best{0.705 / 0.686} & \best{0.064 / 0.058} & 0.905 & 0.851 & 0.058 & 0.956 & 0.889 \\
\oursrow \textbf{RefGated \sys (\covreset) + \lextie(7B)} & 39/43 & 7.72 & \best{0.705 / 0.686} & \best{0.064 / 0.058} & \best{0.922} & 0.870 & 0.053 & \best{0.959} & \best{0.924} \\
\origut (Human Oracle) & 43/43 & 48.59 & 0.744 / 0.721 & 0.047 / 0.043 & 0.991 & 1.000 & 0.000 & 1.000 & 1.000 \\
\bottomrule
\end{tabular}
\end{adjustbox}
\end{widetable}

\begin{widetable}[!t]
\centering
\caption{\textbf{Weak-policy candidate subpool (\texttt{weak + open\_weak} only: 225 candidate patches across 39 matched tasks, $41.8\%$ valid).} When valid candidates are a minority, as in early RLVR/DPO post-training, blind candidate consensus degrades relative to offline reference-gated \sys.}
\label{tab:app_ref_free_weak}
\begin{adjustbox}{max width=\textwidth}
\scriptsize
\setlength{\tabcolsep}{3.4pt}
\begin{tabular}{l r c c c c c c}
\toprule
\textbf{Method (\texttt{weak + open\_weak} Subpool)} & \textbf{Tests} & \textbf{Pass@1} & \textbf{RegRate} & \textbf{FNR} & \textbf{PW(Pure)} & \textbf{AUROC} & \textbf{Rej@5\%} \\
\midrule
RefFree [\texttt{nop}-only] 3-Layer Full & 26.31 & 0.596 & 0.120 & 0.670 & 0.904 & 0.966 & 0.955 \\
RefFree [Cons $\ge 25\%$] 3-Layer $K\!=\!8$ (Disagree) & 7.90 & 0.596 & 0.120 & 0.114 & 0.900 & 0.966 & 0.955 \\
RefFree [Cons $\ge 25\%$] 3-Layer Adp + \lextie(7B) & 2.49 & 0.603 & 0.128 & 0.114 & 0.913 & 0.964 & 0.924 \\
RefFree [Cons $\ge 50\%$] 3-Layer $K\!=\!8$ (Disagree) & 7.77 & 0.597 & 0.118 & \best{0.054} & 0.903 & 0.970 & 0.939 \\
RefFree [Cons $\ge 50\%$] 3-Layer Adp + \lextie(7B) & 2.49 & 0.603 & 0.128 & \best{0.054} & 0.924 & 0.972 & 0.932 \\
\midrule
RefGated \comput (Fix, $K=8$) & 7.72 & 0.617 & \best{0.094} & 0.132 & 0.880 & 0.966 & 0.932 \\
RefGated \patchast v3 (Adp) + \lextie(7B) & 5.41 & \best{0.628} & 0.103 & 0.060 & 0.926 & 0.992 & 0.970 \\
\oursrow \textbf{RefGated \sys (\covreset) + \lextie(7B)} & 7.72 & \best{0.628} & 0.103 & 0.090 & \best{0.936} & \best{0.996} & \best{0.992} \\
\origut (Human Oracle) & 48.59 & 0.641 & 0.094 & 0.000 & 0.991 & 1.000 & 1.000 \\
\bottomrule
\end{tabular}
\end{adjustbox}
\end{widetable}

\FloatBarrier
\subsection{Complete Leave-One-Repository-Out (LORO) Sensitivity Breakdown}
\label{app:loro}

Table~\ref{tab:app_loro} compares the 525 complete matched records and the 527 records with fallback scoring. Excluding \texttt{ansible} at $K=8$ gives a smaller \pwpure difference with fallback because \texttt{e57b6e0e} contributes an additional $-0.10$ task difference. The LORO variants are sensitivity checks on overlapping subsets.

\begin{widetable}[!ht]
\centering
\caption{\textbf{Complete LORO sensitivity across $K \in \{8, 12\}$ for default \sys (\covreset) and the \patchast v3 mutation alternative.} Top two panels report default \covreset minus \texttt{StratRandom-K} (Primary-525, supporting Table~\ref{tab:loro}); bottom panels report the \patchast v3 sensitivity across Primary-525 and Audit-527.}
\label{tab:app_loro}
\begin{adjustbox}{max width=\textwidth}
\scriptsize
\setlength{\tabcolsep}{2.4pt}
\begin{tabular}{l l c c c c}
\toprule
\textbf{Compiler, Regime \& Cap} & \textbf{Evaluated Repositories} & \shortstack{\textbf{PW(Pure)}\\$n$ (nz)} & \shortstack{\textbf{PW(Pure)}\\$\Delta$ [95\% CI] ($p$)} & \shortstack{\textbf{AUROC(Def)}\\$n$: $\Delta$ ($p$)} & \shortstack{\textbf{Rej@FNR$\le$5\%}\\$n$: $\Delta$ ($p$)} \\
\midrule
\covreset, Primary-525, $K=8$ & All 3 repositories & 31 (17) & $+0.0463$ $[+0.0152, +0.0824]$ ($0.0056$) & 25: $+0.0347$ ($0.0005$) & 25: $+0.0778$ ($0.0005$) \\
\covreset, Primary-525, $K=8$ & Drop \texttt{ansible} (\texttt{ol}+\texttt{qb}) & 19 (9) & $+0.0291$ $[+0.0018, +0.0616]$ ($0.0781$) & 15: $+0.0209$ ($0.0156$) & 15: $+0.0638$ ($0.0156$) \\
\covreset, Primary-525, $K=8$ & Drop \texttt{openlibrary} (\texttt{ans}+\texttt{qb}) & 20 (10) & $+0.0569$ $[+0.0143, +0.1091]$ ($0.0273$) & 17: $+0.0402$ ($0.0156$) & 17: $+0.0733$ ($0.0156$) \\
\covreset, Primary-525, $K=8$ & Drop \texttt{qutebrowser} (\texttt{ans}+\texttt{ol}) & 23 (15) & $+0.0512$ $[+0.0144, +0.0964]$ ($0.0172$) & 18: $+0.0411$ ($0.0020$) & 18: $+0.0937$ ($0.0020$) \\
\midrule
\covreset, Primary-525, $K=12$ & All 3 repositories & 31 (17) & $+0.0320$ $[+0.0098, +0.0571]$ ($0.0110$) & 25: $+0.0210$ ($0.0010$) & 25: $+0.0448$ ($0.0020$) \\
\covreset, Primary-525, $K=12$ & Drop \texttt{ansible} (\texttt{ol}+\texttt{qb}) & 19 (9) & $+0.0114$ $[-0.0083, +0.0296]$ ($0.2734$) & 15: $+0.0096$ ($0.0312$) & 15: $+0.0350$ ($0.0312$) \\
\covreset, Primary-525, $K=12$ & Drop \texttt{openlibrary} (\texttt{ans}+\texttt{qb}) & 20 (10) & $+0.0417$ $[+0.0136, +0.0755]$ ($0.0020$) & 17: $+0.0231$ ($0.0312$) & 17: $+0.0365$ ($0.0625$) \\
\covreset, Primary-525, $K=12$ & Drop \texttt{qutebrowser} (\texttt{ans}+\texttt{ol}) & 23 (15) & $+0.0407$ $[+0.0127, +0.0737]$ ($0.0178$) & 18: $+0.0284$ ($0.0020$) & 18: $+0.0608$ ($0.0039$) \\
\midrule
\patchast, Primary-525, $K=8$ & All 3 repositories & 31 (17) & $+0.0456$ $[+0.0165, +0.0801]$ ($0.0036$) & 25: $+0.0306$ ($0.0024$) & 25: $+0.0618$ ($0.0044$) \\
\patchast, Primary-525, $K=8$ & Drop \texttt{ansible} (\texttt{ol}+\texttt{qb}) & 19 (9) & $+0.0288$ $[+0.0046, +0.0588]$ ($0.0430$) & 15: $+0.0196$ ($0.0156$) & 15: $+0.0371$ ($0.0781$) \\
\patchast, Primary-525, $K=8$ & Drop \texttt{openlibrary} (\texttt{ans}+\texttt{qb}) & 20 (10) & $+0.0560$ $[+0.0155, +0.1076]$ ($0.0273$) & 17: $+0.0353$ ($0.0469$) & 17: $+0.0733$ ($0.0156$) \\
\patchast, Primary-525, $K=8$ & Drop \texttt{qutebrowser} (\texttt{ans}+\texttt{ol}) & 23 (15) & $+0.0503$ $[+0.0158, +0.0928]$ ($0.0090$) & 18: $+0.0353$ ($0.0078$) & 18: $+0.0715$ ($0.0117$) \\
\midrule
\patchast, Audit-527, $K=8$ & All 3 repositories & 32 (18) & $+0.0410$ $[+0.0105, +0.0764]$ ($0.0132$) & 26: $+0.0275$ ($0.0149$) & 26: $+0.0556$ ($0.0183$) \\
\patchast, Audit-527, $K=8$ & Drop \texttt{ansible} (\texttt{ol}+\texttt{qb}) & 20 (10) & $+0.0223$ $[-0.0053, +0.0537]$ ($0.1602$) & 16: $+0.0152$ ($0.1406$) & 16: $+0.0285$ ($0.2266$) \\
\patchast, Audit-527, $K=8$ & Drop \texttt{openlibrary} (\texttt{ans}+\texttt{qb}) & 21 (11) & $+0.0486$ $[+0.0073, +0.0986]$ ($0.0664$) & 18: $+0.0306$ ($0.0859$) & 18: $+0.0637$ ($0.0703$) \\
\patchast, Audit-527, $K=8$ & Drop \texttt{qutebrowser} (\texttt{ans}+\texttt{ol}) & 23 (15) & $+0.0502$ $[+0.0157, +0.0927]$ ($0.0090$) & 18: $+0.0353$ ($0.0078$) & 18: $+0.0715$ ($0.0117$) \\
\bottomrule
\end{tabular}
\end{adjustbox}
\end{widetable}

\FloatBarrier
\subsection{Internal Neural Comparisons and Cross-Repository Distillation}
\label{app:orm_audit}

We evaluate the frozen base ORM on the full four-tier data. We also use quantized low-rank adaptation (QLoRA)~\citep{dettmers2023qlora} with three supervision sources on a single held-out repository, \texttt{ansible}. The two training repositories contribute 27 matched tasks. The objective in Equation~\eqref{eq:soft_hybrid} combines margin-weighted Bradley--Terry~\citep{bradley1952rank} loss with class-balanced binary cross-entropy (BCE), using rank 16, scale 32, learning rate $2\times10^{-5}$ and $\lambda_{\mathrm{bce}}=0.20$.
\begin{equation}
  \mathcal{L}_{\mathrm{task}} =
  \frac{\sum_{s_i > s_j} (s_i - s_j)^2 \log\!\left(1 + e^{-(z_i - z_j)}\right)}{\sum_{s_i > s_j} (s_i - s_j)^2}
  + \lambda_{\mathrm{bce}} \cdot \mathrm{BCE}_{\mathrm{bal}}(z, s).
  \label{eq:soft_hybrid}
\end{equation}
Table~\ref{tab:orm_audit} reports the four-tier evaluation. The neural scores rank regressions above chance in aggregate (pooled regression AUROC 0.686). On the \texttt{ansible} holdout the three distilled variants have the same \regrate as the frozen model. This result applies only to these training conditions.

\begin{widetable}[!ht]
\centering
\caption{\textbf{Internal zero-test verifiers.} The top panel uses all 43 tasks and 580 four-tier records. The lower panel uses the 14-task \texttt{ansible} holdout (189 records). The asterisk denotes an unadjusted \pwpure difference of $+5.55$ pp versus the base ORM ($p_{\mathrm{perm}}=0.0156$).}
\label{tab:orm_audit}
\begin{adjustbox}{max width=\textwidth}
\scriptsize
\setlength{\tabcolsep}{3.5pt}
\begin{tabular}{l c c c c c c c}
\toprule
\textbf{Setting \& Arm (0 Tests)} & \textbf{Pass@1} & \textbf{AvgQual} & \textbf{RegRate} & \textbf{PW(Pure)} & \textbf{AUROC} & \textbf{Rej@5\%} & \shortstack{\textbf{Pooled}\\\textbf{RegAUC}} \\
\midrule
\multicolumn{8}{l}{\textit{All 3 Unseen Repositories OOD (43 Tasks / 580 Candidate Patches)}} \\
No Verifier (Random) & 0.548 & 0.789 & 0.136 & 0.000 & 0.500 & 0.000 & 0.500 \\
Base-7B ORM (0-shot, AST Full-Func) & 0.616 & 0.819 & \textbf{0.151} & 0.771 & 0.808 & 0.630 & \best{0.686} \\
\quad \textit{Per-repo (\texttt{ans}/\texttt{ol}/\texttt{qb})} & \textit{.50/.54/.80} & -- & \textit{.14/.32/.00} & \textit{.71/.71/.90} & \textit{.70/.82/.91} & -- & \textit{.65/.61/.76} \\
\midrule
\multicolumn{8}{l}{\textit{Holdout \texttt{ansible/ansible} Cross-Repo Distillation (14 Tasks / 189 Candidate Patches)}} \\
No Verifier (Random) & 0.490 & 0.761 & 0.112 & 0.000 & 0.500 & 0.000 & 0.500 \\
Base-7B ORM (0-shot, AST Full-Func) & 0.500 & 0.787 & 0.143 & 0.706 & 0.695 & 0.560 & 0.654 \\
7B $\leftarrow$ \comput (\texttt{soft\_hybrid}) & 0.500 & 0.789 & 0.143 & 0.724 & 0.704 & 0.573 & \best{0.664} \\
7B $\leftarrow$ \promptthree+\patchast & \best{0.524} & 0.793 & 0.143 & 0.758 & \best{0.734} & \best{0.623} & 0.656 \\
7B $\leftarrow$ \origut Oracle & \best{0.524} & \best{0.801} & 0.143 & \best{0.762}$^*$ & 0.732 & 0.603 & 0.658 \\
\origut (Execution Ceiling) & 0.714 & 0.908 & 0.000 & 1.000 & 1.000 & 1.000 & 1.000 \\
\bottomrule
\end{tabular}
\end{adjustbox}
\end{widetable}

\para{Three-fold sensitivity on the earlier candidate pool}
The earlier three-tier runs omit \texttt{open\_weak}. Each fold trains a rank-16 adapter with Bradley--Terry loss on the other two repositories using a learning rate of $2\times10^{-5}$ and a 12-step cap. The three folds have 27, 25 and 26 matched training tasks. We align the stored scores with patches by task, generation ID and patch hash. The resulting 458 matched records cover 39 tasks. Only 16 support \pwpure and 12 support \auroc. In order of \passone, \regrate and \auroc, the frozen model gives $(0.628,0.115,0.566)$. Distilling from developer tests gives $(0.628,0.115,0.575)$, from flat selected tests $(0.615,0.128,0.566)$, and from structured tests $(0.615,0.128,0.531)$. Adaptive execution alone gives $(0.691,0.066,0.755)$ and adding the same frozen scores for tie-breaking gives $(0.718,0.038,0.869)$. This diagnostic uses a shared backbone and earlier scoring configuration. It does not compare independently published verifiers.

\FloatBarrier
\subsection{Coverage Scope and Stopping Rules}
\label{app:selector_sensitivity}

For each test, we traced branches on the reference-patched base in the task's isolated container (Python 3.8.20--3.12.2). We retained line and return transitions from bytecode locations with at least two distinct outgoing line targets. We excluded module imports and fixture setup and teardown, and cleared available LRU caches in the target modules before each test. All 1,020 tests passed across 39 tasks. Of these, 273 exercised no measured branch in a modified file. Table~\ref{tab:app_selector_sens} compares the two scopes and alternative ways to fill the remaining budget at $K=8$ and $K=12$.

\begin{widetable}[!ht]
\centering
\caption{\textbf{Coverage scope and stopping rules on 39 matched tasks.} The branch selector uses all modified files (\texttt{ModFile}, where \texttt{Reset, ModFile} is canonical \covreset and \texttt{EarlyStop, ModFile} is \texttt{Cov-EarlyStop}) or only modified functions (\texttt{FuncOnly}). Table~\ref{tab:selector_baselines} includes the additional \texttt{Cov-Reset+1} compact control.}
\label{tab:app_selector_sens}
\begin{adjustbox}{max width=\textwidth}
\scriptsize
\setlength{\tabcolsep}{2.4pt}
\begin{tabular}{c l r r c c c c c c c}
\toprule
\textbf{Cap} & \textbf{Selector Variant (3-Layer Pool)} & \textbf{Tests} & \textbf{RegT} & \textbf{Pass@1} & \textbf{RegRate} & \textbf{PW(Pure)} & \textbf{AUROC} & \textbf{Rej@5\%} & \textbf{FNR} & \shortstack{\textbf{+7B}\\\textbf{Pass@1 / RegR / AUROC}} \\
\midrule
$K=8$ & BranchCov-Greedy (Reset, ModFile) & 7.72 & 2.03 & 0.691 & 0.065 & 0.840 & 0.938 & 0.876 & 0.052 & 0.705 / 0.064 / 0.959 \\
$K=8$ & BranchCov-Greedy (Reset, FuncOnly) & 7.72 & 1.59 & 0.691 & 0.065 & 0.840 & 0.938 & 0.876 & 0.052 & 0.705 / 0.064 / 0.959 \\
$K=8$ & BranchCov-Greedy (EarlyStop, ModFile) & 4.18 & 1.72 & 0.662 & 0.079 & 0.697 & 0.875 & 0.753 & 0.035 & 0.680 / 0.090 / 0.918 \\
$K=8$ & BranchCov-Greedy (LexFill, ModFile) & 7.72 & 2.00 & 0.677 & 0.070 & 0.829 & 0.926 & 0.845 & 0.101 & 0.667 / 0.090 / 0.944 \\
$K=8$ & PlainGreedy-Mutant (Dedup+Reset) & 7.72 & 1.05 & 0.682 & 0.066 & 0.784 & 0.903 & 0.809 & 0.052 & 0.705 / 0.064 / 0.910 \\
$K=8$ & PlainGreedy-Mutant (LexFill) & 7.72 & 1.59 & 0.668 & 0.080 & 0.810 & 0.912 & 0.817 & 0.078 & 0.641 / 0.115 / 0.920 \\
$K=8$ & PlainGreedy-Mutant (OrigFill) & 7.72 & 0.77 & 0.665 & 0.080 & 0.769 & 0.887 & 0.781 & 0.064 & 0.641 / 0.115 / 0.880 \\
$K=8$ & PlainGreedy-Mutant (EarlyStop) & 3.10 & 0.67 & 0.656 & 0.083 & 0.692 & 0.851 & 0.705 & 0.035 & 0.654 / 0.115 / 0.870 \\
\midrule
$K=12$ & BranchCov-Greedy (Reset, ModFile) & 10.77 & 2.33 & 0.691 & 0.065 & 0.851 & 0.938 & 0.877 & 0.055 & 0.705 / 0.064 / 0.959 \\
$K=12$ & BranchCov-Greedy (Reset, FuncOnly) & 10.77 & 1.82 & 0.691 & 0.065 & 0.852 & 0.938 & 0.877 & 0.055 & 0.705 / 0.064 / 0.959 \\
$K=12$ & BranchCov-Greedy (EarlyStop, ModFile) & 4.31 & 1.82 & 0.662 & 0.079 & 0.697 & 0.875 & 0.753 & 0.035 & 0.680 / 0.090 / 0.918 \\
$K=12$ & BranchCov-Greedy (LexFill, ModFile) & 10.77 & 2.41 & 0.682 & 0.065 & 0.844 & 0.934 & 0.861 & 0.101 & 0.692 / 0.064 / 0.955 \\
$K=12$ & PlainGreedy-Mutant (Reset) & 10.77 & 1.18 & 0.678 & 0.066 & 0.797 & 0.909 & 0.825 & 0.081 & 0.692 / 0.064 / 0.915 \\
$K=12$ & PlainGreedy-Mutant (LexFill) & 10.77 & 2.13 & 0.675 & 0.071 & 0.832 & 0.924 & 0.841 & 0.078 & 0.667 / 0.090 / 0.939 \\
$K=12$ & \patchast v3 (Fix) & 10.77 & 1.41 & 0.682 & 0.066 & 0.852 & 0.935 & 0.877 & 0.118 & 0.692 / 0.064 / 0.956 \\
$K=12$ & \patchast v3 (Adp) & 6.10 & 1.36 & 0.689 & 0.066 & 0.817 & 0.927 & 0.840 & 0.058 & 0.705 / 0.064 / 0.956 \\
\midrule
Full & 3-Layer Full-Pool & 26.15 & 3.95 & 0.682 & 0.065 & 0.857 & 0.935 & 0.877 & 0.118 & 0.692 / 0.064 / 0.956 \\
\bottomrule
\end{tabular}
\end{adjustbox}
\end{widetable}

\FloatBarrier
\subsection{Post-Saturation Continuation and On-Demand Mutation Analysis}
\label{app:saturation_ondemand}

Tables~\ref{tab:app_saturation} and~\ref{tab:app_ondemand} report the complete exploratory audits supporting Section~\ref{sec:results_main}. In Table~\ref{tab:app_saturation}, every continuation arm starts from the identical greedy branch-coverage prefix at saturation (mean $4.18$ tests; zero new modified-file branch exits for all appended tests). Across the 31 tasks with nonempty branch pools, reached saturation, and spare budget (25 \pwpure-eligible), 321 unequal-quality patch pairs tie on the saturated prefix, and 207 can be separated by at least one remaining test (194 only in the correct order). Among 172 tied valid-versus-defective pairs, 116 are separable and all 116 pass $100\%$ of the saturated prefix.

\begin{widetable}[!ht]
\centering
\caption{\textbf{Post-saturation continuation rules on the 39 matched tasks ($K=8$, Primary-525 / Hybrid-527).} Random $+1/+2$ compute exact expectations over remaining tests without replacement. Holm $p$-values adjust the nine exploratory \pwpure contrasts against \texttt{Saturation Stop}.}
\label{tab:app_saturation}
\begin{adjustbox}{max width=\textwidth}
\scriptsize
\setlength{\tabcolsep}{3.0pt}
\begin{tabular}{l r c c c c c c c}
\toprule
\textbf{Continuation Rule ($K=8$)} & \textbf{Tests} & \textbf{PW(Pure)} & \textbf{$\Delta$ vs.\ Stop (pp)} & \textbf{$p_{\mathrm{holm}}$} & \textbf{AUROC} & \textbf{FNR $\downarrow$} & \textbf{+7B Pass@1} & \textbf{+7B RegRate $\downarrow$} \\
\midrule
Saturation Stop & 4.18 & 0.6969 & -- & -- & 0.8746 & \best{0.0351} & 0.6795 & 0.0897 \\
Random $+1$ & 5.05 & 0.7878 & $+9.08$ & \best{0.0099} & 0.9069 & 0.0405 & 0.6797 & 0.0886 \\
Reset $+1$ & 5.05 & 0.8030 & $+10.61$ & 0.0586 & 0.9120 & \best{0.0351} & \best{0.7051} & \best{0.0641} \\
Lexical $+1$ & 5.05 & 0.7632 & $+6.63$ & 0.1250 & 0.9106 & 0.0379 & 0.6795 & 0.0897 \\
Mutant $+1$ & 5.05 & 0.7880 & $+9.10$ & 0.0625 & 0.9000 & 0.0379 & 0.6795 & 0.0897 \\
Random $+2$ & 5.87 & 0.8042 & $+10.73$ & \best{0.0107} & 0.9118 & 0.0458 & 0.6801 & 0.0873 \\
Reset $+2$ & 5.87 & 0.8149 & $+11.80$ & \best{0.0469} & 0.9194 & \best{0.0351} & \best{0.7051} & \best{0.0641} \\
Lexical $+2$ & 5.87 & 0.8233 & $+12.64$ & 0.0625 & 0.9294 & 0.0580 & 0.6795 & 0.0897 \\
Mutant $+2$ & 5.87 & 0.8161 & $+11.92$ & 0.0625 & 0.9194 & 0.0580 & \best{0.7051} & \best{0.0641} \\
Same-Prefix RandomFill & 7.72 & 0.8165 & $+11.96$ & 0.0010$^\dagger$ & 0.9186 & 0.0575 & 0.6790 & 0.0873 \\
\oursrow \textbf{Reset Full (\covreset)} & 7.72 & \best{0.8402} & $+14.33$ & \best{0.0137} & \best{0.9382} & 0.0523 & \best{0.7051} & \best{0.0641} \\
\bottomrule
\end{tabular}
\end{adjustbox}
\par\vskip 1pt
{\raggedright\scriptsize $^\dagger$Unadjusted exact sign-flip $p_{\mathrm{perm}}$ outside the nine-arm Holm family; direct \covreset minus \texttt{Same-Prefix RandomFill} is $+2.36$ pp \pwpure ($p_{\mathrm{perm}}=0.183$), $+1.96$ pp \auroc ($4/0/21$), and $+2.57$ pp hybrid \auroc ($4/0/22$).\par}
\end{widetable}

In Table~\ref{tab:app_ondemand}, on-demand mutation triggers only when a selected test and an unselected alternative have identical branch-exit sets and identical \texttt{nop} outcomes (36/39 tasks). Static mutant descriptors (file, line, channel, order) are ranked without inspecting outcomes, and a single swap is made only if it detects a new mutant without losing prior detections. Live Docker replay of the two-probe cap across all 39 tasks executed 72 on-demand mutants (1,236 test-mutant cells vs.\ 27,621 in the full matrix); 71/72 produced valid outcomes, and 1,199/1,200 cells matched the archive (one \texttt{qutebrowser} test on \texttt{5cef49ff} showed execution-scope sensitivity without altering selection). Exhaustive hindsight evaluation over all 846 allowed single-test swaps across the 31 \pwpure-eligible tasks produced 0 improvements, 800 ties, and 46 regressions in \pwpure.

\begin{widetable}[!ht]
\centering
\caption{\textbf{On-demand AST mutation on branch-tied test pairs ($K=8$, 39 matched tasks, Primary-525 / Hybrid-527).} Cap 2 cuts mutant requests by $93.2\%$ ($72$ vs.\ $1{,}061$) relative to full \patchast without changing ranking or Top-1 metrics relative to zero-mutant \covreset.}
\label{tab:app_ondemand}
\begin{adjustbox}{max width=\textwidth}
\scriptsize
\setlength{\tabcolsep}{3.0pt}
\begin{tabular}{l r r c c c c c}
\toprule
\textbf{Method ($K=8$)} & \textbf{Mutants Req.} & \textbf{Swaps} & \textbf{PW(Pure)} & \textbf{AUROC} & \textbf{FNR $\downarrow$} & \textbf{+7B Pass@1} & \textbf{+7B RegRate $\downarrow$} \\
\midrule
\covreset (0 mutants) & 0 & 0 & \best{0.8402} & \best{0.9382} & 0.0523 & \best{0.7051} & \best{0.0641} \\
On-Demand (Cap 1) & 36 & 0 & \best{0.8402} & \best{0.9382} & 0.0523 & \best{0.7051} & \best{0.0641} \\
\oursrow \textbf{On-Demand (Cap 2)} & \textbf{72} & 1 & \best{0.8402} & \best{0.9382} & 0.0523 & \best{0.7051} & \best{0.0641} \\
On-Demand (Cap 4) & 141 & 3 & \best{0.8402} & \best{0.9382} & 0.0552 & \best{0.7051} & \best{0.0641} \\
On-Demand (Full Sweep) & 872 & 6 & \best{0.8402} & \best{0.9382} & \best{0.0322} & \best{0.7051} & \best{0.0641} \\
\midrule
\patchast v3 (Fix) & 1,061 & -- & 0.8395 & 0.9341 & 0.1011 & 0.6923 & \best{0.0641} \\
\patchast v3 (Adp, 5.41t) & 1,061 & -- & 0.8070 & 0.9274 & 0.0580 & \best{0.7051} & \best{0.0641} \\
\bottomrule
\end{tabular}
\end{adjustbox}
\end{widetable}

\FloatBarrier
\subsection{Cell-Level Kill-Matrix Missingness Audit and Sensitivity}
\label{app:missingness}

Auditing every \texttt{(test, mutant)} cell across the cached \texttt{Func-AST} and \texttt{Reg-AST} kill matrices shows $129 / 22{,}217$ ($0.58\%$) missing cells across 5 of the 33 \texttt{Reg}-pool tasks (\texttt{2dd8966f}, \texttt{35168ade}, \texttt{de5858f4}, \texttt{ebfe9b7a}, \texttt{fad4a40a}) plus $34$ non-\texttt{pass}/\texttt{failure} (\texttt{error}) cells; across all 39 matched tasks, $308 / 27{,}621$ ($1.12\%$) cells are missing across 7 tasks (adding \texttt{a25e8a09} and \texttt{bedc9f7f}). All mutation-based selectors (\patchast v3 and \texttt{PlainGreedy-Mutant}) read the identical raw cache. Table~\ref{tab:app_missingness} recomputes key $K=8$ paired deltas after excluding the 5 \texttt{Reg}-pool missing-cell tasks ($N=34$) and all 7 missing-cell matched tasks ($N=32$). Against \texttt{StratRandom-K}, all three primary discrimination metrics remain statistically significant ($p_{\mathrm{perm}} \le 0.0234$). Against \texttt{PlainGreedy-Mutant (Reset)}, the \pwpure direction remains stable ($+5.51\text{pp} \to +6.38\text{pp}$, $p_{\mathrm{perm}}=0.0947 \to 0.1240$), while the \vfnr delta shifts from $+4.89\text{pp}$ to $-0.35\text{pp}$, showing sensitivity to task inclusion; because excluding whole tasks also drops all valid cells on those tasks, this \vfnr shift cannot be attributed causally to missing cells alone.

\begin{widetable}[!ht]
\centering
\caption{\textbf{Kill-matrix missingness sensitivity at $K=8$ (Standalone Primary-525 paired deltas, 5,000-draw 95\% CI and $p_{\mathrm{perm}}$).} Comparing all 39 matched tasks against excluding the 5 \texttt{Reg}-pool missing-cell tasks ($N=34$) and all 7 missing-cell matched tasks ($N=32$).}
\label{tab:app_missingness}
\begin{adjustbox}{max width=\textwidth}
\scriptsize
\setlength{\tabcolsep}{2.6pt}
\begin{tabular}{l l c c c c}
\toprule
\textbf{Paired Comparison ($K=8$)} & \textbf{Cohort} & \textbf{PW(Pure) $\Delta$ ($p_{\mathrm{perm}}$)} & \textbf{AUROC $\Delta$ ($p_{\mathrm{perm}}$)} & \textbf{Rej@5\% $\Delta$ ($p_{\mathrm{perm}}$)} & \textbf{FNR $\Delta$ ($p_{\mathrm{perm}}$)} \\
\midrule
\patchast v3 (Fix) $-$ StratRandom-K & All 39 & $+0.0456$ ($0.0036$) & $+0.0306$ ($0.0024$) & $+0.0618$ ($0.0044$) & $+0.0494$ ($0.1875$) \\
\patchast v3 (Fix) $-$ StratRandom-K & Excl.\ 5 ($N=34$) & $+0.0434$ ($0.0128$) & $+0.0326$ ($0.0039$) & $+0.0546$ ($0.0234$) & $+0.0250$ ($0.7500$) \\
\patchast v3 (Fix) $-$ StratRandom-K & Excl.\ 7 ($N=32$) & $+0.0434$ ($0.0128$) & $+0.0326$ ($0.0039$) & $+0.0546$ ($0.0234$) & $+0.0256$ ($1.0000$) \\
\midrule
\patchast v3 (Fix) $-$ PlainGreedy-Mutant & All 39 & $+0.0551$ ($0.0947$) & $+0.0307$ ($0.2500$) & $+0.0520$ ($0.5000$) & $+0.0489$ ($0.3750$) \\
\patchast v3 (Fix) $-$ PlainGreedy-Mutant & Excl.\ 5 ($N=34$) & $+0.0638$ ($0.1240$) & $+0.0425$ ($0.2500$) & $+0.0650$ ($0.5000$) & $-0.0035$ ($1.0000$) \\
\patchast v3 (Fix) $-$ PlainGreedy-Mutant & Excl.\ 7 ($N=32$) & $+0.0638$ ($0.1240$) & $+0.0425$ ($0.2500$) & $+0.0650$ ($0.5000$) & $-0.0038$ ($1.0000$) \\
\midrule
\patchast v3 (Fix) $-$ \covreset & All 39 & $-0.0007$ ($0.7500$) & $-0.0041$ ($0.5000$) & $-0.0160$ ($1.0000$) & $+0.0489$ ($0.3750$) \\
\patchast v3 (Fix) $-$ \covreset & Excl.\ 5 ($N=34$) & $-0.0008$ ($0.7500$) & $-0.0010$ ($1.0000$) & $-0.0200$ ($1.0000$) & $+0.0243$ ($0.7500$) \\
\patchast v3 (Fix) $-$ \covreset & Excl.\ 7 ($N=32$) & $-0.0008$ ($0.7500$) & $-0.0010$ ($1.0000$) & $-0.0200$ ($1.0000$) & $+0.0227$ ($1.0000$) \\
\bottomrule
\end{tabular}
\end{adjustbox}
\end{widetable}

\FloatBarrier
\subsection{Blind Three-Layer vs.\ Flat Synthesis Prompt Specification}
\label{app:prompts}

All test-synthesis arms share one identical system prompt (\texttt{src/local\_synth.py}): emit one fenced Python block of standalone top-level \texttt{def test\_*} functions (no \texttt{unittest.\allowbreak{}TestCase} wrappers, parametrization, skips, subprocesses, network, file writes, or shell calls), import newly added API symbols inside test bodies to avoid collection crashes on unmodified code, and treat issue and source text strictly as data. Every arm also receives identical repository-level execution-safety guidance (mocking \texttt{AnsibleModule}/device calls in \texttt{ansible}; avoiding GUI widgets and using \texttt{config\_stub} in \texttt{qutebrowser}; using lightweight offline MARC fixtures in \texttt{openlibrary}) with zero task-specific heuristics. Table~\ref{tab:app_prompts} summarizes the exact per-mode user directives and decoding budgets.

\begin{widetable}[!ht]
\centering
\caption{\textbf{Exact blind synthesis prompt directives and token budgets for the primary Pro experiment (\texttt{src/local\_synth.py}, temperature $0.15$, fixed synthesizer \texttt{qwen3.8-flash}).}}
\label{tab:app_prompts}
\begin{adjustbox}{max width=\textwidth}
\scriptsize
\setlength{\tabcolsep}{3.5pt}
\begin{tabular}{l c r >{\raggedright\arraybackslash}p{3.45in}}
\toprule
\textbf{Mode (Calls)} & \textbf{Max Tests} & \textbf{Max Tok.} & \textbf{Verbatim Role Directive (Appended Above Blind Issue + Source JSON)} \\
\midrule
\texttt{naive} (1) & 24 & 6,400 & ``Write up to 24 useful pytest test functions for the requested change.'' \\
\texttt{prompt} (1 or 3) & 24/call & 6,400 & ``Write up to 24 complementary pytest tests. Cover varied branches, interactions, boundary cases and preservation of existing behavior.'' \\
\midrule
\texttt{single} (1/3) & 12 & 4,400 & ``Write up to 12 pytest tests isolating individual requirements. Vary only one option or condition per test and use distinct cases.'' \\
\texttt{pair} (1/3) & 12 & 4,400 & ``Write up to 12 pytest tests combining pairs of requirements. Focus on observable behavior that one-dimensional tests miss.'' \\
\texttt{reg} (1/3) & 12 & 4,400 & ``Write up to 12 pytest tests checking preservation of existing behavior alongside the change. Also include standalone tests of existing contracts that should pass before and after the change.'' \\
\bottomrule
\end{tabular}
\end{adjustbox}
\end{widetable}

\subsection{External Data and Verifier Adaptation}
\label{app:external_validation}

\begin{widetable}[htbp]
\centering
\caption{\textbf{External validation on four additional repositories.} Resolved counts use all distinct patches. Common counts retain candidates with observations from every nonempty suite. Tests count eligible cases. AUROC compares resolved and unresolved patches on the common candidates. A dash indicates an empty suite or a single label. Local uses the fixed selector. OH denotes archived OpenHands tests and MT the adapted Moatless verifier.}
\label{tab:external_tasks}
\small
\setlength{\tabcolsep}{4pt}
\begin{tabular}{lrrrrrrr}
\toprule
& & & \multicolumn{2}{c}{Tests} & \multicolumn{3}{c}{AUROC}\\
\cmidrule(lr){4-5}\cmidrule(lr){6-8}
Task & Resolved & Common & Local & OH & Local & OH & MT\\
\midrule
Django 11138 & 1/9 & 9 & 0 & 0 & -- & -- & 0.625 \\
Django 11400 & 0/8 & 7 & 0 & 2 & -- & -- & -- \\
Django 11532 & 3/8 & 8 & 0 & 0 & -- & -- & 0.600 \\
Django 13121 & 1/9 & 9 & 0 & 0 & -- & -- & 0.125 \\
Django 13513 & 0/8 & 8 & 0 & 0 & -- & -- & -- \\
Django 15128 & 5/9 & 9 & 0 & 1 & -- & 1.000 & 0.700 \\
Django 16256 & 0/9 & 8 & 0 & 2 & -- & -- & -- \\
Pylint 8898 & 1/9 & 6 & 0 & 1 & -- & 0.700 & 0.800 \\
scikit-learn 14496 & 6/6 & 6 & 7 & 1 & -- & -- & -- \\
scikit-learn 25973 & 4/9 & 9 & 5 & 1 & 0.900 & 0.900 & 0.650 \\
scikit-learn 26194 & 0/9 & 9 & 8 & 0 & -- & -- & -- \\
SymPy 13091 & 1/9 & 8 & 2 & 1 & 0.500 & 1.000 & 0.429 \\
SymPy 20438 & 0/9 & 9 & 0 & 1 & -- & -- & -- \\
\bottomrule
\end{tabular}
\end{widetable}

\para{Sampling}
We screened 500 Verified issues for at least four substantive Python hunks, usable evaluation lists and a source path in the issue. The four repositories with the most eligible issues contributed 15 candidates. Thirteen named a package source file present at the base revision. Verified lacks the separate requirements field used for Pro screening. We selected tasks before reading patch outcomes.

\para{Patch provenance}
For SWE-agent, AutoCodeRover, Agentless and OpenHands we took the first three dated submissions per family through April 15, 2025 from the public SWE-bench archive. Of 156 slots, 116 had both a usable patch and a report. The two test-ID lists agreed with the benchmark for all 116 reports. Deduplication within tasks removed five repeats. We used archived resolution labels, with 22 successes and seven tasks containing both outcomes. An unresolved patch need not be a regression.

\para{Generation and scoring}
Three local calls per issue used temperature 0.15 and seed 519. The input contained issue text and pre-change source excerpts. We removed an embedded diff from Django 16256. We used a 4,400-token output cap per layer, with no manual repairs. Of 350 extracted test functions, 22 survived screening, including 12 that passed before the fix. We reused the two mutation channels and capped selection at eight without matching to a separate flat pool. On the two mixed-label tasks with usable local tests, both fixed and stratified random selection averaged 0.731 AUROC over all available candidates. Adaptive selection returned an empty suite on SymPy 13091.

\para{Archived tests}
We added this check after observing initial local yields. We used the OpenHands GPT-5-mini CI setup predictions released in the SWT-Bench Verified archive. We restored the missing final newline in each diff and applied it in the same isolated image used for the local suite. We ran added test methods under Django's runner or pytest and retained those that failed on the original code and passed on the reference fix. Six candidates lacked an archived-suite score because of patch application, import or test-loading problems. Restricting all methods to 105 common candidates removes one unresolved SymPy 13091 patch, changing local AUROC on that task from 0.5625 to 0.500. Tied maxima share selection probability equally.

\para{Specialist scoring}
We used SWE-Gym checkpoint \texttt{7f90cf0} in local eight-bit precision. Following the input structure of Appendix B.4 in \citet{pan2025swegym}, we supplied the issue, original and proposed hunks, and numbered code near each edit when available. We did not have uniform agent trajectories. The four fields were limited to 1,850, 2,250, 2,250 and 1,400 tokens. This truncated at least one field for 209 of 489 distinct Pro patches and seven of 111 Verified patches. For 27 Verified patches the supplied files provided no surrounding span. We normalized the first-token probabilities of \texttt{True} and \texttt{False}. The model received no reference edits or test outcomes. On all 111 public patches it achieved mean top-choice success 0.308 over 13 tasks and AUROC 0.582 over seven. On Pro, we mapped the 489 scores back to the original 527 records. Paired intervals use 50,000 task bootstrap draws.

\para{7B follow-up with explicit call wrappers}
Table~\ref{tab:external_followup} summarizes the local Qwen/Qwen2.5-Coder-7B-Instruct (Q4) external follow-up on the identical 13 Verified tasks and 111 deduplicated patches. Eligible tests had to remain stable across two base and two reference-fix replays. Because the explicit per-task wrappers were hand-written to expose return values for model-generated inputs and assertions, and because two-round sampling nests single-round sampling, these runs are diagnostic audits rather than independent autonomous replications.

\begin{widetable}[!ht]
\centering
\caption{\textbf{SWE-bench Verified 7B follow-up (13 tasks, 111 deduplicated patches).} Top panel reports task yield across three frozen generation regimes. Bottom panel reports matched selection results on the 10 three-way matched tasks (83 common patches; 6 mixed-label tasks for AUROC; no neural tie-breaker) from the two-round wrapper configuration.}
\label{tab:external_followup}
\begin{adjustbox}{max width=\textwidth}
\scriptsize
\setlength{\tabcolsep}{3.4pt}
\begin{tabular}{l r r r r r}
\toprule
\textbf{Local 7B Q4 Generation Regime} & \textbf{Calls/Task} & \textbf{Nonempty 3-Layer} & \textbf{3-Way Matched} & \textbf{Mixed-Label} & \textbf{Syntax-Isolated Matched} \\
\midrule
7B Raw Code Context & 14 & 10 / 13 & 3 / 13 & 2 & 3 / 13 \\
7B + Manual Call Wrapper (1-round) & 7 & 12 / 13 & 8 / 13 & 4 & 8 / 13 \\
7B + Manual Call Wrapper (2-round) & 14 & 13 / 13 & 10 / 13 & 6 & 11 / 13 \\
\bottomrule
\end{tabular}
\end{adjustbox}
\smallskip

\begin{adjustbox}{max width=\textwidth}
\scriptsize
\setlength{\tabcolsep}{4.0pt}
\begin{tabular}{l r c c l}
\toprule
\textbf{Selector on 10 Matched Verified Tasks (83 Patches)} & \textbf{Mean Tests} & \textbf{Top-Choice} & \textbf{AUROC (6)} & \textbf{vs.\ \patchast (Fix) (W/L/T)} \\
\midrule
\patchast v3 (Fix) & 6.9 & 0.455 & 0.866 & -- \\
\patchast v3 (Adp) & 3.0 & 0.488 & 0.877 & -- \\
StratRandom-K (20 seeds) & 6.9 & 0.472 & 0.882 & Fix 0 / 2 / 8 \\
\sys (\covreset) & 6.9 & 0.455 & 0.866 & Fix 0 / 0 / 10 \\
Flat Truncated (generation order) & 6.9 & \best{0.530} & 0.902 & -- \\
3-Layer Full Pool & 28.3 & \best{0.530} & \best{0.912} & Fix loss on Pylint 8898 ($-7.5$ pp) \\
\bottomrule
\end{tabular}
\end{adjustbox}
\end{widetable}

\FloatBarrier
\subsection{Dual-Channel \patchast v3 Mutation Compiler Specification}
\label{app:mutation_algo}

Algorithm~\ref{alg:selection} specifies the mutation-channel compilation alternative evaluated in Sections~\ref{sec:results_main} and~\ref{sec:results_cost}. Our \patchast v3 mutant generator (\texttt{ast\_mutation.py}) constructs syntax-level mutants strictly from the isolated reference-patched base (skipping docstrings and \texttt{TYPE\_CHECKING}): \texttt{Func-AST} ($\le 20$/task, mean $19.14$; comparison flips, boolean/arithmetic/bitwise swaps, \texttt{return None}, constant perturbations, negated guards, and hunk-revert fallback) on modified lines, and \texttt{Reg-AST} ($\le 8$/task, mean $8.00$) on untouched same-file statements ordered by hunk proximity. One batched pass over the screened pool (mean $25.95$ tests; $26.15$ matched) against $27.14$ mean mutants produces binary kill matrices $M_{\mathrm{func}}$ and $M_{\mathrm{reg}}$. Lexical novelty is the minimum Jaccard distance between a candidate's lowercased alphanumeric test-name tokens (after removing generic stop tokens) and those of any selected test, rounded to four decimals with empty-suite novelty $1.0$ and residual ties broken by pool order.

\begin{widealgorithm}[H]
\caption{Dual-channel mutation-channel compiler (\patchast v3 alternative)}
\label{alg:selection}
\footnotesize
\raggedright
\begin{algorithmic}[1]
\REQUIRE Pools $T_{\mathrm{func}}$ (\texttt{nop}-fail), $T_{\mathrm{reg}}$ (\texttt{nop}-pass); kill matrices $M_{\mathrm{func}}, M_{\mathrm{reg}}$; cap $K$; $\rho_{\mathrm{reg}}=0.20$ or integer $k_{\mathrm{reg}}$; mode $\in \{\texttt{Fixed-K}, \texttt{Adaptive-K}\}$.
\ENSURE Compiled suite $S$ ($|S| \le K$).
\STATE Within each channel, keep columns with at least $\max(1,\lfloor |T|/2\rfloor)$ pass or failure outcomes. Discard zero columns and merge identical columns. Let $\sigma(t)$ be the set of remaining mutants killed by $t$.
\STATE Set $S,C_{\mathrm{reg}},C_{\mathrm{func}}$ to $\emptyset$. Reserve $q=\min(|T_{\mathrm{reg}}|,\max(1,\mathrm{round}(\rho_{\mathrm{reg}} K)))$ when $K\ge3$ and $\rho_{\mathrm{reg}}>0$, otherwise zero. An explicit $k_{\mathrm{reg}}$ overrides this quota within the available budget.
\WHILE{$|S|<q$ and an unselected invariant with a nonempty signature remains}
  \STATE Among these invariants maximize new kills, then prefer unseen signatures, lower signature frequency, lexical novelty, and smaller signatures, in that order. Add the winner and update $C_{\mathrm{reg}}$.
\ENDWHILE
\STATE Fill any remaining quota from passive invariants by lexical novelty.
\WHILE{$|S|<K$ and some remaining functional test adds a kill or a new nonempty signature}
  \STATE Maximize new functional kills, then prefer an unseen nonempty signature, the less represented layer, and lexical novelty. Break residual ties by larger signatures for positive gains and smaller ones otherwise. Add the winner and update $C_{\mathrm{func}}$.
\ENDWHILE
\STATE For \texttt{Adaptive-K}, take one functional test if available and none was selected, then stop. For \texttt{Fixed-K}, fill remaining slots from functional tests. In both cases prefer layer balance, lower signature frequency, lexical novelty, a nonempty signature, and then smaller signatures.
\STATE For \texttt{Fixed-K} with the regression channel enabled, fill any remaining slots with unused invariants by lexical novelty. Return $S$.
\end{algorithmic}
\end{widealgorithm}

\end{document}